\documentclass[11pt]{article}
\usepackage[margin=1in]{geometry}
\usepackage{amsmath,amssymb,amsthm,mathtools}
\usepackage[hidelinks,hypertexnames=false]{hyperref}
\newtheorem{theorem}{Theorem}
\newtheorem{lemma}[theorem]{Lemma}
\newtheorem{corollary}[theorem]{Corollary}
\newtheorem{proposition}[theorem]{Proposition}
\newcommand{\Z}{\mathbb Z}
\newcommand{\R}{\mathbb R}
\newcommand{\N}{\mathbb N}
\hypersetup{pdftitle={Integer Linear Recovery with Two Measurements: When Are Four Sensors Necessary?},pdfauthor={Daniil Verbitskii, Mikhail Novozhilov},pdfkeywords={adaptive information, integer linear measurements, minimax recovery, periodic deficits, sensor selection}}
\title{Integer Linear Recovery with Two Measurements: When Are Four Sensors Necessary?}
\author{\begin{tabular}{cc}
Daniil Verbitskii & Mikhail Novozhilov\\
\small\href{https://orcid.org/0009-0007-2239-7968}{0009-0007-2239-7968} &
\small\href{https://orcid.org/0009-0005-3841-2750}{0009-0005-3841-2750}\\[4pt]
\multicolumn{2}{c}{\small N.I. Lobachevsky Institute of Mathematics and Mechanics}\\[2pt]
\multicolumn{2}{c}{\small Kazan Federal University, 18 Kremlyovskaya St., Kazan 420008, Russia}\\[2pt]
\multicolumn{2}{c}{\small Corresponding author: Daniil Verbitskii, \href{mailto:xdas28sanil@yandex.ru}{xdas28sanil@yandex.ru}}
\end{tabular}}
\date{}
\begin{document}
\maketitle
\begin{abstract}
How many sensors must be available if only two measurements can be made? We study the recovery of an integer linear functional on the lattice points of a centrally symmetric rational polytope and its integer dilates. A static strategy selects both sensors in advance. An adaptive strategy can use the first reading to select the second sensor. We characterize the pairs of optimal worst-case diameters that a single system can realize across all integer dilates. Whenever the two diameter sequences differ, the minimum number of sensors is either three or four. We give an exact criterion for deciding which is necessary and exhibit two examples with the same gain from adaptation but different minimum sensor counts. For explicit normalized tables, the criterion requires testing at most $2k^3$ triples, where $k$ is the least eventual period of the static deficit.
\end{abstract}


\section{Two readings, three or four sensors?}
A designer may install several sensors but read only two on each input. Does a fourth sensor ever help if it cannot be read alongside the other three? Consider the following prescribed worst-case diameters at integer radius $R\ge0$:
\[
 F(R)=\lambda R-(R\bmod 2),\qquad
 G(R)=\lambda R-(0,2,2,4)_{R\bmod 4}.
\]
Index the tuple from zero. The first diameter is optimal when both sensors are selected in advance; the second allows the first answer to determine the second sensor. At $\lambda=2$ the first four pairs are $(0,0),(1,0),(4,2),(5,2)$. No three integer linear sensors realize these sequences, in any dimension. At $\lambda=5$ three suffice. In both cases the gain is exactly $R\bmod4$.

\paragraph{The design problem.}
We choose one symmetric rational polytope, one integer linear target and a finite menu of integer linear sensors. The input ranges over lattice points in each integer dilate. The design is fixed; a deterministic strategy may depend on the radius. We charge for scalar readings, not answer bits or the computation of a strategy. Repetitions, arbitrary order and early stopping are permitted. With a real estimate the diameter is twice the minimax absolute error.

\paragraph{Why a fourth sensor can matter.}
A first answer must support a continuation against each possible next query. Integer relations can force two incompatible continuations to share an answer, even if the designer changes every sensor. Two witnesses for the \emph{same} continuation do not create this obstruction. Conversely, separating moves of positive loss from unbounded saturated moves lets us encode the first answer with enough information to choose a continuation. The construction places no small bound on dimension or coefficient size.

Theorem~\ref{allr} first characterizes the two complete sequences, including their transients. Theorems~\ref{menu} and~\ref{thm:threeindex} give the sharp threshold and its computational test. For a prescribed difference the common deficit is no longer fixed. We optimize the slope before testing whether three sensors suffice at that slope (Theorem~\ref{thm:wordmenu}). This is an additive question: at positive slope the ratio of optimal diameters tends to one by Theorem~\ref{thm:main}.

\paragraph{Relation to earlier work.}
Linear recovery on convex symmetric classes and the value of sequential information are studied in~\cite{bakhvalov,gal,traub,novak,krieg,kon}. Intersecting with a lattice destroys convexity. Adaptation on nonconvex classes and recovery with noise have different precedents~\cite{huerta,osipenko}; here answers are exact. Unlike selection from a fixed dictionary~\cite{joshi}, even the domain is a design variable. Element extraction, including the bounded-coefficient integer variant in~\cite[Proposition 1.5]{extract}, asks for an index. Here we minimize a scalar diameter; Boolean query complexity~\cite{mande} also uses a different observation model.

Parametric integer programming explains eventual quasi-polynomiality~\cite{shen,hoa,woodspres,presburger,lllp}. A bounded deviation from a common line is then constant on each eventual constituent. Least periods in lattice counting~\cite{beck,mcallister,woodsperiod} concern counts rather than optimal diameters. Individual value functions~\cite{blair,ligthart} do not enforce agreement on common query prefixes. Our inverse problem couples two optima through precisely that agreement. The supplement gives the detailed comparison, alternative selectors, geometric bounds and finite checks.

The period dichotomy, the centering inequality and examples of period doubling already appear in~\cite{prior}. We give the argument here to make the dependencies explicit. Our inverse problem prescribes both complete width sequences, including their initial values, and minimizes the number of available sensors at a fixed budget of two readings.

\section{Model and joint witnesses}\label{sec:witness}
Let $P\subseteq\R^n$ be a nonempty compact rational polytope with $P=-P$, and let $X_R=RP\cap\Z^n$ for integers $R\ge0$. This includes the cube $P=[-1,1]^n$. Let $g:\Z^n\to\Z$ be an integer linear functional, also denoted by its extension to $\R^n$. A query is an integer linear functional.
Let $\mathcal L$ be a finite nonempty family of finite ordered query lists, fixed independently of $R$ and of the observed answers; the empty list is allowed.
Write $M_\ell$ for the matrix of list $\ell$.

A static strategy chooses $\ell\in\mathcal L$. An adaptive strategy is a deterministic tree whose complete query paths are in $\mathcal L$ and whose next query or stopping decision depends on prior answers.
Its width is the maximum of $|g(y)-g(x)|$ over $x,y\in X_R$ with identical transcripts.
For a fixed strategy this width is twice the smallest worst-case absolute error when the estimate may be real valued: on each transcript the midpoint of the extreme target values is optimal.
Let $W_s(R)$ and $W_a(R)$ be the minimum widths over static and adaptive strategies.
The strategy may depend on $R$. Both minima exist because, for any fixed $R$, the sets of attainable answers and admissible prefixes are finite.
Since every static list is an admissible tree, $W_a(R)\le W_s(R)$.

For a prefix $\pi$ of a list, let $M_\pi$ consist of its query rows in order.
If $\pi$ is common to $\ell$ and $\ell'$, consistency of two witness pairs means
\[
 M_\pi x_\ell=M_\pi y_\ell=M_\pi x_{\ell'}=M_\pi y_{\ell'}.
\]
Only initial segments impose this condition. A shared query after two lists have diverged imposes no such constraint.

\begin{lemma}[Joint witnesses]\label{lem:witness}
For $b\ge0$, $W_s(R)\ge b$ if and only if for every $\ell\in\mathcal L$ there are $x_\ell,y_\ell\in X_R$ such that
\begin{equation}\label{eq:pairs}
M_\ell x_\ell=M_\ell y_\ell,\qquad g(y_\ell-x_\ell)\ge b.
\end{equation}
The same equivalence holds for $W_a(R)\ge b$ if, in addition, the answers of the chosen pairs coincide on every common query prefix of two lists.
\end{lemma}
\begin{proof}
The static assertion is the definition of width, after orienting each pair. A consistent table of adaptive witnesses specifies an adversarial transcript for any admissible tree: follow the answer assigned to its current prefix until termination, then use the pair for the resulting complete list.
Each encountered prefix is attainable because it has a completion and a witness pair.

Conversely, suppose no adaptive tree guarantees width strictly less than $b$. For $b=0$, use the zero pair for every list.
For $b>0$, start at the empty prefix and proceed recursively.
At a prefix where no continuation guarantees width below $b$, a permitted stop already has a witness pair of target separation at least $b$. For each permitted next query there must be a reachable answer retaining the failure of every continuation, since otherwise the successful continuations on all reachable answers could be combined into one successful tree.
Choose such an answer.
Repeat down the finite tree of query prefixes.
This assigns mutually consistent answers to every prefix and witnesses at every permitted complete list.
The argument includes nodes at which stopping and continuation are both allowed.
\end{proof}

Thus each width is the largest integer $b$ for which a single table of pairs exists.
The adaptive problem adds linear constraints to the static problem.
This formulation allows us to add tables at different radii even when the optimal strategies at those radii differ.

\section{The period dichotomy}
Define
\[
 \delta=\min_{\ell\in\mathcal L}\max\{g(v):v\in P,\ M_\ell v=0\}.
\]
Each kernel section is a nonempty rational polytope containing the origin.
Its maximum is therefore rational and nonnegative.
Put $D_i(R)=2R\delta-W_i(R)$ for $i\in\{s,a\}$, and call $z>0$ a saturation radius for $i$ if $D_i(z)=0$. Write $Z_i$ for the set of positive saturation radii.

\begin{theorem}[Dichotomy]\label{thm:main}
Both deficits are nonnegative, bounded and eventually periodic.
If $p_s,p_a$ denote their least positive eventual periods, then
\[
 p_i=\gcd Z_i\quad (i=s,a),\qquad p_s\mid p_a\mid 2p_s,\qquad p_a\in\{p_s,2p_s\}.
\]
\end{theorem}
\begin{proof}
For any two points in $RP$, symmetry and convexity imply that their difference is in $2RP$. Thus the width of a static list is at most twice $R$ times the maximum in its kernel section.
Consequently $0\le W_a(R)\le W_s(R)\le2R\delta$.

For each list choose a rational maximizing vertex $v_\ell$ of its kernel section.
Let $q>0$ be a common denominator of all their coordinates.
At each radius $R$ divisible by $q$, the pairs $(-Rv_\ell,Rv_\ell)$ satisfy \eqref{eq:pairs} with $b=2R\delta$ and have identical zero answers on common prefixes.
Lemma~\ref{lem:witness} gives $D_s(R)=D_a(R)=0$.

For each model, add the endpoints of optimal witness pairs at radii $R$ and $U$ componentwise, preserving their orientation.
Convexity yields $RP+UP=(R+U)P$, and all query equalities and prefix consistency are preserved by linearity.
Therefore
\[
 W_i(R+U)\ge W_i(R)+W_i(U),\qquad
 D_i(R+U)\le D_i(R)+D_i(U).
\]
For every $z\in Z_i$, $D_i(R+z)\le D_i(R)$. Along each residue class modulo $z$, the values are nonincreasing, nonnegative, and lie in a fixed discrete rational lattice (since $W_i$ is integer-valued and $\delta$ rational). They therefore stabilize.
There are finitely many residue classes, so the sequence is bounded and every $z\in Z_i$ is an eventual period.

The least positive eventual period $p_i$ divides every eventual period: the positive remainder upon division would otherwise be a smaller eventual period on a sufficiently large tail.
Hence $p_i\mid \gcd Z_i$. Conversely, if $t$ is an eventual period, take a sufficiently large multiple $jq$ of $q$. Both $jq$ and $jq+t$ are saturation radii, so $\gcd Z_i\mid t$. Taking $t=p_i$ proves the equality.

Finally $W_a\le W_s$ implies $Z_a\subseteq Z_s$. If $R\in Z_s$, take for every list a static witness pair $x_\ell,y_\ell$ whose target separation is at least $2R\delta$. The centered pair $(-(y_\ell-x_\ell),y_\ell-x_\ell)$ belongs to $X_{2R}$, consists of indistinguishable points, and has target separation at least $4R\delta$. Such pairs agree on all prefix answers, which are zero.
Thus $2Z_s\subseteq Z_a\subseteq Z_s$. Every member of $Z_a$ is divisible by $p_s$ and every member of $2Z_s$ by $p_a$. Taking gcds gives $p_s\mid p_a$ and $p_a\mid 2p_s$. The positive integer $p_a/p_s$ divides two, proving the dichotomy even when both widths vanish identically.
\end{proof}
\begin{corollary}
The periods are equal if and only if some $R\in Z_a$ has $R/p_s$ odd.
If $p_a=2p_s$, the adaptive width is strictly smaller than static width at all sufficiently large odd multiples of $p_s$.
\end{corollary}
\begin{proof}
The gcd of $\{R/p_s:R\in Z_a\}$ is either one or two.
On the eventual tail, every positive sufficiently large multiple of $p_i$ is a saturation radius: it is congruent modulo $p_i$ to an arbitrarily large multiple of $q$. No nonmultiple can be a saturation radius because $p_i=\gcd Z_i$. The two assertions follow.
\end{proof}

\section{Prescribing the entire width sequences}\label{sec:all}
The integer-programming value-function literature includes Blair and
Jeroslow~\cite{blair}. Separate descriptions of two scalar values would
not by themselves enforce joint realizability. For example, $F(r)=r$
and $G(r)=3\lfloor r/3\rfloor$ are superadditive, ordered, and saturated
at three; each is the optimum of maximizing $du$ over nonnegative
integers $u$ with $du\le r$, for $d=1,3$ respectively.
But $2F(1)=2>G(2)=0$, which rules out a shared recovery system.
Even nesting the two programs does not resolve the issue. In this
example start with a single item of weight and profit three and add
an item of weight and profit one. More generally, suppose $F,G$ are
nonnegative, nondecreasing, superadditive, $G\le F$, both vanish at
zero and both satisfy the recurrence below with common $T,z$.
Start with items $(h,G(h))$ for $1\le h\le T+z$ and append
$(h,F(h))$ for the same heights. For unbounded integer multiplicities
and capacity $R$, the restricted and enlarged optima are $G(R)$
and $F(R)$: superadditivity bounds every packing, and repeatedly
subtracting $z$ down to the represented range attains the bound.
Compare the restricted value functions of Brown et al.~\cite[Propositions
1 and 3]{brown}. This elementary reduction works even without
centering. What remains is to realize the restriction through a
choice of information on one symmetric domain, against every order.
The next result allows arbitrary initial transients. We first give an independent three-reading construction, needed also for larger budgets. Throughout, $\|a\|_b=\min_{l\in\Z}|a-lb|$.

\begin{theorem}[All radii]\label{allr}
Let $F,G$ be nonnegative integer sequences indexed from zero and let $\lambda>0$. They are the static and adaptive widths of a model of Section~\ref{sec:witness} with slope $\lambda$ if and only if both are superadditive, both vanish at zero, and
\[
 G(r)\le F(r)\le\lambda r,\qquad 2F(r)\le G(2r),\qquad
 F(z)=G(z)=\lambda z\quad\text{for some integer }z>0,
\]
where the inequalities hold at all radii. Four coordinate queries with budget three and all orders allowed suffice.
\end{theorem}
\begin{proof}
\textbf{Necessity.} Put $\lambda=2\delta$. Adding tables in Lemma~\ref{lem:witness} gives superadditivity. Radius zero contains only the origin; ordering and the linear bound follow from Theorem~\ref{thm:main} and its proof. A common denominator of maximizing vertices of the kernel sections gives simultaneous saturation at some $z>0$. For arbitrary $r$, not necessarily saturated, take in each row of a static table a pair $x_\ell,y_\ell$ with target separation at least $F(r)$. The pair $\pm(y_\ell-x_\ell)$ lies in $X_{2r}$ by symmetry and convexity. Every prefix answer is zero, so these pairs are consistent and yield $G(2r)\ge2F(r)$.

\textbf{Sufficiency.} Both sequences are nondecreasing by superadditivity and nonnegativity. Their deficits along each progression of step $z$ are nonincreasing by saturation, nonnegative and constant modulo one. Hence there exists $T\ge0$ such that for $H=F,G$,
\[
 H(r+z)=H(r)+\lambda z\qquad(r\ge T).
\]
Write $S,A$ for the tail deficits on $\Z/z\Z$. They are subadditive and $A(2r)\le2S(r)$ by taking sufficiently large representatives. At every height the actual deficits dominate the respective tail deficits; in particular $A(d)\le\lambda d$ for $d\ge0$.

Choose a multiple $b$ of $z$ with $b>2T$, an even positive integer $C>2\lambda$ and an integer $K>2Cb+\lambda+1$. The target is $x$, the queries are $t_1,t_2,q_1,q_2$. Put $t=(t_1,t_2)$, $|t_i|\le bR$, $|x|\le KR$, $Y_i=2x+C(t_1+t_2)-q_i$. For each $i=1,2$ use a separate list of triples (height, vector, value), with $e_i$ the coordinate vectors in dimension two:
\[
 (h,\pm h e_i,F(h)),\quad (h,0,G(h))\quad(1\le h\le T+z),
 \qquad(1,e_{3-i},0).
\]
Denote entries by $(h_j,a_j,f_j)$. Use separate variables $y_j$ and a two-vector $v$ per block, imposing
\[
 \sum_j a_jy_j=t+bv,\qquad
 \sum_j h_j|y_j|+z\left|Y_i-\sum_j f_jy_j\right|\le R.
\]
The constraints are symmetric and rational polyhedral. They bound successively $y,v,Y_i,q_i$; the two unit columns per block permit lattice-preserving elimination of the equalities. All inequalities are strict at the origin for $R=1$.

\textbf{Selection.} Split the signed integer coefficients into units. Let $u,v'$ be the total heights of the first type of moves with actual vector pointing along $+e_i,-e_i$, respectively, regardless of the sign of their value. Write $p=v'$ and let $d$ count the last type of move. Put $w=R-u-p-d$. It covers the zero-vector moves, residual and slack. Since $G(z)=\lambda z\ge1$, superadditivity gives
\[
 |Y_i|\le F(u)+F(p)+G(w)\le F(R),\quad
 t_i\equiv u-p\pmod b,\quad \|t_{3-i}\|_b\le d.
\]
Select a block with $\|t_i\|_b\le\|t_{3-i}\|_b$. For $R<T$, $|u-p|\le R<b/2$, so $|u-p|\le d$. With $m=\max(u,p)$ we get $2m+w\le R$ and $2F(m)+G(w)\le G(R)$.
For $R\ge T$ choose $0\le l\le d$ such that after interchanging $u,p$ if necessary, $u+l\equiv p\pmod z$; this uses $z\mid b$. Then
\[
 A(R)\le A(2p)+A(w)+A(d-l)
 \le 2S(p)+A(w)+\lambda(d-l)
 \le S(u)+S(p)+A(w)+\lambda d,
\]
since $S(p)\le S(u)+S(l)\le S(u)+\lambda l$. Subtraction from $\lambda R$ proves $|Y_i|\le G(R)$ in the selected block. Fixing both $t$ coordinates and $q_i$ thus bounds the diameter in $x$ by $G(R)$; either fixed block gives the static bound $F(R)$.

\textbf{Attainment and arbitrary orders.} Assume $R>0$. Each height decomposes into a remainder of height at most $T+z$ and copies of $z$, with exact addition for both sequences by the recurrence (omit a zero remainder). At $t=Re_i$ realize $Y_i=\pm F(R)$ using the first type, choosing the vector sign so that the actual vector is positive for either value sign. The other block uses $R$ unit moves of value zero. At $t=0$ realize $Y_i=\pm G(R)$ simultaneously in both blocks by the second type. In either construction for desired magnitude $m$ put $q_i=m\bmod2$ and $x=(q_i-C(t_1+t_2)\pm m)/2$; any unspecified query is set by its defining equation. These are integral points inside the box. This proves the static lower bound for lists containing both $t$ coordinates and one $q_i$.

Run any tree on the positive point at $t=0$ with both query answers $q_i=G(R)\bmod2$. If both $t$ coordinates are read, the negative point gives the same transcript and separation $G(R)$. If $t_j$ is missed, replace it by $-bR$, increase $x$ by $CbR/2$ and adjust both auxiliary vectors by $Re_j$. This preserves both $q$ answers and the box bounds. The separation exceeds $\lambda R$. The same copy handles every static list missing a $t$ coordinate; lists reading only $t$ coordinates admit the static endpoints above. Radius zero is immediate. Common saturation and the recurrence identify the slope.
\end{proof}

\section{The exact menu threshold for two measurements}
In the free menu model $q\ge1$ is an integer budget and $m\ge1$ is
the number of integer linear sensors. Each scalar reading costs one;
the symbols $q_i$ denote sensors, not budgets. Here all lists of length at most $q$ from $m$ scalar queries are legal,
including repetitions. Write $F,G$ for the prescribed static and adaptive
widths satisfying the all-radii conditions: nonnegative integer superadditive
sequences vanishing at zero, $G\le F\le\lambda R$, $2F(R)\le G(2R)$,
and simultaneous saturation at some $z>0$, with $\lambda>0$.

\paragraph{Finite data.}
For either sequence $H$ its deficit $\lambda R-H(R)$ decreases weakly
along progressions of step $z$ and is constant modulo one there.
It therefore stabilizes; take a common onset $T\ge1$ and put $J=T+z$.
Each radius decomposes into copies of $z$ and at most one remainder
in $[1,J]$, additively for both values: below $T$ use $R$ itself (omit zero), otherwise use $T+((R-T)\bmod z)$.  Write $S,A$ for the periodic
tail deficits. They are subadditive by taking large representatives,
$S\le A$, $A(2r)\le2S(r)$ and $A(r)\le\lambda r$ for $r\ge0$
by progression monotonicity. The zeros of either tail form its period
subgroup: translation by a zero cannot increase the function and has
finite order modulo $z$. Thus if $k$ is the least period of $S$, the
least period of $A$ is $k$ or $2k$. Every saturated $F$-height is
a multiple of $k$; all sufficiently large multiples of $k$ saturate.
For $0\le r<2k$,
\[
 A(r)\le\min\{\lambda r,2S(r)+\lambda(2k-r)\},
 \qquad A(r)-S(r)\le\lambda k.
\]

\paragraph{A finite collision test.}
Use $s$ colours. A row of colour $i$ consists of a multiset of the
following items, with height, profit and label. All heights run from
$1$ to $J$ unless specified otherwise.
\renewcommand{\labelitemi}{\ensuremath{\bullet}}
\begin{itemize}
\item Own: $(h,F(h),\pm e_{i,h})$.
\item Foreign: $(h,0,\pm e_{j,h})$ for $j\ne i$.
\item Neutral: $(h,G(h),\pm e_{0,h})$; slack: $(1,0,0)$.
\end{itemize}
The $e_{j,h}$ are formal independent basis vectors.
Delete own items with $F(h)=\lambda h$, recording only the parity
$b_i$ of the sum of their heights divided by $k$. Exclude foreign
items of saturated $F$-height. For remaining items let $D$ be the sum
of costs $\lambda h-\text{profit}$, $H$ the total height and $v$
the sum of labels. A row is bad at $r\bmod 2k$ if
\[
 H+kb_i\equiv r\pmod{2k},\qquad D<A(r).
\]
Here either parity may be specified freely (it stands for large
saturated padding). Neutral items of zero cost are omitted (their heights are periods of $A$; when $A$ has period $k$ use congruences modulo $k$ instead throughout the row test); all other counts are bounded by $\max A$ divided by their
positive cost. This is a finite test given the recurrence data.
A collision for $s=2$ consists of one bad row of colour 1 and one
bad row of colour 2 at the same residue with identical formal vector
$v$ and opposite parities. All row comparisons are between distinct
colours. Direct enumeration may be large; Theorem~\ref{thm:threeindex} gives a polynomial test for explicit tables.

If $\max A=0$ no
row is bad; otherwise each positive-cost count is strictly below
$\max A$ divided by its cost.

\begin{theorem}[Menu threshold]\label{menu}
For $F\ne G$, the feasible pairs are precisely $q\ge2$, $m>q$,
except that $(2,3)$ is feasible if and only if there is no collision.
In particular two measurements always suffice, and the least menu
size is three or four. The constructions preserve both entire sequences.
\end{theorem}
\begin{proof}
A single query admits no branching beforehand, and reading the whole
menu dominates every tree. We first prove the obstruction for $(2,3)$.
For a first query $t$ let the others be $q_1,q_2$. We use Lemma~\ref{lem:witness} with that first query fixed. At each height $h$
and for each $i$, some pair agreeing on $t,q_i$ has separation at
least $F(h)$, since the static optimum is a minimum. Its common first
answer is the integer $a_{i,h}$. Negating and reversing the pair changes the
answer sign without changing oriented separation. A foreign item uses
one point of the corresponding pair twice. For each neutral height there are pairs for both
continuations with common first answer $a_{0,h}$ and separation
at least $G(h)$: otherwise a tree starting with $t$ could choose
a better continuation on every fibre. These arguments apply even
when $t$ is not an optimal first query.

First note that two bad rows of distinct colours with equal labels cannot both have
even parity. Indeed let $u,p$ be the heights of positive and negative
own labels in a row, $d$ the total foreign height, $w$ the neutral
and slack height. Its cost is at least
$S(u)+S(p)+\lambda d+A(w)$ by subadditivity. Equality of label
vectors implies $|u-p|\le d'$ where $d'$ is the other row's foreign
height. Take the row with larger $d$. For $u\ge p$ and $l=u-p\le d$,
\[
 A(r)\le A(2u)+A(d-l)+A(w)
 \le S(u)+S(p)+\lambda d+A(w),
\]
using $S(u)\le S(p)+\lambda l$; the reverse order is symmetric.
This contradicts badness. The same proof excludes any collision
when $A$ has period $k$, since parity then does not matter.

Suppose a collision exists, so $A$ has period $2k$. Choose a large
odd multiple $L$ of $k$ saturating $F$. For the two static witnesses
there write $a_i=a_{i,L}$. If one answer is zero put it in
the odd row by permuting colours and use multipliers one and zero. Otherwise the reduced
relation with absolute multipliers $|a_2|/g,|a_1|/g$, $g=\gcd(|a_1|,|a_2|)$, has either opposite parities or two odd
multipliers. In the former case permute the two colours of the
collision so its parities match the relation. In the latter we need
two odd rows. The even row necessarily has $|u-p|>d$ by the displayed
argument. Hence the odd row has foreign height strictly larger than
the even row's foreign height. Its own net label vector has weighted
absolute sum (weights $h$) at most the latter height. Make two copies
of the odd row, swapping colours in one. In each replace all foreign
items by just enough foreign items to reproduce the other copy's net
own labels, filling unused foreign height by slack. This preserves
cost and gives equal labels as required. Indeed, if the even and odd foreign heights are $d_0<d_1$, the net own labels of the odd row have weighted absolute sum at most $d_0$ by equality with foreign labels in the even row. Copying these labels uses at most $d_0$ of the available $d_1$ units in each copy. Both foreign height and slack cost $\lambda$ per unit; neutral labels are unchanged.

Add witness pairs componentwise, using the common labels as answer
coefficients, zero points for slack, and the absolute number of copies
of the height-$L$ witnesses indicated by the multipliers, with signs
chosen accordingly. The two rows now have equal first answer.
At every sufficiently large $R\equiv r\bmod 2k$ the remaining height
in each row is $2D'$ with $D'$ a large multiple of $k$. A static pair
$x,y$ at $D'$ yields the centred pair $\pm(y-x)$ of height $2D'$
with zero answers and full linear separation. All additions are legal
by convexity and symmetry. Both separations exceed $G(R)$ by badness.
The residue is independent of the first query; taking the maximum
threshold over the three choices defeats even radius-dependent trees.

\paragraph{Construction.}
Take $s=2$ in the absence of collisions, otherwise $s=3$.
Use coordinates $x,t,q_1,\ldots,q_s$, target $x$. We specify integer
labels modulo $M$ by two coprime components. At small radii $R<T$
encode all formal basis vectors including saturated ones by successive
powers (exponents $0,\ldots,N-1$, $N=(s+1)J$) of an odd base $B>2T+2$, modulo $B^{(s+1)J}$.
At large radii use a second component as follows. Let $\eta$ be the
minimum positive item cost including slack. Choose a power of two
$P>2+2\max A/\eta$, and $Q=P^{(s+1)J}$. Encode all nonsaturated
$F$ basis vectors and positive-cost neutral vectors by distinct powers
$P^j$, $0\le j<(s+1)J$. Zero-cost neutrals encode as zero.
For saturated $F$ vectors encode $e_{i,h}$ by
$Q2^{i-1}h/k$ modulo $2^s Q$. Take $M=B^{(s+1)J}2^s Q$
and combine by the Chinese remainder theorem. Use representatives
between zero and $M-1$ for positive basis vectors and their negatives
for negative ones.

In each row use all signed label options of the original items
(including saturated items), except slack. Denote the resulting
triples by $(h_j,a_j,f_j)$. Use separate variables $y_j,v$
per row and impose
\[
 |t|\le MR,\quad |x|\le KR,\quad Y_i=2x+Ct-q_i,
\]
\[
 \sum a_jy_j=t+Mv,\qquad
 \sum h_j|y_j|+z|Y_i-\sum f_jy_j|\le R
\]
with even $C>2\lambda$ and integer $K>CM+\lambda+2$. Choose the least admissible $B,P,C,K$ for the size estimates. The polytope uses real variables; integrality is imposed only on its lattice points.
These homogeneous symmetric constraints define a compact rational
polytope at radius one: they bound successively $y,v,Y_i,q_i$.

One correction to the row bookkeeping is required for the residual:
it acts as a zero-label item of height $z$ and profit one. Its cost
is nonnegative and its height is a period of both tails. At small
radii include it with slack in the neutral height, since $G(z)\ge1$.
At large radii simply drop it from the test, decreasing cost weakly
and preserving the residue modulo the period of $A$.

Splitting signed coefficients into units gives profit at least $|Y_i|$
and at most $F(R)$ by superadditivity, with unused height filled by
slack. For fixed $t$ suppose every row can exceed $G(R)$ in absolute
value, possibly at different points. At small radii all label vectors
are identical by balanced digit uniqueness (reduce differences
successively modulo the base). Choose the row with largest foreign
height. Its $|u-p|\le d$ by comparison with any other row, so with
$m'=\max(u,p)$ its profit is at most
$2F(m')+G(w)\le G(R)$ since $2m'+w\le R$, impossible.

On the tail every row costs less than $A(R)$. No foreign saturated
item is possible: it costs at least $\lambda k$ and the remaining
items cost at least $S(R)$ by subadditivity and periodicity.
After dropping residuals and zero-cost neutrals, reducing modulo $Q$
recovers identical remaining positive-cost label vectors by the
digit bound. Subtract their common encoded sum. The remaining
residue divided by $Q$ modulo $2^s$ is divisible by $2^{i-1}$
in row $i$, and is an odd multiple thereof exactly for odd parity.
Thus at most one row is odd. With three rows two even rows contradict
the earlier argument (foreign heights include all other colours).
With two rows either the same contradiction or a forbidden collision
results. Consequently some row bounds $|Y_i|$ by $G(R)$ throughout
the fibre. Reading $t$ then its $q_i$ bounds the diameter by $G(R)$.

For static attainment use a common additive decomposition of $R$
and own items in row $i$ with positive net basis signs; other rows
use the corresponding foreign items. For adaptive attainment use
neutral items in every row with identical positive net signs.
Take $t$ the least nonnegative representative of the resulting sum.
Either profit sign is possible at this same answer by reversing both
coefficient and label signs. For magnitude $m'=F(R)$ or $G(R)$ put
$e=m'\bmod2$, $x=(e-Ct\pm m')/2$ and set the relevant $q_i=e$,
completing other answers by their equations. At $R>0$ the positive
neutral point also has a copy with $t$ decreased by $MR$, $x$
increased by $CMR/2$ and each $v$ increased by $R$, fixing all $q_i$.
The box bounds hold and this separation exceeds $F(R)$.
Thus any path omitting $t$ on that point fails, and any path reading
$t$ there admits the opposite neutral endpoint. Static lists reading
$t$ admit the own endpoints. Radius zero is immediate.

For $q\ge3$ start with the four-coordinate budget-three construction
of Theorem~\ref{allr}, adjoining $q-3$ independent coordinates
bounded by $R$ in absolute value, each added to the target with
integer coefficient greater than $\lambda$. An omitted coordinate
on the zero auxiliary slice can vary by $R$; hence a successful tree
must read them all there, and restriction gives the original lower
bound. Reading them first gives equality. Extra menu entries can be
distinct scalar multiples of existing queries, or duplicate coordinates
enforced by linear equalities.
\end{proof}

\paragraph{Explicit obstruction.}
Take $\lambda=2$, $S=(0,1)$ and $A=(0,2,2,4)$ periodically from zero,
and subtract them from $2R$. Both deficits are subadditive
($A$ is twice the binary digit sum modulo four, where carries only
decrease digit sum), ordered and $A(2r)\le2S(r)$.
At residue three the even row uses three own units of colour 1 and height one
with signs $+,+,-$ at cost three. The odd row uses one matching
foreign unit of colour 1 in the row of colour 2 at cost two. Both costs are below four. Thus four menu
entries are necessary even without transients.

\paragraph{A gain prescribed at its minimum slope.}
The same obstruction survives a specific relaxation. Require only
$F(R)-G(R)=R\bmod4$ at every radius, without specifying the static
period. Then $F(1)\ge1$ and
\[
 2\le2F(1)\le G(2)=F(2)-2\le2\lambda-2.
\]
Thus $\lambda\ge2$, attained above. At equality $F(1)=1$ and
$F(2)=4$. Static saturation at two implies $k\mid2$, and the gain
has least period four, so $k=2$ by Theorem~\ref{thm:main}.
Along odd radii the static deficit is at most one by padding and
cannot vanish by the saturation gcd. It is integral, hence exactly
one. Even radii saturate. Thus the entire pair is forced and four
sensors are necessary at this optimum. This argument uses the gain
at heights one and two; it does not apply to a tail-only prescription.

\paragraph{Size.}
There are at most $2(s+1)J$ entries per row, hence dimension at most
$s+2+s(2(s+1)J+1)$. The label bit length is
$O(sJ(\log B+\log P)+s)$, with the other coefficients as displayed.
Use all sign inequalities in the symmetric space. A linear-size
description with nonnegative majorants describes a projection only;
the extended set itself need not be centrally symmetric.

\paragraph{Why distinct colours matter.}
Keep the displayed deficits but set $\lambda=5$. At residue three,
three own units with signs $+,+,-$ and one own positive unit with
odd padding have identical labels and costs three and one if we use
the same colour twice. This is not a collision. Foreign units cost
at least five, so between distinct colours both own net vectors
must vanish. The even row then contradicts the even-row estimate.
Thus three sensors suffice for these widths, with the very same gain.

\paragraph{Equal periods need no fourth sensor.}
Suppose $p_s=p_a=k$. In the row test adding $k$ changes neither the residue modulo $k$ nor the threshold $A(r)$. Thus for two rows of distinct colours with identical labels we may treat both parities as even. The two-even-row estimate in the proof of Theorem~\ref{menu} excludes a collision even with different transients. If $F=G$, any fixed pair $t,q_i$ in the same two-row construction gives the upper bound; the neutral endpoints and the copy for a missed $t$ still give the lower bound. This is sufficiency, not minimality for identical widths.

\section{Compressing the menu obstruction}
\label{sec:compressedmenu}
We use the free scalar menu, the all-radii conditions and the
distinct-colour test of Theorem~\ref{menu}. Put $k=p_s$, let $S,A$
denote the periodic tail deficits, and write $E(h)=\lambda h-F(h)$
for the actual static deficit. A collision is impossible when $A$ has
period $k$. Otherwise define, for $0\le t<2k$,
\[
 C(t)=2S(\lfloor t/2\rfloor)+\lambda(t\bmod 2).
\]
Arguments of $C,A$ are reduced modulo $2k$; those of $S$ modulo $k$.
For $t=2u+l$, $l\in\{0,1\}$, we have
$A(t)\le A(2u)+A(l)\le 2S(u)+\lambda l=C(t)$.

\begin{theorem}[Three-index obstruction]\label{thm:threeindex}
Suppose the least period of $A$ is $2k$. A collision exists exactly when some $0\le a,b<k$, $0\le t<2k$
satisfy, with $r=a+b+t$,
\begin{equation}\label{eq:threeindex}
 \max\{E(a)+\lambda b+C(t),\ E(b)+\lambda a+C(t-k)\}< A(r).
\end{equation}
In particular only the first $k$ static values and the two tails
matter, irrespective of how late stabilization occurs.
\end{theorem}
\begin{proof}
Orient a collision so that the first row is even. Split each label
coordinate in each row into opposite pairs and a net remainder,
all of one sign. Net remainders coincide between rows. Remove both
copies of every net neutral item: at a common shift $h$ the removed
cost is at least $A(h)$, so strict badness survives by
$A(r)\le A(r-h)+A(h)$. No parity changes. After deleting a common item of height $h$, relabel the common residue $r-h$ as $r$ for the remaining rows.

Let $a,b$ be the total heights of the net remainders of colours one
and two respectively. Each occurs once as own and once as foreign.
In the row where $a$ is foreign the cost is at least
$\lambda a+S(r-a)$: every remaining item pays its static tail
deficit and saturated padding has zero static deficit. If $a\ge k$,
then $S(r)\le S(r-a)+\lambda(a-k)$, so this cost is at least
$S(r)+\lambda k\ge A(r)$. Thus $a<k$, and similarly $b<k$.
By superadditivity the net own cost in the first row is at least
$E(a)$, and in the second at least $E(b)$.

Each opposite pair of height-$h$ items costs at least $2S(h)$,
including neutral and foreign pairs. If these half-heights sum to
$u$ and there are $l$ slack units, the residual cost is at least
$2S(u)+\lambda l$. This is at least $C(2u+l)$ because
$S(u+\lfloor l/2\rfloor)\le S(u)+\lambda\lfloor l/2\rfloor$.
The two residual heights differ by $k$ modulo $2k$ because the
padding parities differ. This proves necessity.

Conversely use a single own item of height $a$ in the first row
and its foreign copy in the second, omitting height zero; do the
reverse for $b$. These nonzero heights are available and not
saturated, since $2k\mid z$ for the common saturation step $z$.
To pay $C(t)$ write $t=2u+l$, $l\in\{0,1\}$. Use $l$ slack units
and an opposite own pair at a sufficiently large height congruent
to $u$ modulo $k$, omitting the pair if $u=0$. Such a height already
occurs in $[T,T+z-1]$; its cost per copy is $S(u)$, positive for
$u\ne0$. Use the same construction at $t-k$ in the other row.
Net labels agree; even and odd padding respectively give the common
residue. The two strict inequalities are precisely badness.
\end{proof}

\paragraph{Auditing the opening example.}
For $k=2$ we have $E(0)=0$, $E(1)=1$ and $C=(0,\lambda,2,2+\lambda)$. For each $r$ let $L_\lambda(r)$ be the minimum left side of~\eqref{eq:threeindex} subject to $a+b+t\equiv r\pmod4$. Only four pairs $(a,b)\in\{0,1\}^2$ need inspection: each determines $t$ uniquely.
\[
\begin{array}{c|rrrr}
r&0&1&2&3\\ \hline
A(r)&0&2&2&4\\
L_2(r)&2&3&2&3\\
L_5(r)&2&5&2&5
\end{array}
\]
At $(a,b,t)=(1,0,2)$ the two arms are $3$ and $\lambda$. At slope two this gives the strict inequality $3<4$ in the last column. At slope five no column gives a collision. In particular equality at $r=2$ is harmless: to defeat a strategy both pairs must have strictly greater target separation.

\paragraph{Bit complexity and the input model.}
Given explicit recurrence tables with a valid onset and saturation
step, extract the tails over one full step and find their least
periods by testing shifts (quadratic time suffices). After this,
$2k^3$ trials suffice. Multiplying by the denominator of $\lambda$
makes each trial a constant number of integer operations on
$O(L+\log(k+1))$ bits for $L$ bounding the input bit length per
number, including the slope numerator and denominator. Thus the
test is polynomial in explicit input length; with random access to
the normalized data it uses constant auxiliary words. For ordered
piecewise affine descriptions one may instead substitute each choice
of pieces for the constant number of lookups into
\eqref{eq:threeindex}. Split parity and each modular wrap into
constantly many cases, clear denominators and use integer linear
feasibility in fixed dimension (Lenstra~\cite{lenstra}). This gives
polynomial bit complexity also for binary breakpoints and rational
affine pieces on integer intervals, given $k$ and the normalized
tables. This assertion does not cover arbitrary compressed formats.

\begin{theorem}[Circuit input]
Given $k$ in binary, the slope, and polynomial-size Boolean circuits
for the indexed values of $E$ on $[0,k)$ and of $S,A$ over their
periods, under the promise of valid data with supplied least periods,
collision is PromiseNP-complete and three-sensor feasibility is
Promise-coNP-complete under polynomial-time promise-preserving
many-one reductions. Validation of the promise is excluded.
Hardness holds for periodic data from zero with $\lambda=4$ and
constant-size output alphabets.
\end{theorem}
\begin{proof}
The indices in \eqref{eq:threeindex} are a polynomial-size certificate.
For hardness take a Boolean circuit on $n$ bits, $N=2^n$, $k=8N$,
$V=\{2,\ldots,N+1\}$. Define $S(0)=0$ modulo $k$, $S(i)=1$ on $V$
and $S(i)=2$ elsewhere. Modulo $2k$ take $A(0)=0$, $A(2v)=2$
for $v\in V$, and $A=4$ at every other nonzero even residue.
At odd residues put $A(1)=4$, otherwise $A=6$, except that
$A(k+2v+1)=7$ when the circuit accepts the $n$-bit encoding of
$v-2$, $v\in V$. These lookups require only polynomial-size circuits.
One may pad with unused input bits before defining $N$ so that
$n$ bounds the original circuit size; set $E=S$ on the prefix.

Both functions have unique zeros in their displayed periods.
Subadditivity of $S$ follows from the range off zero. For $A$,
two nonzero even arguments pay at least four, and two odd ones at
least eight. An odd and a nonzero even argument pay at least eight
except possibly $1+2v$, whose target is six. Also $A(2i)\le2S(i)$,
$S\le A$, and $A(1)=4$. Thus these are valid periodic deficits by
the all-radii criterion.

In any collision the foreign costs force $a,b\le1$. If $a=0$ the
first cost dominates $A(b+t)$ since $C(t)\ge A(t)$; if $a=b=1$
the same follows from $C(t+2)\le C(t)+2S(1)$ and $S(1)\le4$.
Thus $a=1,b=0$. The second cost is $4+C(t-k)$, so badness forces
an odd target and even $t$. If $A(r)\le6$, then $C(t-k)<2$,
hence $t=k$ and the first cost is $2+2S(k/2)=6$, a contradiction.
Conversely an accepting $v$ gives $t=k+2v$, with costs six and six,
strictly below seven. This proves both reductions on valid inputs.
\end{proof}

\section{Fixed information versus optimized information}
\begin{proposition}[Fixed scalar information]
Any nonempty finite family of functions can occur as widths of individual
coordinate measurements on one compact symmetric rational polytope
with one coordinate target if and only if each is a nonnegative
integer superadditive sequence $H$ vanishing at zero, bounded by
$\mu R$ with equality at some positive integer height, for a
possibly different $\mu\ge0$ for each function.
\end{proposition}
\begin{proof}
Widths add as lower bounds by adding oriented pairs. The real maximum
at radius one is rational and attained at a rational pair, whose
denominator gives the required height. Conversely use the recurrence
argument of the menu theorem separately for each sequence to obtain
a finite list of heights $1,\ldots,J_i$ generating its values by
additive decompositions. With target $x$, impose
\[
 |x|\le KR,\quad
 2x-q_i=\sum_{h=1}^{J_i}H_i(h)y_{ih},\qquad
 \sum_{h=1}^{J_i} h|y_{ih}|\le R
\]
for integer $K>1+\max\mu_i$. These constraints are compact, rational
and symmetric. The right side has magnitude at most $H_i(R)$ by
superadditivity, and both signs are attained by signed decompositions.
Set $q_i=H_i(R)\bmod2$ and solve for integral $x$ for either sign;
all other blocks use zero coefficients and $q_j=2x$.
\end{proof}
Thus for ordered pairs with common slope the extra condition for
optimal widths is exactly centering, since common saturation follows
by taking multiples. In the box with half lengths $1,1,1/3$ and
target $x$, equality of $2x-y$ gives $|\Delta x|\le R$ and equality
of $2x-3z$ gives $|\Delta x|\le3t$, $t=\lfloor R/3\rfloor$.
The pairs $(R,R,0),(0,-R,0)$ and $(3t,0,t),(0,0,-t)$ respectively
attain these bounds. At $R=1$, comparing radii one and two, centering fails:
$2>0$. This excludes the ordered pair in every optimal model,
not either fixed measurement individually.

For equal widths $F=G$ a single measurement suffices by the proposition,
and every $m\ge1,q\ge1$ works by redundant multiples. Zero queries
suffice precisely for an everywhere even sequence: symmetry forces
evenness, and conversely use the same height budget with target
$\sum_h (F(h)/2)y_h$ and no information. A zero menu gives this
same case.

\section{Prescribing both deficits at a fixed slope}\label{sec:pair}
The gain forgets the common part of the two deficits. We now prescribe both functions, without changing the positive slope. This requires a distinction between the eventual and the all-radius inverse problems. Write $E=\Z/n\Z$ with $n\ge1$, and interpret integers in function arguments modulo $n$.

\begin{theorem}[Simultaneous realization]\label{pair}
Let $\lambda>0$ and $S,A:E\to\R$. There exists a model of Section~\ref{sec:witness} with common slope $\lambda$ and eventual deficits $S,A$, respectively, if and only if:
\begin{enumerate}
\item Both functions are nonnegative, subadditive and zero at zero.
\item $S(r)\le A(r)$ and $A(2r)\le2S(r)$ for every $r$.
\item $n\lambda\in\Z$, and $S(r),A(r)$ are both congruent to $\lambda r$ modulo one.
\item $A(1)\le\lambda$.
\end{enumerate}
Three available coordinate queries and budget two suffice, with all ordered pairs allowed. On the tail, the second query is selected by the single bit $[n\mid\tau]$. No minimality of the common period $n$ is assumed.
\end{theorem}
\begin{proof}
Necessity follows by addition of joint witnesses, centering and integrality of widths. More explicitly, on the tail the difference of widths at heights $R+n$ and $R$ equals $n\lambda$. Padding height one by a sufficiently large saturated multiple of $n$ gives $A(1)\le D_a(1)\le\lambda$. The zeros at residue zero follow by taking large multiples of a common vertex denominator and $n$.

\textbf{Two conditional costs.}
Choose an integer $M\ge\max(1,2\max A)$. On $E^2$ put
\[
 d_1(r,t)=S(r)+M[t\ne0],\qquad
 d_2(r,t)=\min_{\substack{u-v=t\\u+v+w=r}}
       \{S(u)+S(v)+A(w)\}.
\]
Both functions are subadditive: for the second, add minimizing triples componentwise. Interchanging $u,v$ proves evenness in $t$. Both costs are congruent to $\lambda r$ modulo one. Subadditivity of $S$ gives $d_2(r,t)\ge S(r)$, with equality at $t=r$ by using $(r,0,0)$. When $t=0$, the cost of every triple is at least $A(2u)+A(w)\ge A(r)$, with equality for $(0,0,r)$. For arbitrary $t$ the triple $(t,0,r-t)$ costs at most $2\max A$. Hence
\[
 \min_t d_i(r,t)=S(r),\qquad
 \min_t\max_i d_i(r,t)=A(r).
\]
Indeed at zero the maximum is $d_2=A(r)$; off zero it is $d_1\ge A(r)$. Also $d_i(1,0)\le\lambda$, a crucial restriction for unused capacity.

\textbf{A polytope with moves of different heights.}
Let $D=\max_{i,r,t}d_i(r,t)$. Choose a positive multiple $N$ of $n$ with $\lambda N\ge D+1$. Choose a positive even integer $C>2\lambda$ and an integer $K>Cn+\lambda+1$. Use $|\tau|\le nR$, $|x|\le KR$ and $Y_i=2x+C\tau-q_i$. For each block $i$ introduce one variable $z_j$ per entry of the following list of triples (height, answer contribution, value), with block indices suppressed:
\[
 (h_j,b_j,f_j)=(N+r,t,\lambda(N+r)-d_i(r,t))
 \quad(0\le r,t<n),\qquad (n,0,\lambda n).
\]
All values are nonnegative integers. Add a variable $v$ per block and impose
\[
 \sum_j b_j z_j=\tau+nv,\qquad
 \sum_j h_j|z_j|+N\left|Y_i-\sum_j f_j z_j\right|\le R .
\]
These are rational symmetric polyhedral constraints after sign expansion. The bounds successively control $z,v,Y_i,q_i$; all variables vanish at radius zero. At unit radius the origin satisfies all inequalities strictly. For $n>1$ one may eliminate one variable with $b_j=1$ per block, and for $n=1$ eliminate $v$; these unit pivots preserve the integer lattice and the four distinguished coordinates.

\textbf{Upper certificate.}
For either sign $\sigma$, split integral $\sigma z_j$ into signed units. Give each unit label $(h_j,\pm b_j)$ and charge $\lambda h_j\mp f_j$. For an ordinary positive unit this is the table price; for a negative one it is at least the price by evenness and $f_j\ge0$. The extra height-$n$ move has label zero and nonnegative charge. Each signed unit of the integral residual $\sigma(Y_i-\sum_j f_jz_j)$ uses height $N$, with label zero and charge $\lambda N\mp1\ge0$. Unused capacity consists of units with label $(1,0)$ and charge $\lambda$, sufficient by $d_i(1,0)\le\lambda$. The labels add to $(R,\sigma\tau)$ modulo $n$, and the charges to $\lambda R-\sigma Y_i$. Thus
\[
 |Y_i|\le m_i:=\lambda R-d_i(R,\tau).
\]
Over the reals $|Y_i|\le\lambda R$ follows directly from $f_j\le\lambda h_j$ and $\lambda N\ge1$.

\textbf{Equality and free order.}
For $R\ge N$ write $R=N+r+ln$ with $0\le r<n$ and $l\ge0$. To attain $Y_i=\sigma m_i$, use one ordinary move indexed by $(r,\sigma\tau\bmod n)$ and $l$ extra moves, all with sign $\sigma$, and residual zero. The answer equation holds for an integral $v$. For either sign, $e=m_i\bmod2$, $q_i=e$, $x=(e-C\tau+\sigma m_i)/2$ give integral endpoints inside the box. Complete the other block at its positive endpoint and set its query coordinate accordingly. Thus the conditional diameter is $m_i$ for the worst second answer. Every residue occurs and the two optimizations above give $\lambda R-S(R)$ and $\lambda R-A(R)$ for a first query $\tau$.

For a first query $q_i$, take a minimizing representative $0\le\tau<n$ for $d_i$ and the same first answer $e$. The two endpoints guard continuation $\tau$. Copy the positive endpoint at $\tau-nR$, adding $R$ to both $v$ variables and $CnR/2$ to $x$. This preserves both answers and respects the box. The separation $CnR/2$ exceeds $\lambda R$. This gives the required obstruction for the other query and for repetition. The widths therefore have the claimed eventual formulas, which also identify the slope by boundedness of the deficits in Theorem~\ref{thm:main}.
\end{proof}

\paragraph{Which words admit a positive slope?}
Let $k$ be the least static tail period. On the tail the diameter gain $\Delta=W_s-W_a$ is a word satisfying
\begin{equation}\label{word}
 U\in\Z_{\ge0}^{2k},\quad U_0=0,\qquad
 |U_{r+k}-U_r|\le U_k\quad(0\le r<k).
\end{equation}
Indeed Theorem~\ref{thm:main} lets us work modulo $2k$. Since $S(r+k)=S(r)$ and $A(k)=U_k$, apply subadditivity of $A$ twice with summand $k$. The least period of $A$ is $k$ if $U_k=0$ and $2k$ otherwise.

Conversely put $B=\max(1,\max U)$, $S(r)=B[k\nmid r]$, $A=S+U$ and $\lambda=2B$. If both summands are nonzero modulo $k$, their static deficits sum to $2B\ge\max A$. If one summand is a multiple of $k$, subadditivity of $A$ follows from~\eqref{word}; that of $S$ is immediate. For $k\mid r$ we have $A(2r)=0$, and otherwise $A(2r)\le2B=2S(r)$. The phases and unit bound hold. Theorem~\ref{pair} gives an eventual realization, with the zero set of $S$ enforcing least period $k$.

\begin{corollary}[Finite optimization of the eventual slope]\label{minimum}
For a word satisfying \eqref{word} with prescribed least static period $k$, the smallest positive slope for eventual realization is computable by finite search.
\end{corollary}
\begin{proof}
Use $n=2k$ and $B=\max(1,\max U)$. The static width increases by $k\lambda$ on the tail after a shift by $k$, so test $\lambda=j/k$ for $1\le j\le 2Bk$ in increasing order. The last candidate is feasible by the preceding construction. For each, enumerate $S$ on $0\le r<k$ with $0\le S(r)\le\lambda r$ and $S(r)\equiv\lambda r\bmod1$. Repeat it twice and set $A=S+U$. Require least period $k$ for $S$ and check Theorem~\ref{pair}. The search is finite and exhaustive since $S(r)\le A(r)\le rA(1)\le\lambda r$ for positive representatives. If zero slope is admitted it is possible exactly for $k=1$ and the zero word. Theorem~\ref{polyopt} below improves this enumeration.
\end{proof}

\paragraph{Example.}
For $k=2$ and $U=(0,1,0,1)$, centering alone at residue one does not force a positive static deficit. Least period two does: $S(1)>0$. Thus $\lambda\ge1+S(1)>1$. The candidate $\lambda=3/2$, $S=(0,1/2,0,1/2)$ and $A=(0,3/2,0,3/2)$ satisfies all four conditions, so the exact minimum is $3/2$.

\begin{corollary}[No increase in minimum slope]\label{same}
Every pair in Theorem~\ref{pair} can be prescribed from radius zero at the same slope with budget three. Thus for any admissible gain word and prescribed least static period, the minimum positive slope is the same for eventual and all-radius realization in the unrestricted model.
\end{corollary}
\begin{proof}
Set $F(r)=\lambda r-S(r)$, $G(r)=\lambda r-A(r)$ for all $r\ge0$. The unit bound gives $A(r)\le rA(1)\le\lambda r$, and the remaining conditions of Theorem~\ref{allr} follow directly with $z=n$. Conversely any all-radius realization has the specified tail.
\end{proof}

\section{The cost of a gain word}\label{sec:cost}

\subsection{A real optimization problem with exact phase recovery}
Fix the least static period $k$ and a nonnegative integral word $U$ modulo
$2k$ with $U_0=0$ and $|U_a-U_{a+k}|\le U_k$.
We use Theorem~\ref{pair} and Corollary~\ref{same} as geometric inputs: for a positive slope $\lambda=j/k$,
$j$ integral, the deficits are $S$ modulo $k$ and $A=S+U$ modulo $2k$.
Both must be subadditive, $S_0=0$, $S_i>0$ off zero,
$S_i\equiv i\lambda\bmod 1$, $2S_a\ge A_{2a}$ and $A_1\le\lambda$.
These tests suffice both eventually and from radius zero. In particular
positivity fixes the least static period, not just a period.
For $k=1$ the only static deficit is zero and the answer is
$\max(1,U_1)$. Assume henceforth $k\ge2$.

For $a,b$ modulo $2k$ write $c=a+b$ and let $e_a$ denote the unit row
indexed by $a\bmod k$, with $e_0=0$ (the zero coordinate is suppressed).
Form rows and right sides
\[
 M_{ab}=e_a+e_b-e_c,\qquad
 p_{ab}=\max(0,U_c-U_a-U_b,{\bf1}_{a=b}U_c).
\]
Append rows $e_i$ with right side $1/k$ for $1\le i<k$.
Write $M,p$ for the augmented arrays and $B=\max(1,\max U)$.

\paragraph{Exact dual formula.}
With $x_0=0$ we have
\[
 t=\min_{Mx\ge p} x_1
   =\max_{y\ge0,\ M^{\mathsf T}y=e_1^{\mathsf T}}p^{\mathsf T}y,
 \qquad
 \lambda_* = U_1+\lceil kt\rceil/k .
\]
Indeed the rows encode precisely both subadditivities and centering,
with positivity strengthened to the smallest possible positive grid value.
The constant $B$ off zero is feasible: when one summand is zero modulo
$k$ use the opposite-pair condition (centering there has right side zero);
otherwise the slack before subtracting the penalty is at least $B$.
The sublevels are bounded by $x_i\le i x_1$. Linear programming duality and basic solutions~\cite{schrijver} apply, with free primal variables before the explicit bounds. Equality $a=b$ in the penalty is modulo $2k$, not merely modulo $k$. For any feasible real vector put
\[
 R_j(x)_i=ij/k+\lceil x_i-ij/k\rceil .
\]
Each rounded sum minus an integral penalty belongs to the target phase
and dominates the old target, hence dominates its rounding. Bounds below
persist. The unit cap is preserved whenever $x_1\le j/k-U_1$, since
the cap itself belongs to that phase. Conversely every phased solution
is feasible in the relaxation. This proves the claim without any search.

A dual vector is a fractional hypergraph flow, not an ordinary network flow: a rule consumes $a,b$ and produces
$c$, collecting the penalty; a singleton row consumes a label for
$1/k$. Net consumption is one unit at label 1. Zero labels are free; the balance equations
allow circulating mass. An optimal basic certificate uses at most $k-1$
rows. A phased witness at $j$ and such a vector with
$p^{\mathsf T}y>(j-1)/k-U_1$ certify optimality; replacing $j-1$ by
a proposed numerator certifies its infeasibility. Invalid opposite pairs
already contradict subadditivity with the summand $k$.

In particular, for an optimizer choose $j=kU_1+\lceil kt\rceil$. Then $t\le j/k-U_1$, whereas any smaller integer numerator would force $x_1<t$ by the unit bound.
\paragraph{What is strongly polynomial?}
For an explicit word with $k\ge2$, put $B=\max(1,\max U)$.
The relaxation has $k-1$ unknowns
and at most $4k^2+k-1$ rows. Set $v=kx$ so the right side is $kp$;
do not multiply the constraint matrix by the input gains.
The coordinates are nonnegative by the singleton rows, so standard
equality form only requires surplus columns $-I$. Entries are bounded
by two, including repeated labels. Any square minor of the augmented
constraint matrix (excluding the right side) expands along
the surplus columns to zero or, up to sign, an
original minor, at most $3^{k-1}$ in magnitude by Hadamard's inequality.
Thus the arithmetic operation count for the LP is polynomial in $k$
alone by Tardos~\cite{tardos}. This statement concerns the explicit
word, not a succinct encoding of exponentially many residues.

An optimal vertex exists by the bounded sublevel argument. In the
original $v$ variables Cramer's rule gives a common denominator at most
$3^{k-1}$ and absolute numerators bounded by
$(k-1)kB\,3^{k-2}$, by expansion along the replaced column.
These are output bounds, not bounds on every intermediate LP quantity.
The LP algorithm has polynomial encoding complexity. If needed, a vertex
can also be selected by successively minimizing coordinates on the
optimal face, fixing earlier coordinates by unit rows. These faces
retain original vertices and hence the same output bounds.
Extract $k-1$ independent tight original rows by exact elimination
and recompute the vertex by determinants using elimination in a
common-denominator representation before applying quotient operations.
For $v_i=N_i/D$, $D>0$, use
$\lceil(v_i-ij)/k\rceil=-\lfloor(ijD-N_i)/(kD)\rfloor$.
Put $j=kU_1+\lceil v_1\rceil$. For the witness return
\[
 S_i=\frac{ij}{k}+\left\lceil\frac{v_i-ij}{k}\right\rceil .
\]
Indeed $j-kU_1$ is an upper bound on $v_1$ in the correct phase.
Adding two rounded coordinates and subtracting an integral penalty
preserves the target phase even across a wrap, so the rounding lemma
applies simultaneously to every row. There are $O(k)$ additional
integer quotient operations on $O(k+\log(kB))$-bit operands. Thus the
whole computation is polynomial in bits and strongly polynomial in
operation count if integer quotient on explicitly represented integers
is included. The LP alone requires no such qualification.

\section{Polynomial optimization of the slope}
\begin{theorem}\label{polyopt}
For an explicit admissible word $U$ of length $2k$, the minimum positive slope in Corollary~\ref{same} and a witnessing pair of deficits can be computed in polynomial bit complexity.
\end{theorem}
\begin{proof}
Test $\lambda=j/k$ as in Corollary~\ref{minimum}. Use $k$ unknowns $s_i=kS(i)$, indexing them modulo $k$, and index $U$ modulo $2k$. For each $a,b$ modulo $2k$, put $c=a+b$ modulo $2k$ and
\[
 p_{ab}=k\max\{0,U_c-U_a-U_b,[a=b]U_c\}.
\]
The two subadditivity requirements and centering are exactly
\[
 s_c\le s_a+s_b-p_{ab}.
\]
We require $s_0=0$, $s_i>0$ for $0<i<k$ by the zero-set argument above, $s_i\equiv ij\pmod k$ and $s_1\le j-kU_1$. Start with upper bounds $d_i=i(j-kU_1)$ for $0\le i<k$, valid by repeated subadditivity. In parallel replace each bound by the minimum of itself and all $d_a+d_b-p_{ab}$ targeting it. Congruences persist. Reject any violation of the lower bounds or the unit condition (for $k=1$ check the latter explicitly). At a fixed point the bounds themselves are a solution.

To justify termination, view a bound after $h$ rounds as the minimum cost of a binary tree of height at most $h$ with that root label. Leaves cost the initial bounds; a rule adds its child costs and subtracts $p_{ab}$. If a feasible vector exists, induction bounds every tree cost below by the corresponding feasible entry. Whenever a label repeats along a path, the cost of the outer subtree minus that of the inner subtree is nonnegative: a negative difference could be repeated arbitrarily often with the same side trees, contradicting the lower bound. Replacing the outer subtree by the inner one therefore never increases cost. Pruning leaves paths with at most $k$ labels, so round $k$ must agree with round $k-1$ under feasibility. Otherwise reject. This also proves that the accepted vector is componentwise greatest.

Increasing $j$ by one adds $i$ to each feasible $s_i$ for $0\le i<k$: reduction of sums modulo $k$ can only help the inequalities. Positivity and the unit condition persist. Binary search thus needs $O(\log(2Bk+1))$ tests with $B=\max(1,\max U)$. Each uses $O(k^3)$ arithmetic operations. Trees of height $k$ have at most $2^{k+1}-1$ nodes, so all costs have $O(k+\log(2Bk+1))$ bits. Recover $S=s/k$ and $A=S+U$.
\end{proof}

\section{Smaller selectors in special cases}

\begin{proposition}[Two measurements for equal least periods]\label{equalbudget}
If the two functions of Theorem~\ref{pair} have the same least period $k$, the all-radius realization in Corollary~\ref{same} needs at most two measurements from three coordinates, with all orders allowed.
\end{proposition}
\begin{proof}
For $k=1$ the deficits vanish and $\lambda$ is integral. Use
$|x|\le\lambda R$, $|t|\le R$ and $|2x-q_i|\le\lambda R$ for $i=1,2$.
Asking $q_1$ bounds the diameter by $\lambda R$, while
$t=0$, $q_1=q_2=e=\lambda R\bmod 2$ and $x=(e\pm\lambda R)/2$
give both endpoints for every order. This avoids needing a unit
pivot after the height-one labels are removed.

For $k>1$ use $T=0$, $z=k$ in Theorem~\ref{allr}. A normalized nonnegative subadditive function on a finite cyclic group has zeros exactly at its periods: a zero gives a nonincreasing chain around a finite cycle. Thus $S(h)>0$ for $1\le h<k$. Replace the first-type vector labels of height $k$ by zero, retaining the dummy unit. Count those relabelled moves in $u,p$ by their original directions. Define
\[
 \epsilon=\min(\{\lambda\}\cup\{S(h):1\le h<k\}),\qquad
 L> k\max A/\epsilon+k
\]
with $L$ an integer. Encode a vector $(a,d)$ by $a+Bd$ with $B=2L+1$, using a single answer $t$ modulo $B^2$. Replace the vector equation by its scalar version with this modulus, take $|t|\le B^2R$, $Y_i=2x+Ct-q_i$ and $K>2CB^2+\lambda+1$.

If $|Y_i|>G(R)$ then the sum of the costs $\lambda h_j-|f_j|$ over all units is less than $A(R)$, by the triangle inequality and nonnegative residual and slack costs. Every unit carrying a nonzero vector costs at least $\epsilon$. Hence both components of the total vector have absolute value less than $L$. Such a vector is uniquely recovered by taking the centered residue modulo $B$, subtracting it, dividing by $B$ and centering again. Select the block with smaller absolute decoded component. If that block violated the bound, its true vector would have been recovered. Its own component is congruent to $u-p$ modulo $k$ even after the label change, and the other has magnitude at most $d$ in the notation of Theorem~\ref{allr}. The tail argument there applies at every radius, a contradiction.

For static endpoints encode $(R\bmod k)e_i$, using copies of the zero-labelled height-$k$ move and one remainder; the other block uses at most $R$ dummy units. The simultaneous endpoints at zero are unchanged. For a missed scalar answer use the copy at $-B^2R$ from zero as above. This proves both lower bounds.
\end{proof}

\paragraph{A transient extension of Proposition~\ref{equalbudget}.}
In Theorem~\ref{allr}, two queries out of three still suffice if
$Z_s=Z_a$, without requiring periodic deficits from zero.
Indeed, take the same $T,z$ and put $J=T+z$. Omit every first-type
move of height $h$ with $F(h)=\lambda h$. Its value is already
available as $G(h)$ at label zero. If $F(1)=\lambda$, both sequences
are linear by superadditivity and Corollary~\ref{same} with
Proposition~\ref{equalbudget} applies. Otherwise the height-one
first-type moves remain. Put
\[
 M=\max_{R\ge0}(\lambda R-G(R)),\qquad
 \eta=\min\bigl(\{\lambda\}\cup
 \{\lambda h-F(h):1\le h\le J,\ F(h)<\lambda h\}\bigr).
\]
The maximum is finite by recurrence and $\eta>0$. Use the scalar
encoding and box constants of Proposition~\ref{equalbudget} with
integer $L>JM/\eta+J$. A violation costs less than $M$ in total
deficit; every vector-carrying unit costs at least $\eta$ and
contributes at most $J$ to either component. Thus both decoded
components would be exact. In the notation of Theorem~\ref{allr},
the selected block would have $|u-p|\le d$, now without a congruence.
Consequently $2\max(u,p)+w\le R$, and the small-radius proof gives
$|Y_i|\le G(R)$ at \emph{every} radius, a contradiction.
For a static endpoint decompose $R$ as in Theorem~\ref{allr},
substituting zero-vector moves for omitted heights. Encode the sum
of the remaining heights along axis $i$, at most $R$; the other
block uses that many dummy units. The scalar answer has magnitude
at most $BR$. The simultaneous endpoints, missed-answer copy and
unit pivots are unchanged. This condition is sufficient only:
equality of the two tail periods need not imply equality of the
two saturation sets at small radii.

\paragraph{A doubled-period case at the optimum.}
For $k=1$ and $U=(0,H)$ with integer $H>0$, two coordinate
measurements suffice from zero at the minimum slope $H$.
More generally suppose the periodic data of Corollary~\ref{same}
have period $2k$, with $S$ of least period $k$, $U$ supported
only at $k$, $U_k=H>0$, and $S(r)\ge H$ for $0<r<k$.
Use the scalar layout of Proposition~\ref{equalbudget}, but take
modulus four, $|t|\le4R$, $K>8C+\lambda+1$, and $z=2k$.
In block $i=1,2$ use the triples
\[
 (h,0,G(h))\quad(1\le h\le 2k),\qquad
 (k,\pm i,F(k)),\qquad (1,3-i,0).
\]
Keep the signed budget and residual of Theorem~\ref{allr}.
Both blocks have a unit pivot. The static bound follows by
superadditivity of $F$. Only $R\equiv k\bmod 2k$ needs improvement.
Then $|Y_i|>G(R)$ would require total deficit below $H$.
Every zero-label move except height $2k$ costs at least $H$;
dummy units and slack cost $\lambda\ge H$ by the unit bound
(for $k>1$ use $S(1)\ge H$). Residual units cost at least
$2k\lambda-1\ge H$. Hence only height-$2k$ zero labels and
height-$k$ signed labels remain, with an odd number of the latter.
Thus $t$ would be odd for block one and even for block two.
Select block two at odd answers and block one otherwise.

At $t=0$ both blocks attain $\pm G(R)$ by period decomposition.
For static attainment at the exceptional residue use one height-$k$
move with actual label $i$ and fill with height-$2k$ moves; the
other block uses one dummy. At other residues $F=G$.
The same endpoint parity and missed-answer copy at $t=-4R$
give the lower bounds for arbitrary orders. For $k=1$ take
$S=0$, $A=U$ and $\lambda=H$; the unit bound proves optimality.
For larger $k$ this argument preserves the specified slope but
does not assert that every minimizer satisfies the extra conditions.

\section{Three sensors for a gain prescribed from zero}
\label{sec:wordmenu}
The gain is required to equal an integral nonnegative periodic word
$U$ at \emph{every} radius, with $U_0=0$. We first prescribe the
least static tail period $k$, so $U$ is read modulo $2k$ and satisfies
$|U_i-U_{i+k}|\le U_k$. Take any feasible positive slope $\lambda$,
in particular the minimum from the phase formula. We do not prescribe
the common transient of the two deficits.

\paragraph{The maximal initial deficit.}
For positive integers $a,b$ put
\[
 P(a,b)=\max\{0,U_{a+b}-U_a-U_b,\mathbf1_{a=b}U_{a+b}\}.
\]
Here equality in the indicator is equality of integers.
Set $D(0)=0$ and compute in increasing order
\begin{equation}\label{eq:prefixdp}
 D(h)=\min\left(\lambda h-U_h,\
 \min_{1\le a<h}\{D(a)+D(h-a)-P(a,h-a)\}\right)
 \qquad(h\ge1)
\end{equation}
with empty minimum $+\infty$. Only $h<k$ will be needed.
For any feasible pair its actual static deficit $E(h)$ satisfies
$E(h)\le D(h)$: the first bound is nonnegativity of $G$, the others
are the two subadditivities and centering. Induct on $h$.
Conversely every feasible periodic tail $S$ satisfies $S(h)\le D(h)$
by the same induction applied to its periodic realization from zero.
All terms at height $h$ have phase $\lambda h$ modulo one.

\begin{theorem}[Canonical prefix and exact word test]\label{thm:wordmenu}
At the specified feasible positive slope $\lambda$ and least static period $k$ (so $k\lambda\in\mathbb Z$), three sensors with
budget two suffice if and only if there is a vector $S$ on
$\mathbb Z/k\mathbb Z$ satisfying the following finite tests.
\begin{enumerate}
\item $S_0=0$, $S_i>0$ off zero, $S_i\equiv i\lambda\bmod 1$.
Both $S$ and $A=S+U$ are subadditive on $\mathbb Z/(2k)$,
$A(2i)\le2S(i)$, and $A(1)\le\lambda$.
\item If $U_k>0$, for every $0\le a,b<k$, $0\le t<2k$, require
\[
 S(a+b+t)+U_{a+b+t}\le
 \max\{D(a)+\lambda b+C(t),D(b)+\lambda a+C(t-k)\}.
\]
Here $C$ is computed from the unknown $S$ as in
Theorem~\ref{thm:threeindex}.
\end{enumerate}
Whenever possible one may use actual static deficit $D(h)$ below
$k$ and $S(h)$ thereafter. In particular no search over transient
lengths is necessary.
\end{theorem}
\begin{proof}
Any feasible realization passes the first test by the tail criterion.
If $U_k>0$ then $A$ has least period $2k$; otherwise its period is
$k$ by the opposite-pair condition. The obstruction theorem and
$E\le D$ imply the second test. This argument uses the realized
tail, not a particular optimum selected by linear programming.

Conversely splice $E=D$ below $k$ to $E=S$ at and above $k$.
Then $E\ge S$ and $E+U\le\lambda h$, the latter on the tail by
$A(h)\le hA(1)$. For a sum below $k$ the required inequalities
hold by \eqref{eq:prefixdp}; for a sum at least $k$ the left side
is the tail value, while both inputs dominate their tail values.
This proves both subadditivities and centering, including a doubling
across the splice. Arguments zero give identities or the trivial
zero bound. The phase gives integral widths, order follows from
$U\ge0$, and $2k$ saturates both. Thus the all-radii conditions
hold. The second test now excludes every collision. Apply
Theorem~\ref{menu}; for identical widths use one fixed sensor with
redundant readings. Indeed use $z=2k$ and $J$ as in the menu theorem,
\[
 \sum_{h=1}^J h|n_h|+z|2x-q-\sum_h F(h)n_h|\le R,\quad
 |x|\le KR,\qquad K>\lambda+1
\]
with integral $K$ and sensors $q,2q,3q$. Superadditivity and
$F(z)\ge1$ give $|2x-q|\le F(R)$. An additive decomposition of $R$
with either sign realizes $x=(q\pm F(R))/2$ at $q=F(R)\bmod 2$.
\end{proof}

\paragraph{A transient strictly reduces the optimal menu.}
Take $k=4$ and $U=(0,0,1,0,2,1,3,0)$. Centering gives $S_2\ge1$,
while $A_6\le A_1+A_5$ gives $S_2+2\le2S_1$.
Thus $\lambda\ge3/2$. At equality $S_1=3/2$, $S_2=1$;
$2S_3\ge A_6=4$, $S_3\le S_1+S_2$ and phase force $S_3=5/2$.
The resulting $A=(0,3/2,2,5/2,2,5/2,4,5/2)$ satisfies the tests:
$S$ is the sum of weights $3/2,1$ on the low and high bits,
and for subadditivity of $A$ only target 6 needs checking among
nonzero summands since all others cost at most $5/2$; the pairs
$(1,5),(2,4),(3,3),(7,7)$ all pay at least four.
Centering follows by substitution. With no transient,
$(a,b,t)=(2,0,4)$ gives costs three and three below four.
But \eqref{eq:prefixdp} gives $(0,3/2,2,7/2)$. In a collision
$a$ cannot be zero or one since $D(a)=\lambda a$ there and
$C(t)\ge A(t)$. Nor can $a=3$, by the second cost. For $a=2$
the second cost is at least three, forcing target 6 and $b=0$
since $D(b)\ge3/2$ for positive $b$. Now $t=4$ and the first
cost is four. Thus three sensors suffice only by allowing a
transient at this prescribed period and minimum slope.

\paragraph{Effective selection of the common deficit.}
The prefix costs $O(k^2)$ operations. At a supplied slope the test
for an explicit word is in NP: each candidate satisfies
$0\le S_i\le i\lambda$ on least representatives and has denominator
dividing $k$. Verification takes $O(k^3)$ operations. An exact
deterministic alternative is to choose a winning arm of every maximum
without requiring it to dominate the other arm, and test the resulting
rational linear system, replacing strict
positivity by $S_i\ge1/k$ and dropping phases. Round a feasible real
solution upwards coordinatewise to the required phases, fixing zero.
Ordinary rows survive since penalties are integral. Each chosen arm
also survives: writing $t=2u+l$, the first arm has phase
$\lambda(a+b+t)$ after rounding, dominates its old value and hence
the rounded target including integral $U$. The second has the same
phase since $k\lambda$ is integral. The cap at one belongs to its
phase. Thus this algorithm uses $2^{O(k^3)}$ polynomial-size LP
tests, not an enumeration growing with the magnitude of the entries.
The constraints are closed under coordinatewise maximum: take the
solution furnishing the left coordinate and increase the right
coordinates. Hence a greatest feasible vector exists if any does,
by finiteness of the phased grid. This does not claim polynomial
time for the disjunctive search.

\paragraph{When the least static period is not supplied.}
Let $n$ be the least period of a nonzero word $U$. Minimize
$x_1+U_1$ on $\mathbb Z/n\mathbb Z$ with $x_0=0$, $x\ge0$,
$x,x+U$ subadditive and $(x+U)(2i)\le2x_i$. Denote the optimum
by $\mu$. The LP is feasible by a sufficiently large constant off
zero; sublevels are bounded by $x_i\le i x_1$. Also $\mu>0$
since otherwise $x+U$ vanishes by subadditivity.
For any realization minimize its tail $S$ over each residue class
modulo $n$ (use a common period). Choosing minimizing representatives
for the inputs proves both subadditivities and centering of the
projection, and its objective is at most the realized slope.
Conversely repeat an LP optimizer modulo
$L=\mathrm{lcm}(n,\mathrm{den}(\mu))$, where $\mathrm{den}$ is
the reduced positive denominator. Round up at each residue $i$ to
the phase $i\mu$ modulo one. The same integral-penalty argument
preserves the constraints and unit cap; no strict positivity away
from zero is imposed. The tail criterion realizes this pair from
zero. Thus $\mu$ is the exact unrestricted minimum, with no
assumption that its denominator divides $n$.

\begin{theorem}[Finite reduction for unrestricted periods]
At the unrestricted minimum $\mu$ for a nonzero word, either the
following construction already gives three sensors or only finitely
many explicitly bounded static periods need be tested. The same
procedure works at any specified feasible rational slope, using
that slope instead of $\mu$ and recomputing $L$.
\end{theorem}
\begin{proof}
Use \eqref{eq:prefixdp} conceptually for all heights at the chosen
slope. Put $M_i=\min_{h\ge0,\ h\equiv i\bmod L}D(h)$.
These minima exist: a phased periodic realization modulo $L$ is
obtained by lifting the LP optimizer as above (the new cap is no
smaller), so the costs are nonnegative on a discrete grid.
The vector $M$ is phased, $M_0=0$, and $M_1+U_1\le\mu$ at the
minimum. Taking minimizing heights proves both subadditivities;
for centering take the same height twice. Hence $M,M+U$ are
feasible periodic tails. They dominate every feasible phased
periodic vector of period dividing $L$ by the prefix bound.

Here is a finite way to compute $M$ and heights attaining it.
Use binary derivations with labels modulo $L$, leaves $i$ of
height $i\in[0,L-1]$ and cost $\mu i-U_i$, and internal rules
adding labels and subtracting the penalty $P$ with equality now
tested modulo $L$. At a different chosen slope replace $\mu$ by
that slope throughout. Actual prefix derivations reduce to these
rules without increasing cost: reduce leaf heights, and the extra
diagonal penalties can only lower cost. Conversely $M$ lower
bounds each tree by its inequalities, including diagonal rules.
Thus the minima are exactly $M$. A repeated label on a path can be
pruned without increasing cost: a negative cost difference between
outer and inner subtrees could be iterated, contradicting the lower
bound. Hence minimum trees have representatives with at most $L$
vertices on each path. To recover actual heights at a diagonal rule,
use twice the same child tree, choosing the one with smaller cost
and recursively making the same replacement below. This does not
increase cost or depth and makes integer equality literal; zero
leaves contribute no penalty and can be dropped. Off-diagonal
children necessarily have different actual heights. The resulting
sum $h\le (L-1)2^{L-1}$ of leaf heights has $D(h)=M_i$, by the
two opposite bounds. Parallel min-plus updates for $L$ rounds
with a stored minimizing derivation suffice; retain the old tree on ties.

If $M$ has no nonzero zero residue, its least period is $L$, and
$M+U$ has that same period since its zeros coincide. There is no
collision. Otherwise choose a nonzero residue with $M_i=0$ and
recover its positive height $h$. Every realization of the gain
from zero at this slope has $0\le E(h)\le D(h)=0$. Consequently
its static period divides $h$. Write $\lambda$ for the selected slope,
$d$ for its denominator. Phase gives $d\mid i$. Translation by $i$
preserves $M$ by subadditivity and finite order. Centering gives
$(M+U)(2i)=0$, so translation by $2i$ preserves both vectors.
Hence $n\mid2i$, $L\mid2i$, forcing $i=L/2$ and $h=(L/2)c$
with $c$ odd. Also $n\nmid i$, since otherwise $L\mid i$, and
$U_i>0$ since another zero of $M+U$ at $i$ would give $n\mid i$.
Every candidate has $d\mid k$ and $n\mid2k$, hence $L\mid2k$.
Together with $k\mid h$ this leaves exactly the arithmetic candidates
$k=(L/2)e$ for positive $e\mid c$. All have $U_k=U_i$.
Check the opposite-pair condition and Theorem~\ref{thm:wordmenu}
for each. This covers all periods,
including those not dividing $L$. The bound is for decidability,
not a polynomial bit bound.
\end{proof}

For the zero word with unrestricted period and positive slope there
is no positive minimum: a single unobserved integer coordinate in
$[-1/d,1/d]$ has width $2\lfloor R/d\rfloor$ with zero gain.
With prescribed $k$ the earlier positive optimization applies.
If zero slope is admitted the identically zero pair suffices for
the zero word. The prefix bound used here depends on prescribing
the gain at every height, not just eventually.

\section{Conclusions and scope}
For unequal widths the minimum budget is two. At that budget what matters is whether first answers can coincide across \emph{different} continuations. Equal periods remove the obstruction; when the period doubles the three-index test detects it exactly. The example with gain $R\bmod4$ explains why a word alone, without a slope, cannot select between three and four sensors.

Testing a given pair by examining at most $2k^3$ triples does not give a polynomial search for a common deficit. Bounding the dimension, facet count or coefficients also changes the problem. The supplement separates the cube constructions, alternative selectors, dimension bounds and feedback chains from the threshold proof. Proposition~\ref{equalbudget} gives an independent construction for equal periods; Theorem~S2 in the supplement instead allows the slope to vary.

\clearpage
\setcounter{section}{0}
\setcounter{theorem}{0}
\setcounter{equation}{0}
\renewcommand{\thesection}{S\arabic{section}}
\renewcommand{\thetheorem}{S\arabic{theorem}}
\renewcommand{\theequation}{S\arabic{equation}}
\section*{Mathematical supplement}

We investigate what changes under constraints on geometry, description size or feedback depth. We also give alternative constructions and boundary checks. Section~\ref{sec:witness} of the article defines the model and joint witnesses. Its Theorems~\ref{allr} and~\ref{menu} give the three-reading construction and the exact two-reading threshold, respectively. Numbers prefixed by S refer to this supplement; unprefixed results refer to the article.

\section{Related work and scope}
The earlier preprint~\cite{prior} also treats joint witnesses, optimal faces, the three-dimensional cube example and effective period bounds. We include these connections as background for the inverse and resource-constrained constructions.
The usefulness of sequential choice of measurements depends on the admissible input class and on the error criterion.
For linear functional recovery on convex symmetric classes, Bakhvalov~\cite{bakhvalov} proved optimality results for linear methods.
Gal and Micchelli~\cite{gal} identified estimation problems for which sequential procedures do not improve the convergence rate.
The radius-of-information formulation is developed in~\cite{traub}, and Novak~\cite{novak} surveys conditions under which adaptivity helps.
More recently, Krieg, Novak and Ullrich~\cite{krieg} studied how adaptivity and randomization affect approximation on convex sets.

The advantage of adaptation on nonconvex classes is already familiar from quadrature~\cite{huerta}. Kon and Novak~\cite{kon} compare adaptive and nonadaptive information for linear problems in Banach spaces. A related recovery problem with noisy information is studied in~\cite{osipenko}. Here the comparison is deterministic and exact; we seek the full sequence of discrete corrections rather than a single ratio of errors.

The integer lattice changes this comparison.
Even when two recovery methods share the same continuous relaxation, the integer feasible sets in their measurement fibers need not have the same diameter.
We study exact integer linear measurements with a prescribed family of admissible query lists and ask how the arithmetic correction to the recovery error varies with the radius $R$.

Parametric integer programming provides a natural setting for this question.
Shen~\cite{shen} established eventual quasipolynomial behavior for optimal values of parameter-dependent integer programs.
Related work on Presburger arithmetic treats lattice-point counting and definable parameter-dependent families~\cite{woodspres, presburger}; parametric shortest and closest vector problems exhibit analogous behavior~\cite{lllp}. In the present setting, the measurement lists are fixed.
Hoa~\cite[Theorem 2.12]{hoa} gives an explicit stabilization bound under full-dimensionality. We use eventual quasi-linearity as background; the central question here concerns the difference of two linked optima. Section~\ref{sec:witness} reduces the static and adaptive optimization problems to two integer programs with a scalar radius parameter.

There is a separate literature on least periods of Ehrhart quasipolynomials.
For rational polytopes, lattice-point counts are quasipolynomial in the dilation parameter~\cite{beck}. Their minimum period can be smaller than the denominator of the polytope~\cite{mcallister}, and computing that period is itself an algorithmic problem~\cite{woodsperiod}. Here we study how the least eventual period of the optimal diameter deficit changes when each query can depend on previous answers.

Blair and Jeroslow~\cite[Proposition 3.5 and Theorems 5.2, 6.3]{blair}
study integer-program value functions through finite generation of an
epigraph monoid and representations by Gomory functions. Varying the
objective for a common matrix does not directly impose the consistency
of first answers for information strategies with a common target.
We give a strict separation even for nested knapsack representations in the main article (Section~\ref{sec:all}). We do not exclude more elaborate reductions to integer programming.

Sensor selection from a given dictionary~\cite{joshi} fixes the
observation model; here even the domain is a design variable.
Round lower bounds for element extraction with modular linear
queries~\cite{extract} concern a relation and different answer
arithmetic. The integer variant in~\cite[Proposition 1.5]{extract} also seeks an index rather than a scalar diameter.
Our binary rules resemble hypergraph parsing~\cite{parse,knuth};
subtracting a penalty may decrease a child cost, so monotonicity
alone does not justify a label-setting algorithm.

\subsection{Which parts follow from earlier results?}
For a single witness polytope, the eventual quasi-linearity and the saturation gcd are closely related to Hoa~\cite[Theorem 2.12]{hoa}. To apply that theorem, take coordinates in a lattice basis of the rational span of the polytope (it contains zero). Translate its unit section by an integral vector into the positive orthant, and translate its dilates by the corresponding multiples. The objective changes by a linear term which cancels in the deficit. Clear rational inequality denominators. This gives the full-dimensional homogeneous case of that theorem, with dimension zero immediate. Shen~\cite[Theorem 1.3]{shen} also gives eventual quasi-polynomiality: once the error from a common line is bounded, each constituent polynomial of that error is constant. Ligthart~\cite[Theorem 1]{ligthart} obtains convex extensibility on residue lattices for separable convex integer-program value functions with a bounded constraint matrix. These are forward statements about value functions. Our inverse question prescribes the difference of two optima coupled by a common-prefix condition.

Subadditive prices on groups are classical. For example, the Gomory--Johnson characterization in~\cite[Theorem 2.6]{group} imposes vanishing on a subgroup, subadditivity and a normalized symmetry condition for minimal valid functions. We use a different symmetry, under reversal of the answer residue only. The elementary cost inequality for sums of labels is common to both settings. The additional steps here are the simultaneous two-table realization, a binary selection rule, and the obstruction for every alternative first query.

Inverse period results such as~\cite[Theorem 2.2]{mcallister} prescribe the period of a counting function. The nonadaptive query measure in~\cite[Theorem 1.3]{mande} concerns Boolean functions and a communication lifting theorem. In contrast, the radius varies here while the number of exact integer queries stays fixed. Theorem~2 of~\cite{krieg} treats approximation on convex symmetric classes of functions; intersecting a polytope with a lattice destroys the relevant convexity. These comparisons motivate the problem rather than establishing a claim of historical priority.

\section{Classification with two coordinate queries}\label{profiles}
Write $\Delta=W_s-W_a=D_a-D_s$ for the diameter gain; the reduction in absolute error is $\Delta/2$.
\begin{theorem}[Two-query realization]\label{classification}
Fix $p_s=k\ge1$. The possible eventual gain words indexed from zero modulo $2k$ are characterized
by~\eqref{word} of the article.
The adaptive period is $k$ when $U_k=0$ and $2k$ otherwise.
For each such word there is a full-dimensional symmetric rational polytope, fixed for all radii, on which $\Delta(R)=U_{R\bmod 2k}$ for all $R\ge0$, with target $x$ and menu $\{\tau,q_1,q_2\}$, four distinct coordinates in total. All nine ordered pairs are allowed. The optimal rule reads $\tau$, then reads $q_2$ if $4\mid\tau$ and $q_1$ otherwise. Only the branch uses one bit; estimation may use both full answers and the radius.
Two queries and three menu entries are simultaneously minimal for strict improvement. The conclusions persist if repetitions are forbidden or stopping early is allowed. The domain and slope can depend on the word.
\end{theorem}
\begin{proof}
By Theorem~\ref{thm:main}, $k\mid p_a\mid 2k$. On $\Z/(2k)$ the stable deficits $S,A$ are subadditive by taking sufficiently large representatives and adding them. Their zeros are exactly multiples of their respective periods by saturation and the gcd formula. Thus $S(r+k)=S(r)$, $A(k)=U_k$ and $A(0)=0$. Applying subadditivity twice with the order-two shift gives \eqref{word}, since widths are integers and $W_a\le W_s$.

\paragraph{A cyclic switch.}
Put $n=2k$, $H=U_k$, $B=\max(1,\max U)$ and $G=\Z/n\times\Z/4$. Write $r=j+ak$ with $0\le j<k$, $a=0,1$, and $s=B[j\ne0]$ (brackets denote indicators). Set $d_1(r,t)=s+B[t\ne0]$. For $d_2(r,t)$ read column $t+2a$ modulo four:
\[
\begin{array}{c|rrrr}
 &0&1&2&3\\\hline
 j=0&0&B&H&B\\
 j>0&B+U_j&B&B+U_{j+k}&B
\end{array}
\]
Both functions vanish at zero and are even in $t$, since the two odd columns agree and $2a=-2a$ modulo four. The first is a sum of subadditive projection indicators. The second is invariant under $(k,2)$, including wraparound. Modulo this shift every class has representative $(j,u)$, and addition carries an extra $2$ into the column when the two $j$'s sum to at least $k$. Two nonzero first residues cost at least $2B$, covering any output even with carry. With one first residue zero, translation by column zero is free; by two it costs $H$ and changes values by at most $H$ by \eqref{word}, including the zero row. Translation by one or three costs $B$ and interchanges an odd value $B$ with a value in $[0,2B]$. This proves subadditivity in all cases.
Both row minima are $s$ (use zero for the first, an odd column for the second when $j>0$, and $2a$ otherwise). At $t=0$ the larger value is $d_2=s+U_r$; elsewhere it is $d_1=s+B$. Hence
\begin{equation}\label{switch}
 \max_i\min_t d_i=s,\qquad \min_t\max_i d_i=s+U_r.
\end{equation}

\paragraph{A box realization.}
Use labels $g_\ell$ consisting of $G$ once and one extra $h=(1,0)$. Their sum is $h$ since $4n(n-1)/2$ is divisible by $n$ and $6n$ by four. Use least nonnegative representatives $\widehat g_\ell$. Put $b_{i\ell}=d_i(g_\ell)$, $B_i=\sum_\ell b_{i\ell}$, $L=1+\max_i B_i$, $C=2L$, $K=2C+L$, $Y_i=2x+C\tau-q_i$. For each block introduce one scalar per label and $v_i\in\R^2$. Define $P$ at $R=1$ by
\begin{align}
 |\tau|&\le4R,\quad |x|\le KR,\quad |z_{i\ell}|\le R,\nonumber\\
 \sum_\ell\widehat g_\ell z_{i\ell}&=(0,\tau)+\operatorname{diag}(n,4)v_i,\qquad
 |Y_i-\sum_\ell b_{i\ell}z_{i\ell}|\le(L-B_i)R.\label{box}
\end{align}
The displayed system describes $RP$ by homogeneity, including the singleton at zero. It bounds $v_i$ by invertibility and $q_i$ by the last strip, and is rational and centrally symmetric. Only integrality imposes congruences. The four independent equations leave dimension $16k+10$ in $16k+14$ variables since zero satisfies all inequalities strictly at unit radius. Solving in each block for the labels with representatives $(1,0),(0,1)$ has identity pivot, so projection gives a full-dimensional model with integer inverse on lattice points and retains all four distinguished coordinates.

Fix $R\ge1$, an integral $\tau$ in its box, $r=R\bmod n$, $t=\tau\bmod4$. For each sign $\sigma$, the nonnegative multiplicities $R-\sigma z_{i\ell}$ sum in labels to $(r,-\sigma t)$. Subadditivity and evenness give
\[
 \sigma Y_i\le LR-\sum_\ell b_{i\ell}(R-\sigma z_{i\ell})
 \le M_i:=LR-d_i(r,t).
\]
Thus given $\tau,q_i$ the diameter in $x$ is at most $M_i$. Attain $\sigma M_i$ for $Y_i$ by taking $z_{i\ell}=\sigma(R-[\ell=\ell_*])$ with label $(r,-\sigma t)$ at $\ell_*$. The label sum is $\sigma((r,0)-(r,-\sigma t))=(0,t)$, so $v_i$ is integral; the strip residual is $\sigma(L-B_i)R$. With $e=M_i\bmod2$, set
\[
 q_i=e,\qquad x=(e-C\tau+\sigma M_i)/2.
\]
These are integers because $C$ is even, and $2|x|\le1+4CR+LR\le2KR$. The other block can independently attain its positive endpoint and define its own query coordinate by $q_{3-i}=2x+C\tau-Y_{3-i}$. This proves equality for the worst fiber at each fixed first answer, without requiring equality on every fiber.

\paragraph{Free order.}
Starting with $\tau$, repeating or stopping retains at least the diameter of either refinement. Each residue occurs, so the static and adaptive widths with this start are $LR-s$ and $LR-s-U_r$ by \eqref{switch}. For either alternative start $q_i$, choose a minimizing $t$ for $d_i$ and a representative in the box. The single first answer $e$ above leaves diameter at least $LR-s$ for continuation $\tau$. For continuation $q_{3-i}$ use instead the pair
\[
 \tau=\pm4R,\quad x=-C\tau/2,\quad q_1=q_2=e,\quad
 z=0,\quad v_1=v_2=(0,-\tau/4).
\]
Here $|x|=2CR$, $Y_i=-e$ in both blocks and $e\le(L-B_i)R$. Its diameter $4CR$ dominates $LR-s$. Repetition and stopping retain this pair too. Thus for each start there exists one answer such that for every continuation there exists a bad pair; the pair may depend on the continuation. This also covers both orders of the two $q$'s and static choices. At zero all widths vanish.

In the real kernel of $(\tau,q_i)$ at unit radius, $|2x|\le L$ with equality by setting every $z$ in the selected block to one, solving for real $v_i$ and completing the other block. The alternative pair has width at least $4C$ by the same construction with $e=0$; repeats only lose information. Thus $\lambda=2\delta=L$, also witnessed by saturation on multiples of $n$. The static zeros are exactly multiples of $k$; the adaptive zeros are those multiples when $H=0$ and multiples of $2k$ otherwise. The formulas have the corresponding periods by \eqref{word}, hence these periods are least. This covers $k=1$ and the zero word.
With at most one query there is no answer before the only choice. With at most two available exact queries, observing both statically determines every adaptive transcript, including stops and repeats. Either restriction precludes strict gain. A positive gain also requires at least two branch choices for a fixed first query, so a binary control alphabet is sharp.
\end{proof}
\subsection{A worked profile and an excluded neighbour}
Let $k=3$ and $U=(0,2,4,3,5,1)$. The three opposite differences have magnitudes $3,3,3$, all within $H=3$. The construction of Theorem~\ref{uniform} below gives the following diameters, with $\lambda=10$.
\[
\begin{array}{c|rrrrrrr}
 R&0&1&2&3&4&5&6\\ \hline
 W_s&0&5&15&30&35&45&60\\
 W_a&0&3&11&27&30&44&60\\
 \Delta&0&2&4&3&5&1&0
\end{array}
\]
Increasing $U_4$ to six makes $|U_4-U_1|=4>3$. No change of dimension, slope or finite list family in this model repairs the violation at static period three. The obstruction comes from the two coupled deficits, not from asking that the gain itself be subadditive.

\subsection{Periods, supports and magnitudes}
When a product example below uses the sum of two target coordinates, replace the first coordinate by that sum and keep the second. Subtraction recovers the first over the integers. Applying this invertible change to the domain and pulling the measurements back by its inverse preserves all transcripts and target values. The transformed domain need no longer be a cube.

\paragraph{Least period.} Put $p=p_a=\operatorname{lcm}(p_s,p_a)$. This is an eventual period of $\Delta$ by subtraction, not necessarily its least one. Its least positive eventual period $t$ divides $p$: a nonzero remainder of $p$ modulo $t$ would be a smaller shift preserving the cyclic tail word. For $(k,k)$ the possible $t$ are exactly \textbf{all divisors of $k$}. For $(k,2k)$ they are exactly \textbf{all divisors of $2k$ not dividing $k$}, since $U_0\ne U_k$. To realize any allowed $t$ in the equal case use $U=0$ for $t=1$ and otherwise $U_r=\mathbf{1}_{r\equiv t-1\pmod t}$. In the doubling case take $U_r=\mathbf{1}_{r\equiv k\pmod t}$. These have the required least periods (a single marked class per length-$t$ block, or the constant word), satisfy \eqref{word}, and Theorem~\ref{classification} supplies explicit models. In particular doubling forces full period precisely when $k$ is a power of two including $1$: writing $k=2^a b$ with $b$ odd, the allowed divisors are $2^{a+1}c$ for $c\mid b$.
\paragraph{Zeros and strict classes.} Modulo $p$, residue zero always has zero stable gain. In the doubling case residue $k$ must have positive stable gain. There are no other restrictions on the zero set alone: prescribe any subset of the remaining residues to be positive, use its indicator together with the mandatory positive class if present, repeating the word twice for $p=k$. Then \eqref{word} holds, so apply the constructions of Theorem~\ref{classification}. Thus the possible densities are exactly $u/p$ for integers $0\le u\le p-1$ in the equal case and $1\le u\le p-1$ in the doubling case. In particular for every equal pair except $(1,1)$, both eventual equality and a gain infinitely often occur in different models. For $(1,1)$ eventual equality is forced, not necessarily equality at small radii. All statements about classes concern the tail unless a model is specified to realize the word immediately.
\paragraph{Size on the tail.} For $(1,1)$ the stable maximum is zero; for any other equal pair every nonnegative integer maximum occurs, and for every doubled pair every positive integer maximum occurs. Use the zero word where allowed, or any of the admissible nonempty binary supports above multiplied by that integer as $U$ in the constructions of Theorem~\ref{classification}. The target remains a coordinate, not a rescaled functional, and for fixed $k$ the dimension is independent of the prescribed magnitudes. More generally \eqref{word} gives the full joint restriction, e.g. for $(3,6)$ the word $(0,2,4,3,5,1)$ is allowed, but increasing its $5$ to $6$ with all else unchanged violates the inequality. Thus the periods alone do not generally bound the stable maximum. With the slope $\lambda=2\delta$ also fixed, there \textbf{is} the stable bound $U_r\le\lambda r$ for $0\le r<p$: by subadditivity and eventual saturation of large multiples the stable adaptive deficit on this class is the minimum over the class, at most $D_a(r)\le\lambda r$, and $D_s\ge0$.
\paragraph{Size over all radii.} For a fixed instance $0\le\Delta(R)\le D_a(R)\le D_a(R\bmod z_a)\le\lambda(z_a-1)$, where $z_a=\min Z_a$, by subadditivity. The exact maximum is computable by the finite algorithm below. There is no uniform bound across models, even with the unit cube in dimension three, $g=x$ and $\lambda=2$: the cube example has $\Delta(k)=2k$. Below we strengthen the transient counterexample to keep even the period pair fixed.

\textbf{Small cube models and attempts to refute full-period forcing.} For a positive integer $d$, on the product of the cube example with $k=1$ and a square in variables $u,v$, append the one fixed query $2du+v$ to each cube list, with target $x+v$. In the square, indistinguishable differences are multiples of $(1,-2d)$ and every difference of infinity norm at most $2R$ is feasible by choosing endpoints coordinatewise in $[-R,R]$. Hence its width is $2d\lfloor R/d\rfloor$. Each final fiber is a product and the two independent target ranges add. The last query is forced and cannot affect any earlier decision. Taking maxima over independent transcripts and then minima over strategies thus adds that same width to both cube optima. The envelope slope is $4$ since the continuous maxima in the two kernel sections add. The deficits are
\[
 D_s(R)=2(R\bmod d),\qquad D_a(R)=2(R\bmod d)+2(R\bmod 2).
\]
For $d=3$ this gives $(3,6)$ but gain period $2$, \textbf{refuting} full-period forcing; the cube example with $k=3$ has the same pair and gain period $6$ (its gain maximum occurs in a unique class modulo six). For $d=2$ this gives $(2,2)$ with gain $2$ on odd radii, while the square alone with $d=2$ gives $(2,2)$ with no gain. These are small examples with primitive target; the constructions of Theorem~\ref{classification} also cover odd equal periods, e.g. $(3,3)$ with stable word $(0,8,7)$ or $(0,0,0)$.

\textbf{Unbounded transient gain with fixed periods, cube, dimension, slope and coordinate target.} Fix an auxiliary integer $h\ge3$, put $m=2h$, $D=m+3$, and take the five-dimensional unit cube with coordinates $x,y,z,v,w$ and target $x$. Use the cube's $a,b,c$ for this $m$ on the first three coordinates. The only two lists are
\[
 (c,a),\qquad(c,b-2v,Dv+w).
\]
For $R\le h+1$ we have $2R<D$, so equal final answers $Dv+w$ force equality of $v$ and $w$. Consequently on each fixed $c$ the second list has exactly the original conditional width for $b$ after $c$: equality of $b-2v$ now forces equality of $b$, and conversely every old pair can use $v=w=0$. The first list is unchanged. In this early range the two-list problem has the same optima as the cube example, since $(c,b)$ is statically optimal, $c$ first is optimal and a repeat of $c$ cannot help. In particular at $R=h$ the widths are $2h,0$, and at $R=h+1$ they are $2h,4$.

For $R\ge D(m-1)$, let $r=R\bmod m$, $j=\lfloor R/m\rfloor$. For the first list use opposite points $\pm(R,-R,R,0,0)$ and for the second use
\[
 \pm(R,j-r,-R+2r,r,-Dr).
\]
The second point before negation has all coordinates in the box since $r\le m-1$, $Dr\le R$ and $0\le j,r\le R$. Here $b-2v=Dv+w=0$ and $c=-2R+2mj+2r=0$. Thus both lists have zero-answer witnesses of separation $2R$ simultaneously. Both widths are $2R$ on this tail, the slope is $2$ by the cube cap and the attained widths, and the periods are $(1,1)$. This proves unbounded absolute transient gain even with all those data fixed.

The same conclusion about absence of an all-radius bound from the period pair holds for \textbf{each} allowed pair. Take the product of this delayed cube with the equal-pair square or the doubling cube in Theorem~\ref{thm:sharp} (parameter $k$ fixed by the desired pair), with sum target and all concatenations, delayed block first. The two first-block lists diverge after $c$ and neither is a prefix of the other, so the boundary is unambiguous. More generally for two independent domains with prefix-free first list family, these Cartesian concatenations add optimal widths. Static widths add by products of fibers and independent list choices. Adaptively one can use the two separate optimal strategies for the upper bound. Conversely the induced first strategy has some first transcript of width at least its optimum; at that transcript the continuation is an admissible second strategy on the full second domain, hence has a transcript of width at least the second optimum. Their joint fiber is the product, since all second decisions at this fixed first transcript depend only on second answers. This proves the matching lower bound. Continuous slopes add by independent kernel sections. The delayed deficits vanish eventually, leaving exactly the desired periods while the nonnegative gains add. The target is primitive, or use the coordinate transformation above. The dimension and slope are fixed for the chosen pair.

\textbf{Absolute versus relative error.} If $W_a(R)>0$, the ratio of static to adaptive optimal errors is $W_s/W_a=1+\Delta/W_a$. It can be arbitrarily large with positive denominator: at $R=h+1$ in the delayed example it is $h/2$. At $R=h$ the ratio is undefined, despite the absolute error reduction $h$. If $\lambda>0$ for a fixed instance, bounded deficits imply $W_a\to\infty$ and the ratio tends to one. If $\lambda=0$ both errors vanish, so no ratio is asserted.

\section{Smaller realizations and a uniform slope}\label{smaller}
\begin{theorem}[Uniform slope]\label{uniform}
Fix a word satisfying \eqref{word} and put $B=\max(1,\max_r U_r)$. Theorem~\ref{classification} admits two full-dimensional models:
\begin{enumerate}
\item Dimension $8k+6$, with $O(k)$ inequalities and $O(\log(2kB))$ bits per coefficient.
\item Dimension $8k+4$, with $\lambda=2B$ and exact diameters
\[
 W_s(R)=2BR-B[k\nmid R],\qquad W_a(R)=W_s(R)-U_{R\bmod 2k}.
\]
\end{enumerate}
The second slope bound is best possible uniformly over words, in each period regime for every fixed $k$ having an odd divisor greater than one and every positive integer amplitude $B$.
\end{theorem}
\begin{proof}
\textbf{Quotient boxes.}
The two tables descend respectively to the quotients by $(k,0)$ and $(k,2)$, each of order $4k$. Use relation matrices with columns $(k,c_i),(0,4)$, where $c_1=0,c_2=2$. Indeed reducing the first coordinate modulo $k$ and then the second modulo four gives unique representatives $(j,u)$, and twice the first column minus $(c_i/2)$ times the second is $(2k,0)$. The sum of this rectangle reduces to $(0,6k-2(k-1)c_i)$, i.e. $(0,2k\bmod4)$. Append one label representing $h$ minus this sum. For $k>1$ take $(1,0)$ in the rectangle as pivot; for $k=1$ the appended label can be lifted with first component one and second component two, and together with $(0,1)$ is unimodular. Use these lifts in \eqref{box} with the new matrices. All cost and sign arguments pass to the quotient, including the pair with $v_i=(0,-\tau/4)$. This gives ambient and reduced dimensions $8k+10,8k+6$, saving $8k+8$ relative to the original ambient count after elimination. There are $O(k)$ rows; label entries are $O(k)$, $L=O(kB)$, and even after substitution all coefficients have $O(\log(2kB))$ bits.

Here are details on the descent. In the first quotient the first coordinate simply reduces modulo $k$. In the second, removing $(k,2)$ changes the second coordinate by $-2$, which equals $2$ modulo four. Thus the original column rule agrees with reduction for every integer representative, including negative ones. The quotient map preserves sums and the costs are constant on its fibers, so subadditivity passes to the quotient. In particular the sum of the labels with multiplicities $R-\sigma z_{i\ell}$ is the image of $(R,-\sigma\tau)$, and choosing one representative of that image attains the bound. The columns of the relation matrix generate exactly the kernel of reduction: after subtracting the first column an integral number of times to zero the first coordinate, the remaining second coordinate must be divisible by four. Thus every residue certificate lifts to integral $v_i$. The two pivots per block have determinant one up to sign. Their substitution introduces only sums and products of polynomially bounded coefficients. Since the origin is strictly feasible for the inequalities at radius one, projection gives the claimed full dimension.

\textbf{A signed budget instead of boxes.}
In fact one can always take $L=2B$, independently of $k$. Keep $C,K$ and the distinguished bounds, use each quotient element $g$ once, and let $a_g$ lift $h-g$ in that quotient. Write $T_i$ for its relation matrix. Replace the block constraints by
\[
 \sum_g a_g z_g=(0,\tau)+T_i v_i,\qquad
 \sum_g |z_g|+2\left|Y_i-\sum_g(L-d_i(g))z_g\right|\le R .
\]
Block indices on $z,a$ are suppressed. This is a rational symmetric polytope (expand the signs), bounded as before and strict at the origin relative to the equations. Choose lifts including $(1,0),(0,1)$ whenever their classes differ. For $k=1$ these classes are still distinct: the former reduces to $(0,-c_i)$ and the latter to $(0,1)$. The reduced dimension is $8k+4$ (ambient $8k+8$). The direct sign expansion may have exponentially many rows; for a linear-size extension, a symmetric lift is needed, so we claim only the direct description here.

For integral points view the budget as $R$ unit slots, inserting unused slots as zeros. For a chosen sign $\sigma$ each slot contributes a label to $\sigma\sum a_g z_g$ and a value to $\sigma Y_i$. Charge it $L$ minus its value. A positive signed unit of $z_g$ has deficit label $h-a_g=g$ and charge $d_i(g)$. A negative one has deficit label $h+a_g$ and charge $2L-d_i(g)\ge 2B$, covering any label. Each unit of the integral strip residual occupies two slots with total deficit label $2h$ and charge at least $2L-1\ge 2B$, covering any label. An unused slot has deficit label $h$ and charge $L$. The deficit labels sum to $Rh-(0,\sigma\tau)$, proving the same bound by subadditivity. Equality uses $R-1$ copies of label zero and one of $(r,-\sigma t)$, all with sign $\sigma$. The real kernel attains $L$ using label zero alone at radius one.

More explicitly, a residual $w=Y_i-\sum_g(L-d_i(g))z_g$ consumes $2|w|$ slots, whereas the signed $z$ units consume $\sum_g|z_g|$. Fill all remaining slots by zeros. The total charge is exactly $LR-\sigma Y_i$. Consequently
\[
 LR-\sigma Y_i\ge d_i(R,-\sigma\tau)=d_i(r,t).
\]
Here integer arguments on the left of the last equality are read in the quotient. For the proposed equality witness the two kinds of units have the same sign, even if their labels coincide. Their lift sum modulo the relation lattice is $\sigma(Rh-(r,-\sigma t))=(0,t)$. With residual zero they give $Y_i=\sigma(LR-d_i(r,t))$. The previous parity construction for $x$ and $q_i$ therefore applies verbatim, including completion of the unused block. Over the reals the triangle inequality gives $|Y_i|\le L\sum_g|z_g|+|w|\le LR$, so the claimed unit-radius kernel maximum really is $L/2$ for the target.

For the free-order obstruction take the positive endpoint for $q_i=e$ at a minimizing representative $0\le\tau\le3$ and complete both blocks. Copy it at $\tau-4R$, increasing the second component of each $v_i$ by $R$ and increasing $x$ by $2CR$. Both $Y$'s and both query answers stay fixed, and the same absolute bound for $x$ applies at both ends. The separation $2CR$ suffices. This argument avoids assuming any unit of slack in a saturated block. The strict inequalities at zero and the four unimodular pivots preserve full dimension after projection.

Thus a first query $q_i$ has worst diameter at least the static optimum, whereas a first query $\tau$ has the two values prescribed by \eqref{switch}. At zero the budget forces all variables to vanish. This proves both formulas.

\textbf{Sharp uniformity.}
For clarity, centering works at any radius: orient a static pair for every list at separation at least $W_s(R)$ and take the two opposite differences as endpoints in $2RP$. Their shared prefix answers vanish, so $W_a(2R)\ge2W_s(R)$ and hence $A(2r)\le2S(r)$ on the tail. Padding a fixed height by arbitrarily large saturated multiples gives $A(r)\le D_a(r)\le\lambda r$.
The stable inequalities give $S(r)+U_r\le\lambda r$ for positive representatives and $S(2r)+U_{2r}\le2S(r)$ by centering. Iteration gives
\[
 \lambda r\ge U_r+\sum_{j=1}^{m}2^{-j}U_{2^jr}
\]
for every $m$, with cyclic subscripts. If $k$ has an odd divisor greater than one, use $U_r=B[k\nmid r]$ for equal periods and $U_r=B[2k\nmid r]$ for doubled periods. In the first case the halves agree; in the second $U_k=B$ bounds all differences. Every power of two avoids zero modulo both $k$ and $2k$, so $r=1$ and passage to the limit force $\lambda\ge2B$. Thus the uniform constant is sharp, in both regimes for these fixed static periods. This is not a formula for the least slope of each word.
\end{proof}

\paragraph{A smaller first block.}
The second realization in Theorem~\ref{uniform} actually needs at most
$5k+6$ dimensions. Keep block two unchanged. In block one keep only
the $k$ slots indexed by $g=(j,0)$, $0\le j<k$, with their old values
and lifts $(1-j,0)$. Add two variables with lifts $(0,1),(0,2)$
and value zero, each charged one slot per absolute unit. Keep the
residual and both relation columns unchanged. A signed dummy unit
costs $L$, covering every possible deficit label. Thus all upper bounds
survive. For $\tau=0$ the old equality witnesses in block one use only
retained slots, giving its static worst diameter $LR-s$. For any other
answer and $R\ge1$ this block can be completed with $Y_1=0$ using
at most one signed dummy unit modulo four, with $q_1$ then determined.
Hence every second-block witness still lifts. At $\tau=0$ both possible
second queries have worst diameter at least $LR-s-U_r$; the old
selector attains this bound. For a first query $q_1$ use $\tau=0$,
and for $q_2$ use its old minimizing representative. The copy at
$\tau-4R$ preserves both budgets and answers as before. Radius zero
is unchanged. The retained lift $(1,0)$ and dummy $(0,1)$ form a
unit pivot even for $k=1$. After eliminating four equations the
dimension is $4+(k+2)+4k=5k+6$. This reduction need not preserve
all conditional widths or give a short facet description.

\begin{corollary}[A computable lower bound for each word]
Let $r>0$, and choose $a\ge0$, $b>0$ with $2^{a+b}r\equiv 2^ar\bmod 2k$. Every realization with static period $k$ satisfies
\[
 \lambda r\ \ge\
 \sum_{j=0}^{a-1}2^{-j}U_{2^jr}
 +\frac{\sum_{j=a}^{a+b-1}2^{-j}U_{2^jr}}{1-2^{-b}}.
\]
\end{corollary}
\begin{proof}
Doubling a residue is deterministic on a finite set, so such indices exist and the sequence repeats from $a$ with period $b$. The finite estimate in Theorem~\ref{uniform} follows by substituting $S(v)\ge (S(2v)+U_{2v})/2$ successively and discarding the last nonnegative term. Pass to the limit using boundedness of the word and sum the repeated blocks geometrically. The first sum is empty if $a=0$.
\end{proof}

\section{Further properties of the optimal slope}
We use the linear program of Section~\ref{sec:cost} of the article, with $k\ge2$, $B=\max(1,\max U)$, $Mx\ge p$, $x_0=0$, $t=\min x_1$, $\lambda_*=U_1+\lceil kt\rceil/k$. In particular we distinguish arithmetic operation counts from the cost of extracting an integer quotient. For comparison with the tree relaxation we use Theorem~\ref{polyopt}.

\paragraph{Why the qualification matters.}
In a model allowing only field operations and order comparisons on
atomic inputs, with an explicit numerical output and no access to bits,
even a constant bound at fixed $k$ is impossible for the rounded answer.
Take $k=5$, $U_0=0$, $U_2=2b$ and all other entries $b$ modulo ten,
for positive integral $b$. This is subadditive because two nonzero
entries pay for every target. The doubling orbit is $2,4,8,6$ repeated;
the orbit formula below gives $f_1=b+8b/15=23b/15$, with no zero tail.
Hence $5\lambda_*=5b+\lceil23b/3\rceil$.
A bounded computation at fixed dimension gives a finite comparison tree
whose tests are signs of rational functions of $b$. Each nonzero test
has constant sign for sufficiently large $b$, so the result eventually
equals a single rational function. On multiples of three it would agree
with $38b/3$ infinitely often and hence identically, contradicting the
other two classes. This does not preclude a symbolic answer containing
a ceiling, or restrict bit algorithms.

\paragraph{All solutions and uniqueness.}
At the optimal numerator $j$ take the image under $R_j$ of the entire
polytope $Mx\ge p,\ x_1\le j/k-U_1$. This gives exactly all optimal
static vectors, since rounded vectors are fixed by rounding. The polytope
is bounded by $x_i\le i x_1$. For each coordinate round its LP minimum
and maximum in the indicated phase. Uniqueness holds exactly when every
pair agrees, by monotonicity and attainment. Equivalently, compute the
greatest phased solution by closure and test feasibility after reducing
each individual upper bound by one in turn. The greatest vector exists
because coordinatewise maximum preserves every inequality.

\paragraph{Extrema and perturbations.}
For a fixed alphabet $0,\ldots,B$ with $B\ge1$, the possibly empty set attaining the universal
bound $2B$ is the union over basic dual vectors of the regions
$U_1=B,\ p^{\mathsf T}y>B-1/k$, since $t\le B$.
The lower extreme $1/k$ occurs exactly for $U_1=0$ and
$p_{ab}\le\lfloor((a\bmod k)+(b\bmod k))/k\rfloor$:
the phase and repeated addition force $S_i=i/k$, which also suffices.
The zero word attains the lower bound. For fixed $k,B$ the actual
maximum is attained by the word $U_r=B$ off zero modulo $2k$ if
$k$ has an odd factor. In general one can classify maximizers even
when the uniform bound is unattained: for each basic dual vector
maximize its objective plus $U_1$ over the admissible alphabet,
then take the largest rounded value. For fixed $U_k$ the opposite
pairs range over independent squares cut by two difference bounds,
with integral vertices. Convexity ensures a maximizing vertex;
one can also restrict $U_k$ to $0,B$ since each polygon vertex
varies affinely between these endpoints. Thus testing at most
$2\cdot6^{k-1}$ words suffices independently of $B$. For the resulting maximum $L$, all ties are characterized by the existence of a basic dual vector with $U_1+p^{\mathsf T}y>L-1/k$. This enumeration is exponential in $k$.
The unrounded value $U_1+t$ is convex piecewise affine in real word
entries, being a maximum of finitely many convex piecewise affine functions.
For admissible integral words at sup distance $\delta$, each penalty
changes by at most $3\delta$. Adding $3\delta$ off zero to a feasible
vector absorbs this change for two nonzero summands; other rows are
automatic. Thus slopes differ by at most $4\delta$ including rounding.
More precisely the same proof uses the largest positive penalty increase
on rows with two nonzero summands plus the signed change of $U_1$ as
a one-sided bound. No discrete convexity assumption is needed.

\paragraph{A closed orbit formula.}
Suppose $U$ itself is subadditive. Define on residues modulo $k$
\[
 f_i=\sum_{h\ge1}2^{-h}U_{2^h i}.
\]
This is well defined, subadditive term by term, and
$2f_i=U_{2i}+f_{2i}$. Iterating centering forces $S_i\ge f_i$.
For any phase round $f_i$ upwards to that phase, requiring a strictly
positive result off zero and keeping zero at zero. The sum of two
rounded entries dominates the required target by subadditivity of $f$;
for a nonzero target the sum is positive. For centering the same
argument works after subtracting $U_{2i}$ except possibly when
$f_{2i}=0$, $2i\ne0\bmod k$, and the source was not increased.
To handle this exception define $E$ as the set of nonzero labels whose
doubling orbit, including time zero, visits a nonzero label with $f=0$
at some finite time $h\ge0$, i.e., $2^h i\ne0\bmod k$ and $f_{2^h i}=0$, even on paths never reaching zero. Require strict rounding above $f_i$ on $E$.
This is necessary by backwards iteration of centering. It suffices:
if $2i\in E$ then $i\in E$. For addition, if $i+l\in E$ and
$f_i+f_l=f_{i+l}$, equality holds termwise. At a visiting time $h$
the two images have $f$-sum zero by the tail equality, and at least
one is nonzero. Thus at least one source is in $E$. Hence this rounding
is the least feasible vector apart from the unit cap, and
\[
 \lambda_*=U_1+
 \begin{cases}
 (\lfloor kf_1\rfloor+1)/k&1\in E,\\
 \lceil kf_1\rceil/k&1\notin E .
 \end{cases}
\]
A doubling path has at most $k$ distinct labels. Sum its prefix and
one cycle, multiplying the cycle contribution by $(1-2^{-d})^{-1}$
for cycle length $d$. Reverse substitution gives all values in linear
arithmetic time on the functional graph (mark zero visits on cycles,
then propagate backwards, stopping at zero). Reduced rational bit
lengths are $O(k+\log(kB))$. Checking subadditivity from scratch costs
$O(k^2)$, still improving on cubic closure for this class.

\paragraph{Unified family.}
For $k\ge2$, $U_0=0$, $U_k=H$, $U_r=B$ otherwise, $B\ge1$, $0\le H\le2B$
(here $B$ is the background, not necessarily the maximum), we obtain
\[
 \lambda_*=
 \begin{cases}
 2B-(2B-\max(1,H))/k & k=2^m,\\
 2B & \text{otherwise}.
 \end{cases}
\]
Indeed the word is subadditive: adding $k$ preserves the background,
and two background entries pay for any target. With an odd factor the
orbit of 1 never hits zero modulo $k$, so $f_1=B$ and no strictness
is needed. For binary $k$, $kf_1=(k-2)B+H$ and strictness occurs
exactly for $H=0$. Explicitly set $D=\max(1,H)$,
$w_{m-1}=D/2$, $w_i=(B+w_{i+1})/2$ backwards. The sum of set-bit
weights of the representative is positive off zero, with phase
$i w_0$ at label $i$ since $kw_0$ is integral and successive weights
double modulo one. Each ordinary carry loses $B$, a discarded top
carry loses $D$; hence subadditivity holds. Doubling loses $B$ per
lower bit and $D$ for a top bit, covering $U_{2i}$. The unit cap is
tight. Thus $H=0,1$ coincide, $H=B$ gives $2B-B/k$, and $H=2B$
gives $2B$.

More generally for $k=2^m$ and any subadditive word the answer is
$U_1+\sum_{h=1}^m2^{-h}U_{2^h}+[U_k=0]/k$:
a nonzero zero-tail visit occurs exactly when the final nonzero
label has zero tail. For arbitrary $k$ the orbit formula covers
multiple exceptions and subgroup pullbacks (compose a subadditive
quotient word with the projection). In particular assign arbitrary
values in $[b,2b]$ off a subgroup, constant on each coset, and zero
on it. Two outside entries cover every target. This includes arbitrary
two-level assignments in that range and, with trivial subgroup,
arbitrary such assignments by $\gcd(r,k)$ away from zero modulo $2k$.
For two arbitrary positive levels $b<C$ subadditivity is exactly closure of the zero
subgroup, invariance under it, and, for positive levels $b<C$ with
$C>2b$, absence of a sum of two low labels at a high label.
Without subadditivity the orbit bound alone can fail: for $k=3$,
$U=(0,0,0,2,0,0)$ it gives $1/3$, whereas $S_1+S_2\ge2$
and $S_2\le2S_1$ force at least $2/3$. Taking
$(S_1,S_2)=(2/3,4/3)$ suffices: the only positive penalties
are for nonzero opposite static labels summing to 3 modulo 6. The general dual formula retains all mixed sums.

\paragraph{Relation to shortest derivations.}
At fixed numerator the synchronous minimum relaxation of Theorem~\ref{polyopt}
is a height-bounded Bellman--Ford type iteration in the min-plus
algebra (negation gives max-plus). Initial costs are $i(j/k-U_1)$
on representatives. Each binary production has function $x+y-p_{ab}$.
This is monotone but need not dominate both arguments, unlike the
superior functions in Knuth~\cite{knuth}.
For example $k=4,B=2,H=0$ at the optimum gives $S_1=5/4$,
$S_2=1/2$ by the bit construction: the doubling production decreases
cost. Thus ordinary label setting is not justified by that theorem.
A feasible potential $v$ changes costs to residuals above $v$ and
production constants to $v_a+v_b-v_c-p_{ab}\ge0$; then the superior
case applies for initial costs at least $v$, but finding feasibility was the problem. The grammar
machinery and small-matrix LP algorithm are known tools; the reduction
here is the exact recovery of phases and of the period constraint.

\section{Sharp constructions on integer cubes}\label{sec:sharp}
\begin{theorem}\label{thm:sharp}
For every $k\ge1$, the ordered period pairs $(k,k)$ and $(k,2k)$ are realized by integer linear queries on cubes.
Period doubling is possible in dimension three but impossible in dimensions zero, one and two.
\end{theorem}
\begin{proof}
For equal periods, on $[-R,R]^2\cap\Z^2$ take the single query $2kx+y$ and target $y$. Its kernel lattice is generated by $(1,-2k)$. Any integer vector of infinity norm at most $2R$ is a difference of two points in the cube.
Hence both widths are $2k\lfloor R/k\rfloor$, their common linear envelope is $2R$, and their least deficit period is $k$.

\medskip\noindent\textit{Doubling.} Let $m=2k$ and use the cube in three coordinates, target $x$, and all ordered pairs of queries chosen from
\[
 a=x+y,\qquad b=x+z,\qquad c=(m-1)x+2my+(m+1)z.
\]
The following table gives a primitive generator of the integer kernel for each distinct pair and the corresponding width.
The order of the rows of a fixed measurement matrix does not affect its kernel.
\[
\begin{array}{c|c|c}
\text{Queries} & \text{Generator} & \text{Width}\\ \hline
 a,b &(1,-1,-1)&2R\\
 a,c &(1,-1,1)&2R\\
 b,c &(m,1,-m)&m\lfloor 2R/m\rfloor
\end{array}
\]
Indeed, setting $a=0$ gives $y=-x$, so $b=0$ forces $z=-x$ and $c=0$ forces $z=x$. Setting $b=c=0$ gives $z=-x$ and $x=my$. In each row a multiple of the generator is a feasible difference precisely when its infinity norm is at most $2R$. Repeating a query cannot reduce the width below that of a distinct pair containing it.
The continuous kernel sections all attain $x=1$ after normalizing the generators to unit infinity norm.
Hence
\[
 W_s(R)=m\lfloor2R/m\rfloor,\qquad \delta=1,\qquad Z_s=k\N_{>0}.
\]
Let $R=mj$ with $j\ge1$. Zero-answer pairs formed by opposite multiples of these three kernel generators attain $2R$ within the cube, so $R\in Z_a$. It remains to exclude radii $R=mj+k$, which are the odd multiples of $k$.

At such a radius, measure $c$ first.
For the observed value $t$, use the rule
\[
 \text{second query}=
 \begin{cases}
 a & \text{if }t\equiv m\pmod{2m},\\
 b & \text{otherwise}.
 \end{cases}
\] In the first branch use
\[
 c=2ma+(m+1)(z-x).
\]
The condition on $c$ implies $z-x$ is a nonzero multiple of $m$: divisibility follows since $m+1$ is coprime to $m$, and zero would make $c$ an even multiple.
With fixed $z-x$, the range of $x$ is at most $2R-m$. In the second branch, indistinguishable $x$ values differ by integer multiples of $m$. If the separation were $2R$, the two extreme $x$ values and equality of $b$ would force $z=-x$ at both endpoints.
At either endpoint $c=-2x+2my$ would be an odd multiple of $m$, contrary to this branch.
The width is therefore at most $2R-m$ here as well.
This excludes every odd multiple of $k$ from $Z_a$. Since $Z_a\subseteq Z_s$ and every positive multiple of $m$ belongs to $Z_a$, $Z_a=m\N_{>0}$. Theorem~\ref{thm:main} yields $(p_s,p_a)=(k,2k)$.

\medskip\noindent\textit{Minimal dimension.} Suppose $n\le 2$. If an admissible list has rank $n$, it gives exact recovery and both widths vanish.
If no such list exists, any adaptive strategy follows a unique path until its first nonzero query, because all earlier answers are zero.
This query is fixed at that node.
All further queries on all possible completions are proportional to it, since an independent second query would give a full-rank list.
Therefore every complete path with that first nonzero query induces exactly the same partition as the first query alone.
An admissible static list following such a path matches the adaptive width.
If no nonzero query occurs, all information is constant and likewise static.
In dimension zero the widths vanish.
Thus $W_s=W_a$ in all dimensions below three and their periods are equal.
\end{proof}

\paragraph{The smallest example.}
Take $k=1$, so $c=x+4y+3z$. At $R=1$, the static width is $2$. After measuring $c$, the strategy above measures $a$ when $c\equiv 2\pmod{4}$ and $b$ otherwise.
Both branches have width at most $2R-2=0$. At $R=2$, the zero-answer witnesses for the three query pairs give width $4$ even with adaptive choice.
Thus the static deficit is identically zero, while the adaptive deficit vanishes at every even radius and is positive at every odd radius.

\section{Computing the period from a saturation face}\label{sec:face}
For each model, encode the joint witnesses of Lemma~\ref{lem:witness} as a rational polytope $Q_i$ with one pair of endpoints per list and a common nonnegative separation variable $b$. Each endpoint lies in $P$. Impose the within-list equalities, the linear inequalities $g(y_\ell-x_\ell)\ge b$, and, for $i=a$, the common-prefix equalities.
Writing $u$ for the full table including $b$, and $b(u)$ for its separation coordinate, we have
\[
 W_i(R)=\max\{b(u):u\in RQ_i\cap\Z^d\},
 \qquad d=2n|\mathcal L|+1.
\]
Indeed, dilating $Q_i$ scales the domain of every endpoint, and the remaining conditions are homogeneous.
The variable $b$ is bounded by the range of $g$ on $P$, so $Q_i$ is compact.
Its maximum $b$ equals $2\delta$, by the same rational centered witnesses as in Theorem~\ref{thm:main}.
Let $F_i$ be the face attaining this maximum.

\begin{proposition}[Lattice characterization]\label{prop:lattice}
Let $C_i=\{(r,ru):r\ge0,\ u\in F_i\}$, and let $V_i$ be its real linear span.
The projection of the lattice $V_i\cap\Z^{1+d}$ onto the first coordinate equals $p_i\Z$, where $d$ is the dimension of the full witness-coordinate vector (including $b$).
\end{proposition}
\begin{proof}
A positive integer $r$ is a saturation radius exactly when $C_i$ contains an integer point of height $r$. Indeed, at saturation the integer separation variable equals $2r\delta$ (which must be an integer). Conversely, such an integer joint table witnesses saturation by Lemma~\ref{lem:witness}. Thus the subgroup generated by heights of integral cone points equals $p_i\Z$ by Theorem~\ref{thm:main}.

Because $C_i$ is rational, it has an integer point $w$ in its relative interior, of positive height (for example scale a rational relative-interior point). For any $z\in V_i\cap\Z^{1+d}$, the point $w+z/N$ belongs to the cone for all sufficiently large integers $N$. Therefore $z=(Nw+z)-Nw$ is a difference of two integral points of the cone.
This proves equality of the two height subgroups.
\end{proof}

To compute the period, determine the affine hull of $F_i$ by identifying the inequalities that are tight throughout the face, together with the defining equalities; see the standard rational polyhedral framework in~\cite{schrijver}. For example, one can maximize the slack of each inequality over $F_i$ and retain those with zero maximum.
Write the resulting affine system as $Hu=h$ after clearing denominators.
Then $(r,u)\in V_i$ exactly when $Hu=rh$. If $UHV=S$ is a Smith normal form with diagonal entries $s_j$ and unimodular $U,V$, solvability over $\Z$ is equivalent to $s_j\mid r(Uh)_j$ for all nonzero diagonal entries (and zero residual components in the zero rows). The latter components vanish by rational feasibility.
The positive generator of the heights in this lattice is
\[
 \operatorname{lcm}_{j:s_j\ne0}\frac{|s_j|}{\gcd(|s_j|,(Uh)_j)}.
\]
The empty least common multiple is one.
Smith normal forms and unimodular multipliers can be computed by the algorithms of Kannan and Bachem~\cite{kannan}. The generator is not shown by this argument to be a saturation radius, since the span ignores the inequalities defining the cone.
Complexity bounds must distinguish an explicitly enumerated list family from a compact specification in which the number of lists can be exponential.

\section{Exact recovery gains on the cube}

\begin{theorem}\label{cubeexact}Consider all nine ordered pairs, no stop after just one query, target $x$, integer cube of radius $R$, and
\[
 a=x+y,\quad b=x+z,\quad c=(m-1)x+2my+(m+1)z,\qquad m=2k,\quad k\ge1.
\]
Write $R=mj+r$, $0\le r<m$, with $R,j,r$ nonnegative integers. Then
\[
 W_s=m\lfloor 2R/m\rfloor,\qquad
 \boxed{W_a=2mj+\min\{m,\ 4\max(0,r-k)\}.}
\]
In fact the optimal widths conditional on having to start with $a,b,c$, respectively, are $2R,W_s,W_a$. The lower bound $2m\lfloor R/m\rfloor$ need not be exact: it is tight precisely for $0\le r\le k$; for example $k=2,R=3$ gives $0$ versus $4$.

\textbf{Explicit optimal rule.} Measure $c$ first. For $t=c$, let $u$ be the representative of $(m+1)t$ modulo $2m$ in $[0,2m-1]$. Measure $a$ precisely if
\[
 k\le r,\qquad 2r<3k,\qquad |u-m|\le 2(r-k);
\]
otherwise measure $b$. For estimation take the midpoint of the extreme feasible $x$ values in the final transcript, which minimizes the maximum absolute error since no estimate can be closer than half their difference to both extremes.

\end{theorem}
\begin{proof} Put $N=\lfloor 2R/m\rfloor$, $L=mN$, $h=2R-L$. Thus $h$ is even, $0\le h\le m-2$. On a common $b,c$ fiber the integer differences are precisely of the form $(m,1,-m)v$ with $v\in\mathbb Z$, subject to feasibility: $\Delta z=-\Delta x$ and $-2\Delta x+2m\Delta y=0$. Hence $x$-separations are multiples of $m$ and at most $L$. This upper bound is attained even on $b=0$, using
\[
 (-R,-R,R),\qquad (-R+L,-R+N,R-L),
\]
which are feasible since $N\le L\le 2R$. On $a=b=0$ and $a=c=0$ respectively, use the opposite points $\pm R(1,-1,-1)$ and $\pm R(1,-1,1)$, yielding $2R$, the absolute cap. A repeated query cannot have smaller width than a distinct pair containing it. These facts give $W_s=L$. They also show that at first answer $a=0$ every second choice leaves width $2R$, and at first answer $b=0$ every second choice leaves at least $L$. The latter is achieved in the worst case by always asking $c$ next. Here and below only the first answer must be common to the different alternatives for the second query: the pair can depend on that alternative.

It remains to analyze first query $c$. If $r<k$, then $N=2j$ and $L=2mj$. At $c=0$ use the pairs $\pm mj(1,-1,1)$ for second query $a$ and $\pm j(m,1,-m)$ for second query $b$; either also works for a repeat. These are feasible and give $L$, attained as a worst-case bound by always asking $b$. This covers $R=0$ as well. In fact these pairs prove the proposed lower bound for $c$ first at all radii.

Now $r\ge k$, so $N=2j+1$, $h=2(r-k)$. Define $D=m-h$ and $T=2R-D=2mj+2h$. We prove the $c$-first optimum is $\min(L,T)$. For the lower bound choose the \textbf{single first answer}
\[
 t_*=(m-1)D.
\]
For $a$ second take $x=-R+D$ and $x=R$ with $y=D-x$, $z=x-D$. They lie in the cube since $0<D\le 2R$, have $a=D$, and by
\[
 c=2ma+(m+1)(z-x)
\]
have $c=t_*$. The separation is $T$. For $b$ second take $x=-R$ and $x=-R+L$, $z=-x$ at both, with respective $y$ values
\[
 y_0=\frac{D-1-N}{2}=k-h/2-1-j,\qquad y_0+N=k-h/2+j.
\]
These are integers, $y_0\ge-j\ge-R$ and $y_0+N\le R$. Both have $b=0$ and $c=-2x+2my=2R+2my_0=(m-1)D$, with separation $L$. Repeating $c$ leaves at least $L$ using this last pair. Thus no decision at $t_*$ can do better than $\min(L,T)$ in worst-case width.

For the matching upper bound, if $2h\ge m$ then $T\ge L$ and always asking $b$ suffices. If $2h<m$ (equivalently $2r<3k$), use the displayed rule. Because $m$ is even, $(m+1)^2\equiv 1\pmod{2m}$; the identity for $c$ implies $z-x\equiv u\pmod{2m}$. In the $a$ branch, $u\in[m-h,m+h]$, so $|z-x|\ge m-h=D$. Moreover $z-x$ is fixed once $a$ and $c$ are fixed. Intersecting $[-R,R]$ with its translate by $-(z-x)$ gives $x$-width at most $2R-D=T$.

In the $b$ branch suppose separation $L$ were possible. At the point with smaller $x$ we would have $x=-R+i$, $z=R-l$ with $0\le i,l\le h$, since the other point has $x$ larger by $L$ and $z$ smaller by $L$. Hence
\[
 z-x=2R-i-l\in[L-h,L+h].
\]
Since $N$ is odd, $L\equiv m\pmod{2m}$, forcing $|u-m|\le h$, a contradiction. Thus separation is at most $L-m=2mj\le T$. This proves the matching bound, including $j=0$. Combining the three possible first queries proves the formula.

\end{proof}
\paragraph{Error gain and frequency.} Since $W_s=L$, the absolute reduction in worst-case error is
\[
 \frac{W_s-W_a}{2}=\begin{cases}
 3k-2r,& k\le r<3k/2,\\
 0,&\text{otherwise}.
 \end{cases}
\]
The favorable residues start at $k$ and number $\lceil k/2\rceil$, so every $2k$ consecutive radii have that many strict improvements. The natural density is $\lceil k/2\rceil/(2k)$ by splitting initial intervals into complete blocks and a bounded remainder. The maximum error reduction is $k$, attained precisely at $r=k$.

\paragraph{Comparison with the saturation test.} Theorem~\ref{thm:sharp} uses its switch only at $r=k$; there $h=0$ and $u=m$ is equivalent to $t\equiv m\pmod{2m}$, so our rule agrees and proves optimality. If extended unchanged to all radii, the original switch has width $2mj$ for $r=k$ and $L$ everywhere else. Indeed its $a$ branch requires $|z-x|\ge m$ and hence has width at most $2R-m$ when reachable; its $b$ branch has width at most $L$. This gives the upper bound $L$ as $h<m$. For $r<k$ optimality of $L$ already gives the lower bound. For $r>k$, the common $t_*$ above has $u\equiv -D\equiv m+h\not\equiv m\pmod{2m}$, so the extension asks $b$ and leaves $L$. Thus it misses the gains at $k<r<3k/2$, for example $k=3,R=4$ (width $6$ versus $4$). This is not a defect in the saturation argument.

\paragraph{Exact test for individual answers.}
For any positive integer threshold $w$, a first answer $t$ to $c$ leaves width at least $w$ under every continuation precisely when both tests below succeed:
\begin{enumerate}
\item Some integers $A,d$ satisfy $2mA+(m+1)d=t$ and
$\min(R,A+R,R-d)-\max(-R,A-R,-R-d)\ge w$.
\item With $l=\lceil w/m\rceil$, there are integers $x,y,z$ with $c=t$ in
$[-R,R-ml]\times[-R,R-l]\times[-R+ml,R]$.
\end{enumerate}
Indeed the first interval is the entire $a=A$ fiber in $x$; the second box permits adding $l(m,1,-m)$ and is necessary even for a longer step. Repeating $c$ only enlarges fibers.

\section{A sharp bound at fixed slope}
\begin{theorem}
Write $\lambda=2\delta$, $p=p_a$. On the stable tail,
\[
 0\le \Delta(R)\le\lambda\min(R\bmod p,p/2).
\]
For each $p\ge2$ the constant $p/2$ for $\Delta/\lambda$ is attained with a coordinate target and positive slope. For $p=1$ the stable gain is zero.
\end{theorem}
\begin{proof}
As a direct extension of the centering argument of Theorem~\ref{thm:main}, take static witnesses at separation $W_s(R)$, without assuming saturation. The pairs $\pm(y_\ell-x_\ell)$ at radius $2R$ have zero prefix answers and twice the separation. Thus $W_a(2R)\ge2W_s(R)$ for every radius. On the cyclic group modulo $p$ let $A,S$ denote the stable adaptive and static deficits. Passing to large representatives gives $A(2r)\le2S(r)$. For $0\le r<p$, adding a sufficiently large saturated multiple of $p$ gives $A(r)\le D_a(r)\le\lambda r$. Subadditivity on the group now gives
\[
 A(r)\le A(2r)+A(-r)\le2S(r)+\lambda(p-r).
\]
Adding the two upper bounds proves the result.
For even $p$ use the cube with $k=p/2$ at residue $k$. For odd $p\ge3$ scale the $k=1$ cube by $2/p$. The integer radius becomes $s=\lfloor2R/p\rfloor$, the widths are $2s$ and $4\lfloor s/2\rfloor$, and $\lambda=4/p$. Both saturate exactly at multiples of $p$; at residue $(p+1)/2$ the gain is two. Thus the same normalized bound is attained. The transient cube in Section~\ref{profiles} precludes extending this bound to arbitrary radii.
\end{proof}

\section{Computing the gain and its onset}
We use standard finite generation and shortest paths; compare Hoa~\cite[Theorem 2.12]{hoa} for quasi-linearity with a determinant threshold. The method here keeps the first height attaining each minimum.
\begin{theorem}
For either witness polytope $Q_i$ let $e$ be the dimension of its cone over height one, $q_*$ the maximum of the least denominators of its vertices, and $\rho=\max(q_*,eq_*-1)$. Choose the denominator $z$ of any vertex of the optimal face. On $\Z/z\Z$ give every step $1\le s\le\rho$ weight $(D_i(s),s)$. Let $(c_v,t_v)$ be the lexicographically shortest weight from zero to $v$. Then for $R\equiv v\bmod z$,
\[
 D_i(R)\ge c_v,\qquad D_i(R)=c_v\ \Longleftrightarrow\ R\ge t_v .
\]
The least onset of periodicity with period $p_i$ is
$N_i=\max(0,1-z+\max_v t_v)\le(z-1)(\rho-1)$.
\end{theorem}
\begin{proof}
Use integral cone points $(R,u)$ including the separation coordinate and cost $\lambda R-b(u)$; multiply costs by the denominator of $\lambda$ for integer arithmetic. Compactness leaves only zero at height zero. By conic Carath\'eodory, a point is a nonnegative combination of at most $e$ rays $(q_v,q_vv)$ with $q_v$ the denominator of vertex $v$. Above $\rho$ some coefficient is at least one, since otherwise the height is below $eq_*$. Subtract that ray and induct on height. Thus all integral points split into integral points of heights $1$ through $\rho$, with the empty decomposition for zero.
At fixed height the minimum cost is $D_i$. Each decomposition of an optimum gives a walk whose cost using the step minima is at most that optimum. Conversely adding optimal integral tables along any walk gives a feasible table at its total height with exactly its cost. Hence equality holds in the minimum over walks of the specified height.
The chosen $z$ is saturated by scaling its vertex. A path attaining $c_v$ can be padded by zero-cost steps of height $z$, while any earlier attainment contradicts the tie break. Deleting a cycle decreases height without raising cost, so $t_v\le(z-1)\rho$. The last missing height in that class, if nonnegative, is $t_v-z$. Beyond all such heights the values agree with the eventual word, which has period $p_i$. Conversely a $p_i$-periodic tail is $z$-periodic since $p_i\mid z$, and cannot contain any such missing height. This proves both formulas.

Equivalently the zero-cost step heights generate exactly $Z_i\cup\{0\}$ by nonnegativity; their gcd is $p_i$. Divide them by $p_i$ and put $a=z/p_i$. For each residue modulo $a$ the least representable height is $t_{p_i v}/p_i$ for $0\le v<a$: these classes have zero stable cost by eventual saturation. Padding by $a$ proves the conductor is $C=1-a+\max_v t_{p_i v}/p_i$. On the graph modulo $p_i$ instead, the least costs are the same stable costs since each class contains arbitrarily large representatives and no smaller cost is possible by padding with $z$. If $h_v$ is the first optimal height there, $h_v+p_i C$ suffices for that class. This can overestimate because different optimal paths can fill holes before padding does.
\end{proof}
\paragraph{Combined conclusion.}
Compute each step cost by finite enumeration, then shortest paths. For $R\ge N=\max(N_s,N_a)$ the error reduction is
$(c^a_{R\bmod z_a}-c^s_{R\bmod z_s})/2=U_{R\bmod p}/2$, where $p=p_a$ and one evaluates representatives on this tail. Every block of length $p$ contains each residue once, so reduction $b/2$ has density $\#\{r<p:U_r=b\}/p$ and the mean reduction is $\sum_{r=0}^{p-1}U_r/(2p)$. Compute earlier costs by the fixed-height recurrence proved above. The exact gain onset is one past the last mismatch with the stable word before $N$, or zero if none: any periodic tail agrees with the word by shifting by large common multiples. The least gain period is the smallest positive cyclic shift preserving the word.

\paragraph{Example with cancellation.}
Adjoin to the $k=1$ cube with lists $(c,a),(c,b)$ (sufficient by Theorem~\ref{cubeexact}) an unmeasured factor $|v|\le R$, $|5v-12u|\le R$ and add $v$ to the target. At $R=1$ only $v=0$ occurs. At $R\ge2$, $[R/3,R/2]$ contains an integer (check $2$ through $5$, then use length), so $v=\pm R$ are attained by symmetry. Every fiber is a product; the added width is the same for every transcript. Thus $D_s=2\mathbf1_{R=1}$ and $D_a=D_s+2(R\bmod2)$. Steps $1,2,3$ suffice since for $R\ge4$ one can split off two at zero cost. Modulo two the adaptive pairs are $(0,0),(2,3)$, the static pairs $(0,0),(0,3)$. Both onsets are two, while the gain starts its period immediately and reduces error by one on odd radii. Here the static period one is not itself saturated.

\section{Bit complexity of the two periods}
\begin{proposition}
For explicitly listed queries and a rational inequality or vertex description, $\delta,p_s,p_a$ are polynomial-time computable in binary encoding.
\end{proposition}
\begin{proof}
Count the bits of all rational numerators, positive denominators, dimensions, list delimiters and integer entries in dense encoding. With $f$ inequalities, $l$ lists, $M$ total query occurrences and maximum length $h$, there are $2nl+1$ variables, $2lf+l+1$ inequalities and at most $M+\binom l2 h$ equalities. Within-list equality makes one prefix equality per common position sufficient. Entries are copied up to signs and unit coefficients. Clearing each row by a product of denominators costs at most their summed bit lengths plus the original coefficient lengths.
Use rational polynomial-time LP (Schrijver~\cite{schrijver}) for the optimum and one slack maximum per inequality on the optimal face. Determinant bounds give polynomial bit lengths for basic optima: an order-$d$ minor of $B$-bit entries has $O(d(B+\log d))$ bits. Remaining inequalities are simultaneously strict at the average of their slack witnesses, proving the retained equations give the affine hull. For affine equations $Eu=f$, the homogeneous system at height $r$ is $[-f\mid E](r,u)^\top=0$, with $(r,u)$ written as a row. Clear denominators again. Use polynomial Smith reduction with multipliers~\cite[pp.~499--507]{kannan}; one may first retain rationally independent rows of the homogeneous matrix and pad with zero rows to a square matrix. The unimodular right columns for zero diagonal entries form a basis of the entire integer kernel. Their height gcd is the projected generator by Proposition~\ref{prop:lattice}. Polynomial bit complexity of the reduction bounds its intermediate bit lengths; successive gcds are polynomial as well. A rational nullspace basis cleared columnwise could instead span a proper sublattice.

For $V$ input with $m$ vertices, add $2lm$ real nonnegative barycentric variables, $2l$ normalizations and $2ln$ coordinate equations. Project the optimal affine hull by projecting a particular point and a direction basis, then recover equations by rational elimination. This works since affine combinations commute with projection. Minor bounds again apply using fraction-free elimination. Enforce integrality only after projection: for the rectangle with vertices $(\pm1/2,\pm1)$, empty list and target $y$, $(0,\pm R)$ always attain saturation, but integral barycentric counts at the top force even height to make $x$ integral.
\end{proof}
\begin{verbatim}
for each model:
    maximize b; restrict to the optimum
    retain equations and inequalities of maximum slack zero
    project affine hull to original table; clear rows H u = h
    compute integer kernel basis of [-h | H]
    return gcd of absolute first entries
\end{verbatim}
For the single square query $2kx+y$ with target $y$, saturation forces the difference in $y$ to be $2R$ and in $x$ to be $-R/k$. Thus the projected heights are divisible by $k$, and height $k$ is feasible by the cube difference property. This also shows why the period in bits can be short while a profile table is exponentially long. No polynomial claim is made for implicit lists, integer widths or the onset algorithm.

\section{Feedback depth and geometric bounds}
\paragraph{Feedback rounds.}

For a nonempty menu ($m\ge1$), choose every batch before observing any of its answers. Let $W_j$ allow at most $j+1$ nonempty batches of total size at most
$q\ge1$, with feedback only between batches. Then $W_0$ is static,
$W_{q-1}=W_q$ fully adaptive, and the chain is nonincreasing.
Treat each batch as a single vector query and every permitted
segmentation as a list. A lower witness for threshold $b$ consists
of one oriented indistinguishable pair per list of separation at
least $b$, agreeing on common batch prefixes. Indeed such a table
answers every tree; conversely if no tree beats $b$, for each
available first batch some answer defeats all continuations (else
combine successful trees). Recurse separately under these answers,
taking a pair also at each permitted stop; stopping early can be
removed by padding to budget. This proves the assertion including
variable batch lengths. Adding tables proves superadditivity.
For every level the static pairs at $R$ yield centred pairs
$\pm(y-x)$ at $2R$ with all answers zero, so
$2W_0(R)\le W_j(2R)$. Clearing denominators at the finitely many
real static optima and centering gives simultaneous saturation.
Consequently all tail periods divide twice the static period and
are multiples of it; by nesting of saturation sets they switch
at most once. Between any two levels the all-radii conditions hold,
and the total tail gain is bounded by $\lambda k$ for static period
$k$. The converse for entire sequences is proved below.

\paragraph{Elementary geometric bounds.}
In the unrestricted scalar menu model with a strict gain and
positive slope the query rank on the span of the domain exceeds
$q$, since otherwise a static basis dominates every tree.
For $q=2$ this gives dimension at least three. In dimension three
rank three alone does not force zero slope with budget two: use the three coordinate sensors on a cube with their sum as target.
For a period $k$ at fixed dimension $d$ and fixed facet bound $f$,
if all inequality and query coefficients after integer normalization
(including right sides) are at most $H$ in magnitude, and the menu
size and budget are fixed, then $k\le(d!H^d)^N$ where $N$ is the
number of static lists. Indeed for each list maximize the target on
the unit kernel section. A vertex denominator divides a nonzero
$d$-row determinant by Cramer's rule, bounding each denominator
by $d!H^d$. At their product the opposite vertices saturate every
list and hence the static optimum, proving divisibility at every feedback level. Only subsets of sensors matter here, so one may use $N\le2^m$ even with repetitions. This uses
an ambient inequality description including any affine equations.
In particular fixed dimension and menu require $\Omega(\log k)$
coefficient bits for unbounded periods. Without coefficient bounds
even an interval $[-1/k,1/k]$ with zero information and identity
target gives width $2\lfloor R/k\rfloor$ of least deficit period
$k$. Thus no growing lower bound on dimension or facets follows
from period alone.

\section{Local face tests and extensions}

Use the original finite list model. Write $h_\ell=\max_{P\cap\ker M_\ell}g$,
$\delta=\min h_\ell$ and call a list tight when $h_\ell=\delta$.

\begin{proposition}[Local obstruction]
For each tight list let $F_\ell$ be the maximizing face of its central
section and $H_\ell$ the smallest face of $P$ containing it.
At integral height $r$ solve in integer endpoints
\[
 M_\ell x_\ell=M_\ell y_\ell,\qquad
 g(y_\ell-x_\ell)=2r\delta,\qquad
 y_\ell,-x_\ell\in r\,\mathrm{aff}(H_\ell)
\]
for tight lists only. Restrict all endpoints to $\mathrm{span}(P)$. For other lists impose just the measurement
equalities. Interpret affine equations homogeneously even at zero.
Let $p$ be the lcm of the positive generators of the individual
height groups. At height $p$ choose any solution $w$. Let $B$ take
differences of answers on shared prefixes (one reference per prefix),
and let $K$ be the joint integer solution lattice at height zero
before prefix matching. Then
\[
 p_s=p,\qquad p_a/p_s=\mathrm{ord}([Bw]\text{ in }\mathbb Z^{\mathrm{rows}(B)}/BK).
\]
The order is one or two. In particular membership in $BK$, not
coordinatewise parity alone, tests equality.
\end{proposition}
\begin{proof}
At saturation of height $r>0$, $(y_\ell-x_\ell)/(2r)$ belongs to $F_\ell$
for tight lists, forcing both indicated points into $H_\ell$.
Conversely take centered pairs with positive endpoint in the relative
interior of each $F_\ell$. Such a point lies in the relative interior
of $H_\ell$: every supporting equality there holds throughout $F_\ell$.
For loose lists take a maximizer contracted toward zero just enough
to remain strictly above $\delta$ and in the relative interior of $P$.
Consequently the equations describe the entire linear span of the
saturation cone, with or without prefix matching, provided endpoints
are also restricted to $\mathrm{span}(P)$ throughout (including loose
lists). Indeed all remaining inequalities are relatively strict at
this common centered table. A rational relative interior table scales
to an integral one; adding sufficiently many copies moves any lattice
vector of the span into the cone. Thus projected heights generate
exactly the saturation gcd. Independent lists give the intersection
of their height groups. At height $jp$ all solutions form $jw+K$;
prefix feasibility is precisely $jBw\in BK$. Centering each pair
as $(x-y,y-x)$ gives a matched solution at twice the height.
\end{proof}

\begin{corollary}
If every central section has an integral maximizer then both widths
equal $2R\delta$ at every radius. This holds for integral right sides
and totally unimodular stacked domain and list matrices.
\end{corollary}
\begin{proof}
Centered integral pairs attain the continuous upper bound.
Appending negatives of measurement rows preserves total unimodularity;
a nonsingular active basis gives integral vertices by Cramer's rule.
\end{proof}

\begin{proposition}[Cross-polytope switch]
On the unit $\ell_1$ ball in dimension four take target $\sum_i x_i$
and lists $(c,x_1-x_2,x_3)$ and $(c,x_3-x_4,x_1)$, where
$c=2(x_1-x_2)+x_3-x_4$. Then
\[
 W_s=2R,\qquad W_a=4\lfloor R/2\rfloor .
\]
\end{proposition}
\begin{proof}
The kernels are generated respectively by $(1,1,0,0)$ and
$(0,0,1,1)$. Each permits separation $2R$ by placing $-R$ on
one coordinate and $R$ on the other in the two endpoints.
Equality forces nonpositive and nonnegative endpoints respectively,
supported on that pair, with absolute masses $R$. For odd $R$ the
first list therefore requires even $c$ and the second odd $c$.
Choose the opposite list. Separations are even, and centered pairs
with multiplier $\lfloor R/2\rfloor$ give the matching lower bound.
\end{proof}

\begin{proposition}[Asymmetric dilates]
For any rational polytope containing zero, both widths are
$\lambda_i R+O(1)$ with eventually periodic remainders, where
$\lambda_i$ is the corresponding continuous joint table optimum.
If $-(P-z)\subseteq s(P-z)$ for $s\ge1$, then
$\lambda_s/s\le\lambda_a\le\lambda_s$.
\end{proposition}
\begin{proof}
The finite transcript argument uses no symmetry. Clear denominators
of an optimal rational table at height $q$; addition implies the
nonnegative deficits decrease along each residue modulo $q$ and
are discrete, hence stabilize. For each static pair write its
translated endpoints as $u,v$. Both $\pm(v-u)/(s+1)$ belong to
$P-z$ by convex combination of $v,-u/s$ or $u,-v/s$.
This centering is in the continuous problem only: $z$ need not be integral. Centering at $z$ thus gives even $\lambda_a\ge2\lambda_s/(s+1)$.
\end{proof}

\paragraph{Sharp budget example.}
Take nonnegative integer pairs $(u_i,v_i)$ of total mass at most
$R$, $1\le i\le n$. Measure all masses $u_i+v_i$, then all but
one of the $u_i$, in lists indexed by the omitted index. For target
$\sum u_i$ the residual width is exactly the omitted mass.
Thus $W_s=R$ and $W_a=\lfloor R/n\rfloor$: omit a smallest mass,
and use equal masses for the converse. In particular no positive
universal slope ratio survives increasing dimension. More generally
for $N$ lists the continuous ratio is at least $1/N$ when defined:
for list $j$ average its optimal static pair with the first endpoints
of every other list, dividing by $N$. All first endpoints now agree
and each separation is at least $\lambda_s/N$. The example is sharp.

\paragraph{Uniform symmetric bound.}
For each list choose an optimal central vertex with denominator
$q_\ell$. Centering its multiples gives
\[
 W_s-W_a\le 2\delta(\max_\ell q_\ell-1).
\]
Indeed each list achieves at least $2\delta(R-q_\ell+1)$ on the
zero transcript. For integral inequalities and rows bounded in
absolute value by $D$ including right sides, Cramer's rule and
Hadamard give $q_\ell\le T=(\sqrt n D)^n$ and
$\delta\le n\|g\|_\infty T$. No common denominator is needed.

\paragraph{Fixed precision channels.}
Fix integer parameters $E,L\ge0$, $h\ge1$ independent of radius; each reading permits a fresh legal report. Consider separately integer errors of magnitude at most $E$,
arbitrary closed integer-endpoint intervals of length $L$ containing
the truth, floor bins of fixed positive integer width $h$, and
nearest-multiple bins with ties upward. Their transcript constraints
for true value $t$ are respectively
$|t-a|\le E$, $a\le t\le a+L$, $ha\le t<ha+h$,
and $2ha-h\le2t<2ha+h$ (report the left endpoint or bin index).
For each channel on the original symmetric domain both widths are
$2\delta R+O(1)$ with eventually periodic signed remainders.
Indeed a joint table uses one report per prefix, valid for both
endpoints of every extending list. The adversarial induction is
unchanged. Every exact table lifts by consistent reporting.
Adding a centered integral exact saturation table of height $q$
preserves all reports and increases guaranteed separation by
$2q\delta$. For a tight list write $P=\{x:Ax\le b\}$.
LP duality gives $g=A^\top u+M_\ell^\top v$ in column notation,
$u\ge0$, $b^\top u=\delta$. Hence separation is at most
$2R\delta+\|v\|_1 C$, with $C=2E,L,h-1,h-1$ respectively.
Bounded monotone discrete remainders on residues stabilize.
For the identity query and target on $[-R,R]$ widths are
$\min(2R,C)$ for the first two channels and $h-1$ once $R\ge h$
for either bin convention, by taking a full bin.

\paragraph{Erasures.}
For at most $e$ flagged missing reports per path, keep one flag
per prefix in the finite table, dropping within-list and prefix
answer constraints only for erased reports. For each fixed legal
flag pattern this is an exact homogeneous table problem with slope
twice the minimum central maximum over surviving rows of the lists:
centered witnesses attain it. The adversarial induction maximizes
over patterns (unreached branches can use no further erasures).
Taking the maximum of finitely many eventually affine periodic
values retains the largest slope and eventual periodicity.
For static strategies take the minimum over lists of the maximum
over their erasure subsets instead. A single erased identity query
can restore width $2R$.

\paragraph{Transportation lift.}
In a $2$ by $6$ nonnegative transportation table with column sums
$2R$ and row sums $6R$, project to the first three top entries minus
$R$. The image is the entire integer cube: complete the top row by
the three complementary entries and fill the bottom by complements.
Pull back any cube queries and target through this projection,
discarding known additive constants. Every transcript and separation
is preserved in both directions. Thus even integral transportation
domains admit the cube switch without joint unimodularity.

\section{Dimension versus centrally symmetric descriptions}
\label{sec:dimension}

There are two distinct questions. Can one shorten the description
of the signed budgets by introducing centrally symmetric auxiliary
variables? Can one instead replace the budgets while retaining the
information problem? The answers below go in opposite directions.
Facets and dimension are relative to the affine hull. An extension
means an affine image of a polytope, with central symmetry required
of the entire lifting polytope. The first result does not even
require preservation of lattice points.

\begin{proposition}[Exact symmetric extension cost]\label{prop:antipodal}
Let $P$ be a positive-dimensional centrally symmetric polytope
such that for each facet the facet and its opposite together
contain all vertices. Every centrally symmetric extension has at
least as many facets as $P$. In particular a product of weighted
cross-polytopes of dimensions $d_1,\ldots,d_b\ge1$ has minimum
symmetric extension size $\sum_i2^{d_i}$, counting individual facets.
\end{proposition}
\begin{proof}
Center both polytopes at zero so the projection is linear. Choose
one preimage of each vertex, choosing opposite lifts for opposite
vertices. For each facet of $P$ its inverse image in the extension
is a nonempty proper exposed face, hence lies in some facet of the
extension. This latter facet contains the chosen lifts of every
vertex on the given facet. It cannot contain a chosen lift of any
other vertex: its antipode is already there, whereas zero is
relatively interior. Thus its incidence on the chosen lifts
identifies the original facet exactly. This gives an injection,
and the identity extension attains equality. A cross-polytope has
one facet per sign vector, and the product has one facet for each
choice of a factor and one of its facets. The vertex condition
passes to products.
\end{proof}

In the displayed construction of Theorem~\ref{menu}, over the reals
take $x,t$, the move variables in each row, and each strip residual
as coordinates. The equation for the answer uniquely determines
the corresponding quotient variable; the residual determines its
query coordinate. These are invertible linear changes on the span,
not claimed to be lattice changes. With both signed options retained
as separate variables, $N=(s+1)J$ and $2N$ moves per row, the
polytope is a product of two intervals and $s$ weighted
cross-polytopes of dimension $2N+1$. Thus its dimension and exact
minimum number of facets among centrally symmetric extensions are
\[
 2+s(2N+1),\qquad 4+s\,2^{2N+1}.
\]
Likewise the two full signed budgets of Theorem~\ref{uniform}
give dimension $8k+4$ and exact cost $4+2\cdot2^{4k+1}$.
These are not lower bounds for other realizations of the widths.

\begin{theorem}[Compressed switch]\label{thm:compressed}
Take the word of Theorem~\ref{classification},
$B=\max(1,\max U)$, $a=2+\lceil\log_2 k\rceil$ and
$w=\lceil\log_2(B+1)\rceil$. With two readings from three
coordinate sensors in arbitrary order, and a distinct coordinate
target, the widths
\[
 F(R)=LR-B[k\nmid R],\qquad G(R)=F(R)-U_{R\bmod 2k}
\]
admit full-dimensional centrally symmetric rational realizations:
\begin{enumerate}
\item for $L=2B$, in dimension $4+2(a+w+2)$;
\item for $L=2B+\lfloor B/2\rfloor$, in dimension $4+2(a+3)$.
\end{enumerate}
There are $O(k+w)$ inequalities in the first case and $O(k)$
in the second, with $O(\log(2kB))$ bits per coefficient. In
particular, the first dimension is logarithmic in $k$ for
polynomially bounded amplitude; the second is logarithmic
independently of amplitude.
More generally, for $0\le t\le w$ additional digits per block,
one can take
\[
 L=2B+\lfloor B/2^{t+1}\rfloor,\qquad
 d=4+2(a+t+3)
\]
with $O(k+t)$ inequalities. At $t=w$ one may remove one
coordinate per block as in the first case.
\end{theorem}

\begin{proof}
Use the two switch prices $d_i$ and relation matrices $T_i$
of Theorems~\ref{classification} and~\ref{uniform}. Specifically
the columns are $(k,c_i),(0,4)$ with $c_1=0,c_2=2$. In each
quotient every label has a unique address $(j,u)$,
$0\le j<k$, $0\le u<4$. Write $h=(1,0)$ and $e=(0,2)$.
The prices are subadditive, even in the answer, and between zero
and $2B$. The price at zero is zero. Apart from zero and $e$,
all prices are at least $B$. Separate these two exceptional
addresses even when their prices coincide with other prices.

\paragraph{One block.}
Suppress the block index. Use two signed integer counts $z_0,z_e$
for the exceptional addresses, and abbreviate
\[
 r=R-|z_0|-|z_e|,\qquad
 Y=2x+C\tau-q,\qquad C=2L.
\]
There is no variable for $r$. Require $r\ge0$. Use a signed count
$n$, address digits $b_1,\ldots,b_a$, and a profit $p$ for the
remaining moves. Write $D b$ for binary decoding into the two
components $(j,u)$ with the last two bits assigned to $u$.
Put $V=L-B$. Require
\begin{align*}
 |n|&\le r,\quad |2b_l-n|\le r,\quad |p|\le Vr,\\
 (z_0+z_e+n)h-z_e e-D b&=(0,\tau)+T v,\\
 Y&=Lz_0+(L-d(e))z_e+p .
\end{align*}
Here $v$ is a two-component quotient variable. In the first
construction $p=\sum_{l=0}^{w-1}2^l p_l$ is a linear form in
$w$ digits subject to $|2p_l-n|\le r$. In the second $p$ itself
is a coordinate, and we add
\[
 |2p-(2L-3B)n|\le Br .
\]
This holds at $n=1$ for every intended profit in $[L-2B,L-B]$.

\paragraph{Address gates.}
For each binary address $\alpha\in\{0,1\}^a$ write
\[
 Z_\alpha=n+\sum_{l=1}^a(2\alpha_l-1)(2b_l-n),
 \qquad d_*=a+1 .
\]
If $D\alpha$ is outside the rectangle or is exceptional impose
$|Z_\alpha|\le(d_*-2)r$. Otherwise put $f_\alpha=L-d(D\alpha)$
and impose both signs of
\[
 \left|V Z_\alpha\ \pm (p-f_\alpha n)\right|\le Vd_* r .
\]
For $r=n=1$ the address digits are binary; the matching score
is $d_*$ and every nonmatching score has absolute value at most
$d_*-2$. Thus exactly the valid addresses are possible, and
each forces its indicated profit. Conversely each intended point
passes all nonmatching gates since $|p-f_\alpha|\le2V$.
Negation covers $n=-1$. These gates use one or two absolute
inequalities per address, not one per possible profit.

\paragraph{Loss certificate.}
For either orientation $\sigma\in\{-1,1\}$, the exceptional
counts contribute $|z_0|+|z_e|$ individual slots. A positive
oriented slot for label $g$ costs $d(g)$ and has deficit label
$g$; a negative one costs $2L-d(g)\ge2B$ and has label $2h-g$.
This follows by subtracting its oriented contribution to the
answer from $h$. The remaining cost and label are
\[
 Lr-\sigma p,\qquad rh-\sigma(nh-D b).
\]
If $r\ge2$ the cost is at least $Br\ge2B$, so it covers any
label. If $r=0$ both vanish. At $r=1$ and $|n|=1$ the gates
give precisely one signed slot. Finally if $r=1,n=0$, all address
digits vanish. In the first construction all profit digits vanish
too. In the second $|p|\le\lfloor B/2\rfloor$ by integrality.
Either way the cost is at least $2B$. Thus the remaining cost
always covers the price of its label. The answer equation and
subadditivity now give
\[
 LR-\sigma Y\ge d(Rh-(0,\sigma\tau))=d(R,\tau).
\]
This argument never decodes an arbitrary long sum of binary
addresses. Only the case of one remaining slot needs decoding.

\paragraph{Attainment and the other orders.}
For $R>0$ take $R-1$ zero-label slots and one slot of label
$Rh-(0,\sigma\tau)$ in the quotient, all of sign $\sigma$.
Use an exceptional count or a valid gate for the last slot as
appropriate. The answer equation has integral $v$ and
$Y=\sigma(LR-d(R,\tau))$. In particular the other block can
always be completed independently. Use $|\tau|\le4R$ and
$|x|\le(2C+L)R$. For desired magnitude $m=LR-d(R,\tau)$ take
$q=m\bmod2$ and $x=(q-C\tau\pm m)/2$. The even $C$ gives
integer endpoints and the box contains both. The switch identity
\eqref{switch} therefore gives the stated optima starting with
$\tau$: at a minimizer of the maximum of the two prices both
continuations allow diameter at least $G(R)$.
For a first reading of $q_i$ use the same answer at a
minimizing representative $0\le\tau\le3$ for that block's price.
If $\tau$ is read next the pair just given attains $F(R)$.
Otherwise copy the positive endpoint at $\tau-4R$ with $x$
increased by $2CR$, increasing the second quotient coordinate
of each block by $R$. Both query coordinates and both $Y$'s are
unchanged; the box bound follows again from the endpoint formula.
This defeats the other continuation, repeats and stops. At zero
all variables vanish.

\paragraph{Geometry and size.}
Every inequality $|A|\le c r$ used here, $c>0$, expands into
the eight linear sign choices for
$|A|+c|z_0|+c|z_e|\le cR$. There are no nonnegative auxiliary
majorants. The equalities determine $v,q$ over the reals and
all variables are bounded. At unit radius zero is relatively
strict. To keep the four distinguished coordinates, eliminate
in each block $z_0$, the units digit of $u$, and the units
digit of profit (or $p$ itself). The first answer equation solves
for $z_0$, the second for the units digit of $u$, and the last
equation for the profit pivot, all with unit coefficients and
integral inverse. This also works for $k=1$ with no digits for
$j$. The free dimensions are as claimed. There are $2^a<8k$
addresses, and only constantly many substitutions with polynomially
bounded integer coefficients. This proves the size bounds.

\paragraph{Interpolation.}
In the second construction take the interpolated $L$, write
$\delta'=L-2B$, $D'=2^t$, introduce $t$ digits
$|2c_j-n|\le r$, and put $c=\sum_{j=0}^{t-1}2^j c_j$.
Replace the extra bound on $p$ in that construction by
\[
 |2D'(p-\delta'n)-B(2c+n)|\le Br.
\]
For $r=n=1$ the $D'$ choices of $c$ cover the entire interval
$[\delta',\delta'+B]$ by adjacent closed intervals of length
$B/D'$. For $r=1,n=0$ all these digits vanish, so
$|p|\le\lfloor B/(2D')\rfloor=\delta'$. The gates and the
loss certificate are unchanged. Since $D'\le 2^w\le2(B+1)$,
clearing coefficients retains the stated bit bound.
\end{proof}

\begin{proposition}[A matching logarithmic obstruction]\label{prop:midpoint}
Fix the number of available sensors and the reading budget.
For infinitely many $k$ there is a binary gain word of prescribed
least static period $k$ for which every realization at the
unrestricted minimum positive slope for this prescribed period
($\lambda=2$) has dimension $\Omega(\log k)$, even
if the gain is prescribed only eventually. For the two-reading,
three-sensor problem this order is attained.
\end{proposition}
\begin{proof}
Let $\ell$ be the number of legal lists, bounded in terms of the
fixed resources. At a collection of radii of one parity choose
optimal joint adaptive witness tables (Lemma~\ref{lem:witness}).
In dimension $d$ the lattice in the span has rank $d$. There are
at most $2^{2d\ell}$ parity patterns for the $2\ell$ endpoints,
using a lattice basis. Two tables with the same pattern have an
integral componentwise midpoint at the mean radius. Only the endpoints need matching parities: each new target difference is integral and at least the mean of the lower bounds, even if the mean itself is half-integral. Convexity
and all prefix equalities persist, so the adaptive deficit there
is at most the average of the two deficits. Hence a set with
strictly larger midpoint deficits for every distinct pair has
size at most $2^{2d\ell}$.

Take $k=3^m$, $m\ge2$, and the odd representatives
\[
 X=\left\{5+6\sum_{j=0}^{m-2}\epsilon_j3^j:
                  \epsilon_j\in\{0,1\}\right\}.
\]
They are units modulo $k$, lie strictly between $1$ and $2k$,
and no midpoint of two distinct members belongs to $X$:
in the equation for the ternary digits no carry is possible.
Set $U=0$ at zero and on $X$ modulo $2k$, and one elsewhere.
Then $U_k=U_1=1$ and the opposite-pair condition holds.
All positive powers of two have price one. Centering iterated
from 1 gives $S(1)\ge1$, so $\lambda\ge2$ by the unit bound;
Theorem~\ref{thm:compressed} attains two.

At that slope $S(1)=1$ and centering propagates $S(2^j)\le1$.
Conversely iteration from any unit gives $S\ge1$ there.
The powers of two cover the units modulo $3^m$: the order is
two modulo three and $4^{3^j}-1$ is divisible by exactly
$3^{j+1}$, by cubing and expanding. Thus the order is
$2\cdot3^{m-1}$, the number of units. Every midpoint is also a
unit since all elements of $X$ are congruent to two modulo three.
The transfer to odd representatives uses the period $k$ of $S$, even though $U$ is indexed modulo $2k$. Consequently $A=S+U$ is one on $X$ and two at all distinct
midpoints. Translate the whole set by a sufficiently large
multiple of $2k$ to be on the stable tail. The parity bound gives
$2d\ell\ge m-1$. The upper bound follows from the first compressed
switch with $B=1$.
\end{proof}

\begin{corollary}[Worst case for the prescribed compressed pair]
For each $k\ge2$ consider the pairs of Theorem~\ref{thm:compressed}
with $L=2$, $B=1$. At budget two and menu size three the
worst-case minimum dimension is $\Theta(\log k)$ as $k$ grows.
\end{corollary}
\begin{proof}
Put $m=\lfloor\log_3(k-1)\rfloor$ and take
$X=\{1+2\sum_{j=0}^{m-1}\epsilon_j3^j:\epsilon_j\in\{0,1\}\}$.
All points and their midpoints lie in $[1,k-1]$. Again prescribe
$U$ zero at zero and on $X$, one elsewhere modulo $2k$.
The opposite-pair condition holds since $U_k=1$. Now $S=1$
throughout this interval by prescription, with no orbit argument
needed. Distinct midpoints avoid $X$ by the same ternary argument.
The preceding parity bound applies to $2^m$ points, and the
compressed switch gives the upper bound.
\end{proof}

\begin{theorem}[Exact dimension for one fixed sensor]\label{thm:fixed-dimension}
Fix $k\ge2$. Consider integer superadditive widths $H\ge0$ with
$H(0)=H(1)=0$, $H(R)\le\lambda R$ and
$H(R+k)=H(R)+\lambda k$ for every $R\ge0$, with $\lambda>0$.
In the one-reading problem with one fixed integer linear sensor
nonzero on the span, the worst-case minimum dimension is exactly
$k$. For zero readings, restricted to even widths, it is exactly
$k-1$. Both lower bounds already hold for examples with least
deficit period $k$. Here the amplitude is unrestricted.
\end{theorem}
\begin{proof}
Use coordinates $y_2,\ldots,y_k$ with
$\sum_{j=2}^k j|y_j|\le R$. Then
$V(y)=\sum_{j=2}^k H(j)y_j$ has maximum $H(R)$ by superadditivity,
using copies of $k$ and the remaining height unless it is zero
or one. For even widths use target $V/2$ with no information.
For one reading add $|x|\le CR$ with integer $C>\lambda+1$,
use target $x$ and read $2x-V(y)$. The diameter is at most
$H(R)$, attained by the two signs at the common answer
$H(R)\bmod2$. This also handles zero radius.

For the converse put
\[
 K=(2k^2+1)^k,\qquad M=2k^2K,\qquad b=2K+1,\qquad L=b^k.
\]
Use the periodic half-deficit $d(0)=0$, $d(1)=L$,
$d(j)=L+b^j$ for $2\le j<k$, and take
$H(R)=2(LR-d(R\bmod k))$. Every nonzero deficit is between
$L$ and $2L$, so $d$ is subadditive. The widths are admissible
and even, and the zero set fixes the least period.
The $k-1$ values $H(2),\ldots,H(k)$ admit no nonzero integer
relation with coefficients of absolute value less than $K$.
Indeed, divide by two. The terms involving $b^j$, $j<k$, have
total absolute value less than $b^k$ by the geometric sum.
They must therefore cancel exactly, and successive reduction
modulo $b$ after dividing out powers of $b$ forces each coefficient
at $2,\ldots,k-1$ to vanish. The last then vanishes as well.

At each radius $j=2,\ldots,k$ take an oriented maximizing
difference $v_j$ in the sensor kernel, or just in the span when
there is no information. It belongs to $2jP$ and has target
value $H(j)$. Let $D$ be the rank of the lattice in this kernel
within the span, respectively in the whole span. The $K^{k-1}$
sums $\sum c_jv_j$, $0\le c_j<K$, must have distinct residues
modulo $M$ in this lattice. Otherwise subtract two sums and
divide by $M$. The result is a lattice vector in $P$, since
$2\sum j|c_j-c'_j|\le 2k^2K$, and it has nonzero target
by independence. Together with zero this contradicts $H(1)=0$.
Thus $M^D\ge K^{k-1}$, whereas $M^{k-2}<K^{k-1}$. Hence
$D\ge k-1$. A nonzero sensor on the span costs one more dimension.
The argument concerns a fixed sensor, not a minimum over several
sensors whose maximizing differences need not have value $H(j)$.
\end{proof}

\section{Realizing an entire feedback chain}
Number the levels by the number of batches, starting at one. All
orders and repetitions from one finite scalar menu are allowed.
Level $b$ permits at most $b$ nonempty batches of total length at
most $q$, with early stopping. Each batch is chosen before seeing
any of its answers. Domain, target and menu are common to all levels
and radii; $H_b=W_{b-1}$ in feedback-round notation.
\begin{theorem}[Simultaneous realization]
For budget $q\ge1$, the complete width sequences $H_1,\ldots,H_q$
are realizable on a compact origin-symmetric rational polytope if
and only if they are nonnegative integer superadditive sequences
vanishing at zero, with some common $\lambda\ge0$ such that
\[
 \lambda R\ge H_1(R)\ge\cdots\ge H_q(R),\qquad
 2H_1(R)\le H_q(2R)
\]
and simultaneous equality to $\lambda z$ at some integer $z>0$.
A menu of $(3^q-1)/2$ coordinate sensors suffices.
\end{theorem}
\begin{proof}
Necessity follows by the batch-prefix argument: add witness tables,
center static pairs at twice the height, and clear the denominators
of the finitely many optimal continuous central pairs. The zero
slope case uses the zero polytope. Suppose $\lambda>0$.
Choose a common onset $T\ge1$ and $J=T+z$ as in the menu theorem:
the deficits on each progression of step $z$ decrease weakly and
have constant fractional part. Each $R$ splits into heights at most
$J$ additively for all $H_i$.

\paragraph{A local gate.}
For each depth $d<q$ put $F=H_d$, $G=H_q$. We need three rows
sharing a scalar report $t$ modulo an integer $M$. A row of colour
$i$ has items of heights $1\le h\le J$ labelled $\pm e_{j,h}$
for $1\le j\le3$. For $j=i$ provide each profit $H_l(h)$,
$d\le l\le q$; otherwise provide profit zero. A representation is
a multiset of items with total encoded label $t\bmod M$. Write $a$
for its total height and $p$ for its total profit. Always $p\le F(a)$.
There is an encoding such that for each $t$ one can select a colour
simultaneously for all representations of that colour with
\[
 \begin{array}{ll}
 p\le G(a)&(a<T),\\[-2pt]
 \end{array}
 \qquad\text{or, in a separate selection,}\qquad
 \lambda a-p\ge A(a)\quad(a\ge0),
\]
where $A$ is the periodic tail deficit of $G$. The first selection
will be used for small total radii, the second for large ones.
The heights compared across colours need not agree.

Here are details. Write $S$ for the tail deficit of $F$, $k$ for
its least period. Subadditivity on large representatives, ordering
and centering give $S\le A$, $A(2u)\le2S(u)$, with both functions
subadditive and bounded above by $\lambda u$ at $u\ge0$. Translation
by a zero of a subadditive periodic nonnegative function vanishing
at zero is a period. Thus $A$ has period $2k$, each saturated
$F$-height is divisible by $k$, and $A-S\le\lambda k$ by averaging
$A(r)\le\lambda r$ and $A(r)\le2S(r)+\lambda(2k-r)$ on $[0,2k)$.

Encode the $N=3J$ basis vectors by distinct powers with exponents
$0,\ldots,N-1$ of an odd $B>2T+2$ modulo $B^N$.
For the second component charge each own item as if it earned
$F(h)$, which can only lower its cost. Let $\eta$ be the smallest
positive cost among these and the foreign items, choose a power of
two $P>2+2\max A/\eta$, and set $Q=P^N$. Modulo $8Q$ encode
nonsaturated basis vectors by distinct powers of $P$ with exponents
below $N$, saturated ones by $Q2^{j-1}h/k$. Combine by the Chinese
remainder theorem, $M=B^N8Q$. Negative labels have opposite codes.

If all colours violate the small-height test, pick one violating
representation per colour. Their formal net labels coincide by
successive reduction modulo $B$ (digit differences have magnitude
less than $B$). In a row let $u,v$ be positive and negative own
heights and $f$ foreign height. Comparing with a different row bounds
$|u-v|$ by that row's foreign height. In a row of largest $f$,
$2\max(u,v)\le a$, so $p\le 2F(\max(u,v))\le G(a)$, impossible.

If all violate the second test, pick one violation per colour.
Even the lowered costs are below $A(a)$. No saturated foreign item
occurs: it costs at least $\lambda k$ and the rest costs at least
$S(a)$ by periodicity and subadditivity. Modulo $Q$, the remaining
nonsaturated net labels coincide by the digit bound. Subtract their
common code; the quotient by $Q$ modulo eight is the same in all
rows. In row $i$ it equals $2^{i-1}$ times the signed sum of
saturated own heights divided by $k$. At most one such sum is odd,
by distinct powers of two. Compare two even rows, using $u,v,f$
only for nonsaturated items. In the one with larger $f$, put
$l=|u-v|\le f$ and $m=\max(u,v)$. Its omitted height is a multiple
of $2k$, hence
\[
 A(a)\le 2S(m)+\lambda(f-l)
 \le S(u)+S(v)+\lambda f\le\lambda a-p,
\]
a contradiction. For the middle inequality use $S(m)\le S(m-l)+S(l)\le S(m-l)+\lambda l$. This proves both simultaneous selections.

\paragraph{One budget per leaf.}
Use a complete ternary tree with root at depth one and leaves at
depth $q$. Each internal vertex $v$ is a sensor $t_v$, with modulus
$M_v$ of its depth; each leaf $w$ is a sensor $s_w$. Write $v<w$
for strict ancestors, and use at $v$ the colour of the edge toward
$w$. The target is a separate integer coordinate $x$. Impose
$|x|\le KR$, $|t_v|\le M_v R$ with integer $K$ specified below.
For each leaf independently take signed integer multiplicities
$y_{vj}$ of the corresponding gate items with codes $c_{vj}$,
profits $p_{vj}$ and heights $h_{vj}$, and neutral multiplicities
$n_h$ for $1\le h\le J$. All auxiliaries here are private to the
leaf. Impose
\[
 \sum_j c_{vj} y_{vj}=t_v+M_v b_{v,w}\quad(v<w),\qquad
 Y_w=2x+\sum_{v<w} C_v t_v-s_w ,
\]
\[
 \sum_{v<w,j} h_{vj}|y_{vj}|+\sum_h h|n_h|
 +z\left|Y_w-\sum_{v<w,j}p_{vj}y_{vj}-\sum_h H_q(h)n_h\right|\le R.
\]
Here $b_{v,w}$ is integral and $C_v=2D/M_v$ with $D$ an integer
common multiple of all moduli with $D>\lambda+1$; choose
$K>D+\lambda+1$.
All equations are homogeneous, all coordinates bounded by the
displayed constraints or their defining equations, and simultaneous
negation preserves feasibility. Sign expansion therefore gives a
compact symmetric rational polytope. Signed coefficients split into
units with the appropriate label signs and total unsigned profit
bounding the absolute contribution. Each unit of residual costs
height $z$ and contributes one, at most $H_q(z)$.

With $b$ batches follow selected edges for the first $b-1$ depths
(one probe per batch), then choose an arbitrary completion and read
the remaining vertices on it in one batch. At $R<T$ each selected
gate contributes at most $H_q(a)$, each later gate at most $H_b(a)$.
At $R\ge T$ the corresponding costs dominate the tail deficit of
$H_b$ at their respective heights: for selected gates use the
second test, for later ones use $H_d\le H_b$. Neutral items, residual
and unused height satisfy the same bounds by saturation at $z$ and
nonnegativity. Superadditivity in the first case and subadditivity
of tail deficits in the second give $|Y_w|\le H_b(R)$ throughout
the transcript. Thus $|\Delta x|\le H_b(R)$.

\paragraph{Why arbitrary probe orders do not help.}
Fix $R>0$ and a deterministic strategy with at most $b$ batches.
A complete path means all $q$ vertices on a root-to-leaf path were
read, in any order. Start at a feasible point with $0\le t_v<M_v$
and $0\le x\le\lambda R+1$. If its transcript contains no complete path,
one can change $x$ by an integer $L$ divisible by $D$ and compensate
on the first unread internal vertex of each probed leaf's path
by changing $t_v$ by $-LM_v/D$, once per such vertex. These vertices
form an antichain, so each probed leaf sees exactly one change.
Take $L=DR$, so each changed $t_v$ decreases by $RM_v$ and
the corresponding private $b_{v,w}$ increases by $R$.
Then all boxes hold, all codes are unchanged, and the same private
multiplicities work after adjusting $b_{v,w}$ and recomputing leaf
coordinates to keep each $Y_w$ fixed. The indistinguishable shift
exceeds $H_1(R)$.

Simulate zero answers until the first batch for which the probes
so far cannot lie on a single path, or a probed vertex has a
strict ancestor at depth $d\le b$ not probed in a strictly earlier
batch. In the former case continue with zero answers: a complete
path is impossible by budget, so apply the shift at the origin.
In the latter case, while the probes still lie on one path, choose
such an ancestor $v$ and the child toward that descendant. No leaf
has previously been read: without such a violation its first
$\min(b,q-1)$ ancestors would have required that many strictly
ordered earlier batches (for $b=q$ handle the last batch separately
below). Put $m=H_b(R)$ and choose $x=m$, all gate reports zero
except $t_v$. At $v$ use an additive decomposition of $m$ with
heights summing to $R$ and own profit $H_b(h)$, possible since
$d\le b$. Take $t_v$ the least nonnegative representative of the
sum of the positive codes of that child. Every leaf through that
edge uses these own items; every other leaf below $v$ uses the same
labels as foreign items; leaves elsewhere use none. Set all residuals
to zero and define the leaf reports by their equations. This point
matches all earlier answers. Answer the entire current batch and
all later probes from it. If no complete path results, apply the
shift. Otherwise the path must pass through the specified edge
because it contains the descendant. Its leaf has $Y_w=m$.
At $x=0$ reverse the profit sign while preserving codes by negating
both label signs and multiplicities on that leaf. Then $Y_w=-m$
and the probed leaf report is unchanged; unprobed leaf coordinates
are recomputed. The separation is $m$.

Finally if no violation occurs and a leaf is read, the ordered
ancestor requirement forces $b=q$ and the leaf is in the last
batch. Use zero gate reports and the neutral decomposition of
$H_q(R)$ on that leaf, with $x=m$ and $x=0$ and opposite signs as
above. If no leaf is read, use the shift at the origin. This also
covers $q=1$; radius zero is automatic.
\end{proof}

\begin{corollary}
For every $q$, all adjacent levels can be strictly separated at
every odd radius: take $H_b(R)=qR-(b-1)(R\bmod 2)$.
\end{corollary}
\begin{proof}
Parity is subadditive, and all levels saturate at even radii.
Strict separation at every sufficiently large radius is impossible
by simultaneous saturation.
\end{proof}

\begin{corollary}[Words with arbitrary feedback depth]
At positive slope $\lambda$, periodic deficits $D_1,\ldots,D_q$
on a common cyclic group of order $z$ occur on the tail exactly
when $\lambda z$ is integral, each is nonnegative, subadditive,
zero at zero and congruent to $\lambda r$ modulo one at $r$, and
\[
 D_1\le\cdots\le D_q,\qquad
 D_q(2r)\le2D_1(r),\qquad D_q(1)\le\lambda.
\]
Every such chain occurs from radius zero.
\end{corollary}
\begin{proof}
For necessity take large representatives in the width inequalities.
Arbitrarily large common saturation multiples divisible by $z$
give zero deficits at zero. Integrality follows by differencing
widths a period apart. Adding a sufficiently large common saturation
multiple divisible by $z$ to radius one proves the unit bound.
Conversely $D_i(R)\le R D_q(1)$ by repeated addition, so
$H_i(R)=\lambda R-D_i(R)$ satisfies the theorem with saturation
at $z$.
\end{proof}

\section{A finite cube catalogue and a ternary obstruction}
Let the domain be the standard integer cube, the target an integer
row $g$, and the menu unrestricted in order.

\begin{theorem}[Two ternary probes]
With budget two and sensor coefficients in $\{-1,0,1\}$, in every
dimension both widths are exactly the continuous line at every
integer radius, for every target. In particular with these sensors
in dimension at most three the gain word is zero for every budget.
\end{theorem}
\begin{proof}
For each list of length at most two maximize $g u$ over
$[-1,1]^n\cap\ker M$. A vertex has at most two non-box coordinates;
their determining nonsingular minor has absolute determinant at
most two, so $d=2Ru$ is integral. It is an optimal difference.
For a first row $t$, the number of odd $d_i$ with $t_i\ne0$ is even
since $td=0$. Choose $c_i=0$ on even coordinates and $c_i=\pm1/2$
on odd coordinates so that $tc=0$, balancing the nonzero terms.
Then $c\pm d/2$ are integer cube points (odd magnitudes are at most
$2R-1$), agree on both probes and have first answer zero. Thus
whatever second probe is chosen after zero, the continuous optimum
for that list is attained. Taking the minimum proves the claim,
including early stops by padding. For dimension at most three and
budget at least three, a static basis dominates every tree; budget
one is static.
\end{proof}

\begin{proposition}[Bounded catalogue]
Fix dimension $n$, budget $q$, sensor bound $H\ge1$ and target
bound $L\ge0$, all integral with $n,q\ge1$ and bounds on absolute
values. Set $r=\min(q,n)$ and
$\Delta=\max(1,\max_{1\le j\le r}\lfloor j^{j/2}H^j\rfloor)$
(with the empty maximum ignored), $Z=\mathrm{lcm}(1,\ldots,\Delta)$.
Every adaptive deficit has eventual period dividing $Z$, every
static one has period dividing $Z/\gcd(Z,2)$. There is a terminating
algorithm returning precisely all primitive gain words and a realizing
menu and target for each, without an input menu-size bound.
\end{proposition}
\begin{proof}
For each list, the non-box coordinates of a maximizing central
vertex solve a nonsingular subsystem of at most $r$ rows with
integral right side. Hadamard and Cramer's rule bound its denominator
by $\Delta$. At $Z$ centered pairs therefore attain the continuous
line for every list simultaneously. For static saturation it suffices
that twice the radius be a multiple of $Z$: every integral difference
in the doubled cube splits into two cube points independently in
each coordinate. The saturation gcd gives the divisibilities.

Normalize nonzero sensors to primitive rows up to sign. This only
relabels answers, so enumerate subsets of these finitely many rows,
including the empty subset for zero information. For a prescribed
menu cardinality extend only by zero or allowed nonzero scalar
multiples of retained directions. For distinct rows and direction
set $V$, all sizes from $|V|$ to
$1+\sum_{v\in V}2\lfloor H/\|v\|_\infty\rfloor$ are attainable
by adding rows one at a time; omit the one if zero is forbidden.
With repetitions any available row suffices for padding, including
zero alone for the empty direction set when permitted.
General linear dependence does not suffice: adding the target $x$
to $(1,1,0),(1,0,1),(1,4,3)$ kills the odd-radius gain at budget two
although four times the first plus three times the second minus
the third already gives $6x$.
Enumerate all allowed targets (do not
divide out their content). Signed coordinate permutations may be
used simultaneously on the menu and target. If budget covers rank,
record zero gain directly.

Otherwise form both unit joint-witness polytopes as in the saturation
face test. For each let $e$ be the dimension of its cone and $D$
the largest denominator among its vertices, found by rational active
set enumeration. Use $\rho=\max(D,eD-1)$ and $z=Z$ for both.
The shortest-path proof for the onset applies unchanged: the step
decomposition uses only $\rho$, while padding needs only saturation
at $Z$, not a vertex of denominator $Z$. When $Z>\rho$ one adds a whole saturated table at height $Z$; a single edge of that height is unnecessary. Equivalently, on each
residue modulo $Z$ the least cost is achieved by a simple walk
of at most $Z-1$ steps of heights at most $\rho$. Thus compute both
widths by finite transcript recursion through radius
\[
 (Z-1)\max(\rho_s,\rho_a)+Z-1 .
\]
Read one full block beginning at $(Z-1)\max(\rho_s,\rho_a)$,
index by actual radius modulo $Z$, subtract adaptive widths from
static widths and reduce to the shortest repeating divisor, without
rotating the word. Keep one witness per distinct word. For $Z=1$
the sole word is zero. This finite bound is not a polynomial-time
claim.
\end{proof}

\paragraph{Certificate shortcuts.}
For a particular menu one may replace $Z$ by the lcm of denominators
of one maximizing vertex per list. In dimension at most two all
gain words vanish by the rank argument. For arbitrary dimension
and budget two a cheaper sufficient test for the zero word is that
all list sections have a half-integral maximizer and, for each
ordered pair, the first-row coefficients on its odd doubled
coordinates admit a signed sum zero. Indeed use the midpoint proof
above at odd radii and centered pairs at even ones.

\section{Finite checks and failure modes}
\paragraph{Arithmetic of the checks.}
The supplementary programs use exact integer and rational arithmetic.
Their finite checks are not used in the proofs. For the threshold
example they compare attainable answers across distinct colours up to
radius 64, including the negative control at slope five.

\paragraph{Why the signs and the two slots matter.}
In the box construction replacing the selected label by $(r,+\sigma t)$ makes the answer residue $-t$. At $R=\tau=\sigma=1$ this gives three instead of one modulo four. In the signed budget, charging only one slot for a residual unit also fails. Take $k=2$, $U=(0,1,0,1)$, $R=1$, $\tau=0$, $z=v=0$, $x=0$, $q_2=-1$, $q_1=0$. The modified inequalities hold, but $Y_2=1$ exceeds $L-d_2(1,0)=0$. These counterexamples concern the stated modifications only.

\paragraph{Small finite checks.}
Enumerating words over $\{0,1,2\}$ for $1\le k\le4$ gives 1260 admissible words. This count can also be checked without the code: for fixed $U_k=0,1,2$ each of the $k-1$ remaining opposite pairs has respectively $3,7,9$ choices, so the count is $\sum_{k=1}^4(3^{k-1}+7^{k-1}+9^{k-1})$. For the parity construction following Proposition~\ref{equalbudget}, we separately enumerated signed coefficients and all nine ordered pairs at radii zero through three, $1\le k\le3$, $H=1,2$, with $\lambda=H$ and $S(r)=H[k\nmid r]$. All 24 instances gave the stated static and adaptive optima. These finite checks supplement the proofs.

\paragraph{Additional verification.}
For each $1\le n\le5$ and each phase $j/n$, we enumerated normalized subadditive words with fractional parts $jr/n$ modulo one and integer parts in $\{0,1,2\}$. Among ordered pairs with the same phase we retained those satisfying the order and centering conditions. For the resulting 965 pairs we checked the conditional costs and, at the smallest compatible positive slope satisfying the unit bound, computed the maximum value at each attainable answer residue by an integer recurrence through height $N+2n$. The recurrence starts at height and residue zero and appends signed moves, residual units or unused capacity. These tests concern the conditional costs, not a separate enumeration of all strategies for all 965 instances.

\paragraph{Tests for the all-radius results.}
For the 1260 words above we compared the minimum with enumeration through the first feasible numerator (9922 decisions). A two-residue recurrence checked 69160 reachable height--residue states in 97 finite test instances. For four examples and radii zero through two, a transcript recursion optimized over all four queries at every node, including repeats. These checks are finite. A failed scalar variant illustrates why the bounded-cost condition in Proposition~\ref{equalbudget} matters. Put $F(1)=0$, $F(r)=r$ otherwise, $G(r)=2\lfloor r/2\rfloor$. With unmodified labels and radix six, a first-block move of height five encodes five, decoding to $(-1,1)$. Breaking the tie toward the first block permits value five where the bound is four. The other block can supply five dummy units. This example only rules out that selector with those labels.

\clearpage
\section*{Computational checks and data availability}
The ancillary files in \texttt{anc/Verification} contain the Python tests, Lean sources and a reference log. The Python programs generate their inputs deterministically. They compare the direct and compressed collision tests and enumerate probe traces and signed block states. No external empirical data are required.

From the \texttt{anc} directory, run the first command for the Python tests alone or the second for both the Python tests and the Lean checks with Lean 4.36.0 and Lake.
\begin{verbatim}
sh Verification/reproduce.sh --python-only
sh Verification/reproduce.sh
\end{verbatim}
The Lean files \texttt{Transcript}, \texttt{Phase} and \texttt{Blocks} formalize selected lemmas on transcripts, rounding and blocks. The manuscript gives the proofs of the full realization theorems.

\section*{Funding}
This research did not receive any specific grant from funding agencies in the public, commercial, or not-for-profit sectors.

\section*{Declaration of competing interests}
The authors declare that they have no known competing financial interests or personal relationships that could have appeared to influence the work reported in this paper.

\section*{Declaration of generative AI and AI-assisted technologies in the manuscript preparation process}
Daniil Verbitskii and Mikhail Novozhilov jointly led the research and carried out the principal mathematical work. The authors used ChatGPT, GPT-6.3 Astra via Open Grok, Claude Opus 5.6 and AI-assisted coding tools to support this work. The tools assisted with literature searches and comparisons, conjectures, candidate constructions, proof drafting and critique, and counterexample searches. This assistance extended to the sensor threshold, the fixed-slope and all-radius arguments, phase rounding, optimization, period filtering, dimension bounds, feedback chains and cube constructions.

The tools also assisted with computational experiments, verification code, partial Lean formalization, translation, editing, typesetting and submission materials. Daniil Verbitskii reviewed the mathematical arguments and the text after the use of these tools. Both authors take responsibility for the content of this manuscript.


\begingroup
\small
\begin{thebibliography}{99}
\setlength{\itemsep}{2pt plus 1pt minus 1pt}
\bibitem{lenstra} H. W. Lenstra Jr., Integer programming with a fixed number of variables, Mathematics of Operations Research 8 (1983), 538--548.
\bibitem{joshi} S. Joshi and S. Boyd, Sensor selection via convex optimization, IEEE Transactions on Signal Processing 57 (2009), 451--462.
\bibitem{extract} A. Chakrabarti and M. Stoeckl, The element extraction problem and the cost of determinism and limited adaptivity in linear queries, arXiv:2107.05810v1 (2021).
\bibitem{brown} S. Brown, W. Zhang, T. Ajayi and A. J. Schaefer, A Gilmore-Gomory construction of integer programming value functions, \emph{Operations Research Letters} 49(4) (2021), 522--529. \href{https://doi.org/10.1016/j.orl.2021.04.008}{doi:10.1016/j.orl.2021.04.008}. Proposition numbers refer to \href{https://arxiv.org/abs/2006.10223v2}{arXiv:2006.10223v2}.
\bibitem{blair} C. E. Blair and R. G. Jeroslow, The value function of an integer program, \emph{Mathematical Programming} 23 (1982), 237--273. \href{https://doi.org/10.1007/BF01583794}{doi:10.1007/BF01583794}.
\bibitem{bakhvalov} N. S. Bakhvalov, On the optimality of linear methods for operator approximation in convex classes of functions, \emph{USSR Computational Mathematics and Mathematical Physics} 11(4) (1971), 244-249. \href{https://doi.org/10.1016/0041-5553(71)90017-6}{doi:10.1016/0041-5553(71)90017-6}.
\bibitem{gal} S. Gal, C. A. Micchelli, Optimal sequential and non-sequential procedures for evaluating a functional, \emph{Applicable Analysis} 10(2) (1980), 105-120. \href{https://doi.org/10.1080/00036818008839292}{doi:10.1080/00036818008839292}.
\bibitem{traub} J. F. Traub, G. W. Wasilkowski, H. Wo\'zniakowski, \emph{Information-Based Complexity}, Academic Press, 1988. ISBN 978-0-12-697545-1.
\bibitem{novak} E. Novak, On the power of adaption, \emph{Journal of Complexity} 12(3) (1996), 199-237. \href{https://doi.org/10.1006/jcom.1996.0015}{doi:10.1006/jcom.1996.0015}.
\bibitem{krieg} D. Krieg, E. Novak, M. Ullrich, On the power of adaption and randomization, \emph{Forum of Mathematics, Sigma} 13 (2025), e152. \href{https://doi.org/10.1017/fms.2025.10101}{doi:10.1017/fms.2025.10101}.
\bibitem{shen} B. Shen, Parametrizing an integer linear program by an integer, \emph{SIAM Journal on Discrete Mathematics} 32(1) (2018), 173-190. \href{https://doi.org/10.1137/16M1102458}{doi:10.1137/16M1102458}.
\bibitem{woodspres} K. Woods, Presburger arithmetic, rational generating functions, and quasi-polynomials, \emph{Journal of Symbolic Logic} 80(2) (2015), 433-449. \href{https://doi.org/10.1017/jsl.2015.4}{doi:10.1017/jsl.2015.4}.
\bibitem{presburger} T. Bogart, J. Goodrick, K. Woods, Parametric Presburger arithmetic: logic, combinatorics, and quasi-polynomial behavior, \emph{Discrete Analysis} (2017), 4, 34 pp. \href{https://doi.org/10.19086/da.1254}{doi:10.19086/da.1254}.
\bibitem{lllp} T. Bogart, J. Goodrick, K. Woods, A parametric version of LLL and some consequences: parametric shortest and closest vector problems, \emph{SIAM Journal on Discrete Mathematics} 34(4) (2020), 2363-2387. \href{https://doi.org/10.1137/20M1327422}{doi:10.1137/20M1327422}.
\bibitem{beck} M. Beck, S. Robins, \emph{Computing the Continuous Discretely: Integer-Point Enumeration in Polyhedra}, 2nd ed., Springer, 2015. \href{https://doi.org/10.1007/978-1-4939-2969-6}{doi:10.1007/978-1-4939-2969-6}.
\bibitem{mcallister} T. B. McAllister, K. M. Woods, The minimum period of the Ehrhart quasi-polynomial of a rational polytope, \emph{Journal of Combinatorial Theory, Series A} 109(2) (2005), 345-352. \href{https://doi.org/10.1016/j.jcta.2004.08.006}{doi:10.1016/j.jcta.2004.08.006}.
\bibitem{woodsperiod} K. M. Woods, Computing the period of an Ehrhart quasi-polynomial, \emph{Electronic Journal of Combinatorics} 12(1) (2005), R34. \href{https://doi.org/10.37236/1931}{doi:10.37236/1931}.
\bibitem{schrijver} A. Schrijver, \emph{Theory of Linear and Integer Programming}, Wiley, Chichester, 1986. ISBN 0-471-90854-1.
\bibitem{hoa} L. T. Hoa, Asymptotic behavior of integer programming and the stability of the Castelnuovo--Mumford regularity, \emph{Mathematical Programming} 193 (2022), 157--194. \href{https://doi.org/10.1007/s10107-020-01595-x}{doi:10.1007/s10107-020-01595-x}, \href{https://arxiv.org/abs/2011.01067}{arXiv:2011.01067}.
\bibitem{ligthart} K. Ligthart, Value functions of separable convex integer programs are periodically convex, \href{https://arxiv.org/abs/2606.30330}{arXiv:2606.30330}, Theorem 1.
\bibitem{mande} N. S. Mande, S. Sanyal and S. Sherif, One-way communication complexity and non-adaptive decision trees, STACS 2022, LIPIcs 219, article 49. \href{https://doi.org/10.4230/LIPIcs.STACS.2022.49}{doi:10.4230/LIPIcs.STACS.2022.49}.
\bibitem{huerta} I. P. Huerta, Adaption helps for some nonconvex classes, \emph{Journal of Complexity} 2 (1986), 333--352. \href{https://doi.org/10.1016/0885-064X(86)90011-7}{doi:10.1016/0885-064X(86)90011-7}.
\bibitem{kon} M. A. Kon and E. Novak, On the adaptive and continuous information problems, \emph{Journal of Complexity} 5 (1989), 345--362. \href{https://doi.org/10.1016/0885-064X(89)90030-7}{doi:10.1016/0885-064X(89)90030-7}.
\bibitem{osipenko} K. Yu. Osipenko, Generalized adaptive versus nonadaptive recovery from noisy information, \emph{Journal of Complexity} 53 (2019), 162--172. \href{https://doi.org/10.1016/j.jco.2018.12.001}{doi:10.1016/j.jco.2018.12.001}.
\bibitem{tardos} E. Tardos, A strongly polynomial algorithm to solve combinatorial linear programs, \emph{Operations Research} 34 (1986), 250--256. \href{https://doi.org/10.1287/opre.34.2.250}{doi:10.1287/opre.34.2.250}.
\bibitem{parse} D. Klein and C. D. Manning, Parsing and hypergraphs, IWPT (2001), 123--134.
\bibitem{kannan} R. Kannan, A. Bachem, Polynomial algorithms for computing the Smith and Hermite normal forms of an integer matrix, \emph{SIAM Journal on Computing} 8(4) (1979), 499-507. \href{https://doi.org/10.1137/0208040}{doi:10.1137/0208040}.
\bibitem{group} A. Basu, R. Hildebrand and M. K\"oppe, Light on the infinite group relaxation, \href{https://arxiv.org/abs/1410.8584}{arXiv:1410.8584}, Theorem 2.6.
\bibitem{knuth} D. E. Knuth, A generalization of Dijkstra's algorithm, \emph{Information Processing Letters} 6 (1977), 1--5. \href{https://doi.org/10.1016/0020-0190(77)90002-3}{doi:10.1016/0020-0190(77)90002-3}.
\bibitem{prior} D. Verbytski and M. Novozhilov, Minimal Period Dichotomy in Adaptive and Non-Adaptive Integer Linear Information, Zenodo (2026), \href{https://doi.org/10.5281/zenodo.25209025}{doi:10.5281/zenodo.25209025}.
\end{thebibliography}
\endgroup
\end{document}